\documentclass[10pt,nofootinbib,aps,prd,groupedaddress,preprintnumbers,showpacs,showkeys,floatfix,amssymb,amsfonts,superscriptaddress]{revtex4-2}
\usepackage[english]{babel}
\usepackage[utf8]{inputenc}
\usepackage[T1]{fontenc}
\usepackage{amsmath,amstext,amscd,bm,bbm}
\usepackage{slashed}
\usepackage{booktabs}
\usepackage{multirow}
\usepackage{hyperref}
\usepackage[dvipsnames]{xcolor}
\usepackage[export]{adjustbox}
\usepackage{graphicx}
\usepackage{enumitem}
\usepackage{cleveref}
\usepackage{physics}
\usepackage[normalem]{ulem}
\usepackage{color}
\usepackage{comment}

\newcommand{\beq}{\begin{equation}}
\newcommand{\eeq}{\end{equation}}

\newcommand{\csw}{c_{\text{\tiny{SW}}}}
\newcommand{\mval}{\mu_{\mathrm{val}}}
\newcommand{\msea}{\mu_{\mathrm{sea}}}
\newcommand{\gev}{\mathrm{GeV}}
\newcommand{\mev}{\mathrm{MeV}}
\newcommand{\myeval}[1]{#1\big|}

\makeatletter
\AddToHook{cmd/appendix/before}{\def\cref@section@alias{appendix}}
\makeatother

\crefformat{section}{Sec.~#2#1#3}
\crefmultiformat{section}{Secs.~#2#1#3}
    { and~#2#1#3}{, #2#1#3}{ and~#2#1#3}

\crefformat{subsection}{Sec.~#2#1#3}
\crefmultiformat{subsection}{Secs.~#2#1#3}
    { and~#2#1#3}{, #2#1#3}{ and~#2#1#3}

\crefformat{subsubsection}{Sec.~#2#1#3}
\crefmultiformat{subsubsection}{Secs.~#2#1#3}
    { and~#2#1#3}{, #2#1#3}{ and~#2#1#3}

\crefformat{figure}{Fig.~#2#1#3}
\crefmultiformat{figure}{Figs.~#2#1#3}
    { and~#2#1#3}{, #2#1#3}{ and~#2#1#3}

\crefformat{table}{Table~#2#1#3}
\crefmultiformat{table}{Tables~#2#1#3}
    { and~#2#1#3}{, #2#1#3}{ and~#2#1#3}

\crefformat{equation}{Eq.~(#2#1#3)}
\crefmultiformat{equation}{Eqs.~(#2#1#3)}
    { and~(#2#1#3)}{, (#2#1#3)}{ and~(#2#1#3)}

\crefformat{appendix}{Appendix~#2#1#3}
\crefmultiformat{appendix}{Apps.~#2#1#3}
    { and~#2#1#3}{, #2#1#3}{ and~#2#1#3}

\let\oldquote\quote
\let\endoldquote\endquote
\renewenvironment{quote}
  {\color{darkgray}\oldquote}
  {\endoldquote}

\newcommand{\mudRext}{3.363\,(53)(37)(28)\,[71]}
\newcommand{\msRext}{93.0\,(1.3)(1.0)(0.8)\,[1.9]}
\newcommand{\mcRext}{983\,(11)(10)(09)\,[17]}
\newcommand{\msudRext}{27.384\,(27)(19)\,[33]}
\newcommand{\mcsRext}{11.666\,(46)(40)\,[61]}

\newcommand{\mudR}{3.363\,(71)}
\newcommand{\msR}{93.0\,(1.9)}
\newcommand{\mcR}{983\,(17)}
\newcommand{\msudR}{27.384\,(33)}
\newcommand{\mcsR}{11.666\,(61)}

\newcommand{\ph}{\phantom{0}}

\begin{document}

\title{Quark masses and non-perturbative renormalisation of quark bilinear operators with  \texorpdfstring{$\bm{N_{f}=2+1+1}$}{Nf=2+1+1} Wilson-clover twisted mass fermions}

\newcommand{\Bern}{Institute for Theoretical Physics, Albert Einstein Center for Fundamental Physics,\\University of Bern, Sidlerstrasse 5, CH-3012 Bern, Switzerland}
\newcommand{\hiskp}{HISKP (Theory), Rheinische Friedrich-Wilhelms-Universit\"at Bonn, Nussallee 14-16, 53115 Bonn, Germany}
\newcommand{\hpca}{High Performance Computing and Analytics Lab, Rheinische Friedrich-Wilhelms-Universit\"at Bonn,\\ Friedrich-Hirzebruch-Allee 8, 53115 Bonn, Germany}
\newcommand{\CyprusU}{Department of Physics, University of Cyprus, Panepistimiou Avenue 1, 20537 Nicosia, Cyprus}
\newcommand{\CyprusI}{Computation-based Science and Technology Research Center, The Cyprus Institute,\\20 Konstantinou Kavafi Street, 2121 Nicosia, Cyprus}
\newcommand{\Jena}{University of Jena, Institute for Theoretical Physics, Max-Wien-Platz 1, D-07743 Jena, Germany}
\newcommand{\Parma}{Dipartimento  di  Scienze  Matematiche,  Fisiche  e  Informatiche,  Universit\`a  di  Parma  and  INFN, Gruppo  Collegato  di  Parma,  Parco  Area  delle  Scienze  7/a  (Campus),  43124  Parma,  Italy}
\newcommand{\Romauno}{Dipartimento di Fisica and INFN, Universit\`a di Roma ``La Sapienza'', Piazzale Aldo Moro 5, I-00185 Roma, Italy}
\newcommand{\RomadueUni}{Dipartimento di Fisica, Universit\`a di Roma ``Tor Vergata'', Via della Ricerca Scientifica 1, I-00133 Roma, Italy}
\newcommand{\RomadueINFN}{Istituto Nazionale di Fisica Nucleare, Sezione di Roma Tor Vergata, Via della Ricerca Scientifica 1, I-00133 Roma, Italy}
\newcommand{\Romatre}{Dipartimento di Matematica e Fisica, Universit\`a Roma Tre, Via della Vasca Navale 84, I-00146 Rome, Italy}
\newcommand{\RomatreINFN}{Istituto Nazionale di Fisica Nucleare, Sezione di Roma Tre, Via della Vasca Navale 84, I-00146 Rome, Italy}
\newcommand{\temple}{Department of Physics,  Temple University,  Philadelphia, PA 19122 - 1801, USA}
\newcommand{\RomaunoINFN}{Istituto Nazionale di Fisica Nucleare, Sezione di Roma La Sapienza,\\ Piazzale Aldo Moro 5, I-00185 Roma, Italy}
\newcommand{\Odense}{CP$^3$-Origins, University of Southern Denmark, Campusvej 55, 5230 Odense, Denmark}
\newcommand{\Grenoble}{Theory Group, Laboratoire de Physique Subatomique et de Cosmologie, CNRS/IN2P3 38026 Grenoble, France}
\newcommand{\Fermi}{Centro Fermi, Museo Storico della Fisica e Centro Studi e Ricerche ``Enrico Fermi",\\ Piazza del Viminale 1, I-00184 Roma, Italy}
\newcommand{\NIC}{NIC, DESY, Platanenallee 6, D-15738 Zeuthen, Germany}
\newcommand{\Berlin}{Institut f\"ur Physik, Humboldt-Universit\"at zu Berlin, Newtonstrasse 15, 12489 Berlin, Germany}
\newcommand{\Cern}{Theoretical Physics Department, CERN, 1211 Geneva 23, Switzerland}
\newcommand{\BUW}{Department of Physics, Bergische Universität Wuppertal, Gaußstraße 20, Wuppertal, 42119, Germany}
\newcommand{\HIM}{Helmholtz-Institut Mainz, Johannes Gutenberg-Universit\"at Mainz, 55099 Mainz, Germany}
\newcommand{\GSI}{GSI Helmholtzzentrum f\"ur Schwerionenforschung GmbH, 64291 Darmstadt, Germany}

\author{C.~Alexandrou}
    \affiliation{\CyprusU}
    \affiliation{\CyprusI}
\author{S.~Bacchio}
    \affiliation{\CyprusI}
\author{M.~Di Carlo}
    \affiliation{\RomadueINFN}
\author{P.~Dimopoulos}
    \affiliation{\Parma}
\author{A.~Evangelista}
    \affiliation{\CyprusU}
\author{J.~Finkenrath}
    \affiliation{\BUW}
\author{R.~Frezzotti}   
    \affiliation{\RomadueINFN} 
    \affiliation{\RomadueUni}
\author{G.~Gagliardi}  
    \affiliation{\RomatreINFN}
\author{M.~Garofalo}
    \affiliation{\hiskp}
\author{B.~Kostrzewa}
    \affiliation{\hpca}
\author{V.~Lubicz}
    \affiliation{\RomatreINFN}
    \affiliation{\Romatre}
\author{L.~Maio}
    \affiliation{\RomatreINFN}
\author{G.~Martinelli}
    \affiliation{\Romauno}
\author{B.~Prasad}
    \affiliation{\HIM}
    \affiliation{\GSI}
\author{F.~Sanfilippo} 
    \affiliation{\RomatreINFN}
\author{G.~Spanoudes}  
    \affiliation{\CyprusU}
\author{C.~Tarantino}
    \affiliation{\RomatreINFN}
    \affiliation{\Romatre}

\collaboration{Extended Twisted Mass Collaboration (ETMC)} 
\noaffiliation

\begin{abstract}
\vspace{-0.5em}
\centerline{\includegraphics[scale=0.2]{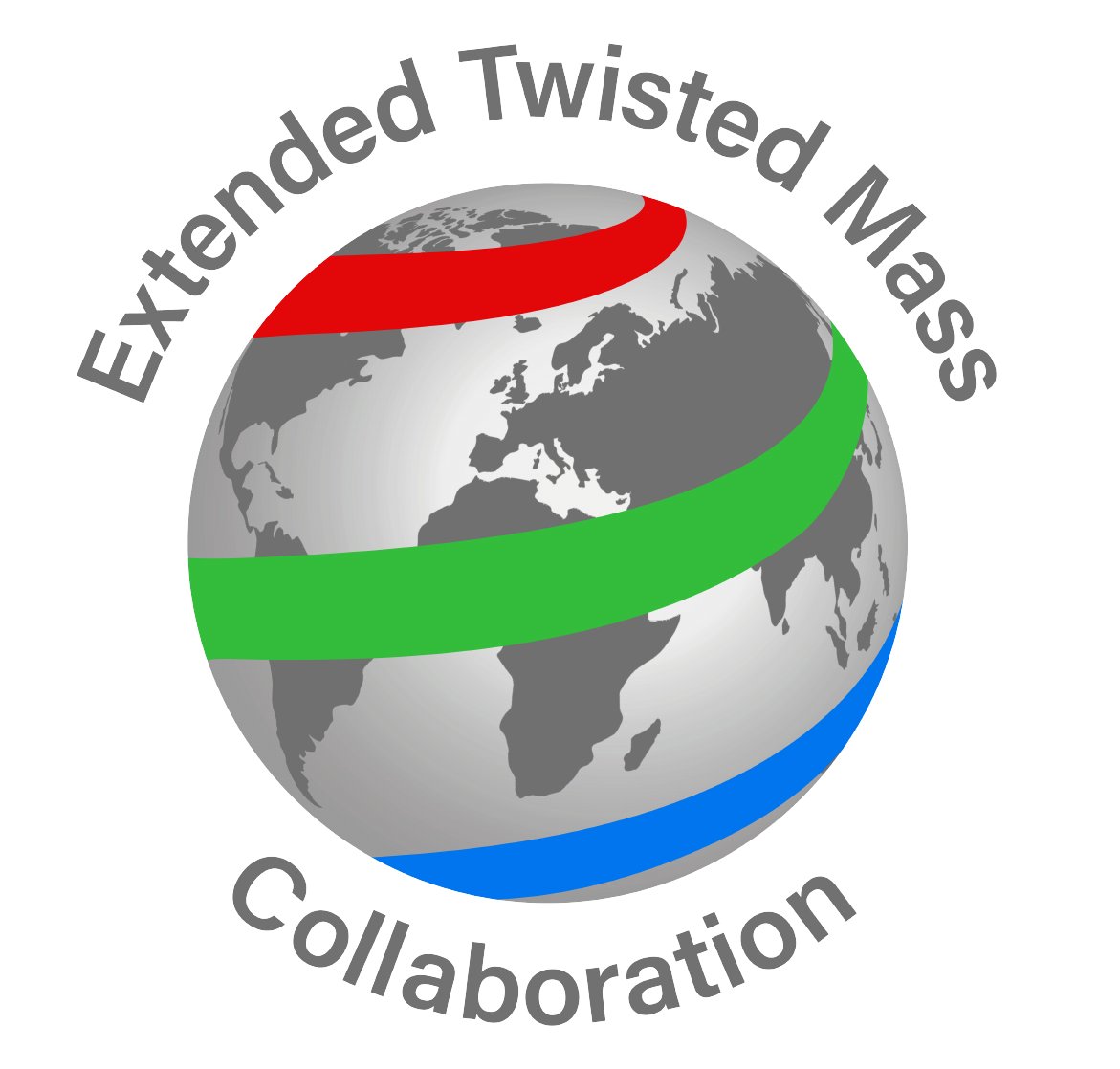}}
\vspace{1em}
\setlength{\parindent}{0pt}
We present a non-perturbative computation of the renormalisation constants of quark bilinear operators and of the renormalised quark masses for the lattice QCD setup employed by the Extended Twisted Mass Collaboration (ETMC), with $N_f=2+1+1$ dynamical quarks ($ud$, $s$, $c$) tuned to the isospin-symmetric limit (isoQCD). The renormalisation constants are computed in the mass-independent RI\textquotesingle-MOM scheme, starting from a set of $N_f=4$ gauge ensembles with mass-degenerate sea quarks, generated at five bare gauge couplings matching those of the $N_f=2+1+1$ isoQCD ensembles. Particular care is devoted to controlling and subtracting hadronic contaminations affecting the RI\textquotesingle-MOM estimators, as well as to removing residual lattice artefacts, allowing us to reach sub-percent precision for the renormalisation constants  of the quark field and of the axial and vector currents, and $\mathcal{O}(1\%)$ precision for those of the pseudoscalar, scalar, and tensor bilinears. For the scale- and scheme-independent quantities $Z_V$, $Z_A$, and $Z_S/Z_P$, we additionally employ hadronic methods and cross-check the two sets of results, finding the differences at finite lattice spacing to be consistent with vanishing lattice artefacts in the continuum limit. Exploiting this comprehensive control of systematic effects, we combine two complementary determinations of the mass renormalisation constant to obtain the renormalised $ud$, $s$, and $c$ quark masses in the $\overline{\text{MS}}$~scheme with a precision of about $2\%$: ${m_{ud}(4\,\gev^2)=\mudR\,\mev}$, ${m_{s}(4\,\gev^2)=\msR\,\mev}$, and ${m_{c}(9\,\gev^2)=\mcR\,\mev}$.
We also obtain the renormalisation-independent quark-mass ratios ${m_s/m_{ud}=\msudR}$ and ${m_c/m_s=\mcsR}$, with a precision of a few permille. 
\end{abstract}

\maketitle
\newpage

\setlength{\parskip}{5pt}
\setlength{\parindent}{0pt}


\section{Introduction}
\label{sec:intro}

We describe the non-perturbative methods employed and the results obtained in a computation of the renormalisation constants (RCs) of quark bilinear operators for the lattice setup of the Extended Twisted Mass Collaboration (ETMC), where lattice QCD simulations are performed with four dynamical quarks, $ud$, $s$ and $c$ ($N_f=2+1+1$).  The quark masses are tuned to their physical values or, more precisely, to those corresponding to a convenient definition of the isospin-symmetric limit of QCD, which is referred to as ``isoQCD''~\cite{ExtendedTwistedMass:2021qui, ExtendedTwistedMass:2021gbo, Alexandrou:2018egz}.
The ETMC lattice setup employs the Iwasaki gluon action together with the Wilson-clover twisted-mass fermionic action tuned to maximal twist~\cite{Frezzotti:2000nk,Frezzotti:2003ni}. A detailed description of the lattice isoQCD setup adopted by ETMC, as well as of the procedure used to correct for small mistunings of the bare action parameters, is given in Ref.~\cite{ExtendedTwistedMass:2026nbv} and in the appendices of Ref.~\cite{ExtendedTwistedMass:2024nyi}. 

To compute the  RCs in a mass-independent renormalisation scheme and avoid a difficult extrapolation from the charm mass to the chiral limit, a new set of gauge configurations is produced with $N_f=4$ {\em mass-degenerate} sea quarks  dedicated to this renormalisation computation. These ensembles are produced using at least four different values of the sea-quark mass, all lying well below the strange mass, and with the same bare gauge coupling, $\beta=6/g_0^2$, as the ETMC $N_f=2+1+1$ ensembles at the isoQCD point. Since the scale setting is necessarily carried out in $N_f=2+1+1$ isoQCD, the values of the five inverse lattice spacings, namely $a^{-1} \simeq 2.2$, $2.5$, $2.9, 3.5$ and $4.0~\gev$, are taken from the corresponding ETMC isoQCD scale-setting analysis; see Ref.~\cite{ExtendedTwistedMass:2026nbv} and references therein.

 $N_f=4$ mass-degenerate and relatively light quarks modify neither the ultraviolet (UV) divergences~\cite{Weinberg:1973xwm} nor the value of the UV-finite normalisation factors needed to construct chiral covariant operators in the target isoQCD theory~\cite{Bochicchio:1985xa}, since any artefacts of $\mathcal{O}(a^2)$  vanish in the continuum limit of renormalised quantities. Thus, this setup allows  a controlled extrapolation to the chiral limit, enabling us to reliably determine the RC estimators of scale-dependent operators in a mass-independent, intermediate renormalisation scheme.
In this context, we stress that the $N_f=4$ RCs computed depend only on the bare gauge coupling $g_0^2 = 6/\beta$ and on a momentum scale expressed in lattice units, whereas all the renormalisation inputs that specify the energy scale and the physical-mass point of the active quarks are taken from the $N_f=2+1+1$ isoQCD theory. 

Our computation of the quark bilinear RCs is carried out in the regularisation-independent RI-MOM scheme of Ref.~\cite{Martinelli:1994ty}, using its so-called RI\textquotesingle\ variant, hereafter simply referred to as RI, unless otherwise specified. Particular care is taken to remove and/or control lattice artefacts and hadronic contaminations that affect the RC estimators at different momentum scales. For the scale- and scheme-independent quantities $Z_V$, $Z_A$, and $Z_S/Z_P$, we also employ suitable hadronic methods~\cite{ETM:2010iwh,Frezzotti:2004wz}. These methods exploit specific properties of the Wilson Twisted-Mass (TM) and Osterwalder--Seiler (OS) valence-quark regularisations, feature systematic uncertainties that are relatively easy to control, and, therefore, yield results that are significantly more precise than those obtained using the RI method.

We compare the results obtained from the aforementioned hadronic methods and show that for each of the scale- and scheme-independent quantities the differences observed at finite lattice spacing are reduced towards the continuum limit, becoming compatible with zero as expected for  such cutoff effects. This check is not only a key step in controlling the systematic errors inherent in the employed methods but also gives flexibility in choosing the procedure that yields the most reliable result for the RC of a given quark bilinear operator. In certain cases, such as the RCs of the vector and axial currents, $Z_V$ and $Z_A$, the hadronic method provides the most precise result, while in other cases, like for the RC of the pseudoscalar and scalar densities, $Z_P$ and $Z_S$, or the tensor bilinear, $Z_T$, the RI method is mandatory and can  reach a precision of order $1\%$. The RC of the quark field, $Z_q$, is also obtained from the RI method with sub-percent precision.

Determining the relevant RC allows us  to compute the renormalised quark masses through a combined fit of two different determinations of the multiplicative mass renormalisation constant, $Z_{\mu} = Z_{P}^{-1}$, in the $\overline{\text{MS}}$ scheme.  We find for the light- and strange-quark masses at $4~\gev^2$ and for the  charm-quark mass at $9~\gev^2$
\begin{equation*}
m_{ud}(4\,\gev^2) = \mudR~\mev\,, \qquad 
m_s   (4\,\gev^2) = \msR~\mev\,, \qquad 
m_c   (9\,\gev^2) = \mcR~\mev\,,
\end{equation*}
at the percent level precision.
Our results show good agreement with the corresponding averages from the Flavour Lattice Averaging Group (FLAG) 2024 review~\cite{FlavourLatticeAveragingGroupFLAG:2024oxs} obtained from Refs.~\cite{EuropeanTwistedMass:2014osg, Chakraborty:2014aca, Alexandrou:2014sha, FermilabLattice:2018est, Hatton:2020qhk, ExtendedTwistedMass:2021gbo,  Lytle:2018evc}. We also compute the renormalisation-independent quark mass ratios and obtain
\begin{equation}
    \frac{m_s}{m_{ud}} = \msudR\,, \qquad 
    \frac{m_c}{m_s} = \mcsR\,,
\end{equation}
with a few permille precision for both ratios. Our results are in agreement with the FLAG 24 averages obtained from Refs.~\cite{EuropeanTwistedMass:2014osg,Chakraborty:2014aca,FermilabLattice:2018est,ExtendedTwistedMass:2021gbo, FermilabLattice:2014tsy, Bazavov:2017lyh}.

The structure of the rest of the paper is as follows. In~\cref{sec:compu-setup}, we describe the lattice action and some numerical details of the simulations used to generate $N_f=4$ gauge configurations. In~\cref{sec:RCS_RIMOM}, we outline the strategy for computing RCs of the quark fields and of quark bilinear operators in the RI-MOM scheme. In this context, we discuss the impact of hadronic contaminations on the analysis and the quality of the results obtained in the RI scheme. The details of the numerical calculation of the RCs are then discussed in~\cref{sec:RCS_numerical}. In~\cref{sec:RCS_altenative}, we describe the hadronic methods used to determine the RCs of scale-independent quark bilinear operators and compare the resulting RCs with those obtained in RI-MOM.
In~\cref{sec:qm}, we use the hadronic determination of $Z_S/Z_P$ and the RI-MOM determinations of $Z_S$ and $Z_P$ to obtain the renormalised $ud$, $s$ and $c$ quark masses in isoQCD. Here we also derive the ratios of quark masses $m_s/m_{ud}$ and $m_c/m_s$ in isoQCD. The main results of the paper are presented and discussed in this section.
Finally, in~\cref{sec:conclusions} we give our conclusions and present an outlook of future work.
\section{Lattice setup for the \texorpdfstring{$N_f=4$}{Nf=4} calculation}
\label{sec:compu-setup}
During the last few years, the ETM Collaboration has performed large-scale $N_f=2+1+1$ dynamical-quark simulations with the $u/d$, $s$ and $c$ quark masses approximately tuned to their isoQCD values, at five  lattice spacings ranging from 0.05 to 0.09~fm; see Refs.~\cite{ExtendedTwistedMass:2021gbo,ExtendedTwistedMass:2022jpw, ExtendedTwistedMass:2024nyi} for details on the simulations.
All the simulations are performed using a lattice setup based on the Iwasaki gluonic action~\cite{Iwasaki:1985we} for the pure gauge sector and the TM Wilson--clover action for the fermionic sector, as detailed in Appendix~A of Ref.~\cite{ExtendedTwistedMass:2024nyi}, which also reviews the use of valence OS fermions in a mixed-action setup~\cite{Frezzotti:2004wz}.
In Ref.~\cite{ExtendedTwistedMass:2024nyi}, the so-called {\it physical} quark basis of maximal twist lattice QCD is adopted, in which the physically relevant mass term for a valence quark flavour~$f$ is $m_f \bar q_f q_f$. In this work, instead, we choose to work in the so-called {\it twisted} basis, where the corresponding mass term reads $r_f m_f \bar q_f i \gamma_5 q_f$, with $r_f=1$ or $-1$. 
This choice is natural in the present context, since quark bilinear RCs are conventionally defined and quoted in the twisted basis, which coincides with the canonical and physical quark basis for standard  Wilson fermions.

The action used to generate the gauge configurations for lattice QCD with $N_f=4$ sea quarks of common mass $m_1 = m_2 = m_3 = m_4 \equiv \mu^{\rm{sea}}$ reads 
\begin{equation}
S^{N_f=4} = S_{\rm{YM}}(U) + S_{\rm{TM}}^{\rm{sea}}(\chi^{\rm{sea}}, \bar\chi^{\rm{sea}}, U), \qquad \chi^{\rm{sea}} = (\chi_1^{\rm{sea}}, \chi_2^{\rm{sea}},\chi_3^{\rm{sea}},\chi_4^{\rm{sea}})^T\,,
\label{eq:nf4_action}
\end{equation}
where $S_{\rm{YM}}(U)$ is the Iwasaki gluonic action~\cite{Iwasaki:1985we} and $S_{\rm{TM}}^{\rm{sea}}(\chi^{\rm{sea}}, \bar\chi^{\rm{sea}}, U)$ denotes the Wilson-clover TM action tuned at maximal twist for the four mass-degenerate fermion fields in the array $\chi^{\rm{sea}}$. In the twisted basis, the fermion action 
has the explicit form\footnote{It is straightforward to check that the sea quark lattice 
action in~\cref{eq:sea_fermion_action}
yields the same positive fermion determinant as the sea quark action in Eq.~(A3) of Ref.~\cite{ExtendedTwistedMass:2024nyi} for the case of $\mu_\ell^{\rm sim} = \mu_\sigma^{\rm sim} = \mu^{\rm sea}$, $\mu_\delta^{\rm sim}=0$ and $m_{\rm cr}^{sim} = m_{\rm{cr}}(g_0^2,r=1)$.} 
\begin{equation}
S_{\rm{TM}}^{\rm{sea}}(\chi^{\rm{sea}}_f, U)  =  a^4 \sum_{x, f} \, \bar{\chi}_f^{\rm{sea}}(x) \left[ \gamma \cdot \widetilde{\nabla}  +  W_{\rm{cr}}  + 
\frac{\csw}{32} \gamma_\mu \gamma_\nu (Q_{\mu\nu}-Q_{\nu\mu})   + i\gamma_{5} r_f^{\rm{sea}} \mu^{\rm{sea}} \right] \chi_f^{\rm{sea}}(x) ,
\label{eq:sea_fermion_action}
\end{equation}
with the parameters $r_f^{\rm{sea}}$ chosen as $r_1^{\rm{sea}}=-r_2^{\rm{sea}}=r_3^{\rm{sea}}=-r_4^{\rm{sea}}$  and $\chi_f^{\rm{sea}}$ denoting the $f$-flavour sea quark field of  $\chi^{\rm{sea}}$. The quantity ${W_{\rm{cr}} = m_{\rm{cr}} - \frac{a}{2} \nabla_\mu \nabla^*_\mu}$, with $m_{\rm cr} = m_{\rm{cr}}(g_0^2,r{=}1)$, is the critical Wilson term and $Q_{\mu\nu}$  denotes the field strength tensor appearing in the clover-term~\cite{Sheikholeslami:1985ij}. 
The coefficient $\csw$ is set to the same value as employed in the ETMC simulations of $N_f=2+1+1$  isoQCD, determined in tadpole improved one-loop perturbation theory by imposing a standard chiral improvement condition~\cite{ExtendedTwistedMass:2021gbo,ExtendedTwistedMass:2022jpw}.
The notation ${\gamma \cdot \widetilde{\nabla} \equiv \gamma_\mu  ({\nabla}_\mu + \nabla^*_\mu  )/2}$, with ${\nabla}_\mu$ and $\nabla^*_\mu$  the nearest-neighbour forward and backward gauge covariant lattice derivatives, respectively, is used in~\cref{eq:sea_fermion_action}. 

Tuning the bare untwisted mass, $m_0$, taken to be the same for all four quark flavours, to its critical value $m_{\rm cr} = m_{\rm{cr}}(g_0^2,r{=}1)$ implements the so-called maximal twist condition ensuring that in all physical observables and RCs the lattice artefacts are of ${\cal O}(a^2)$~\cite{Frezzotti:2003ni,ETM:2010iwh}. 
Although the parameter $m_{\rm cr}$ can be chosen entirely independent of the quark mass, since this suffices to remove UV divergences and $\mathcal{O}(a)$ lattice artefacts, it is nevertheless advantageous to retune $m_{\rm cr}$ at each value of $\mu_{\rm sea}$. This practice helps suppress $\mathcal{O}(a^2)$ discretisation errors that depend on $\mu_{\rm sea}$.

In practice, for each simulated $N_f=4$ gauge ensemble, and hence for each value of $\beta=6/g_0^2$ and $a\mu^{\rm sea}$, the tuning at maximal twist is implemented by requiring that the PCAC mass given by
\begin{equation}
m_{\rm{PCAC}}(m_0; g_0^2;\mu_{\rm{sea}}) = 
\dfrac{
\sum_{\mathbf{x}} \langle \partial_0 A_{0}^{a}(\mathbf{x},t) P^{a}(0)\rangle
}{
2 \sum_{\mathbf{x}} \langle P^{a}(\mathbf{x},t) P^{a}(0) \rangle
}\, , %
\quad a=1,2\, ,
\label{eq:def_mpcac}
\end{equation}
vanishes~\cite{Frezzotti:2003ni,Frezzotti:2005gi}. 
The  quark bilinear operators in~\cref{eq:def_mpcac} in the twisted basis read
\begin{equation}
A_{\mu}^{a}(x) = \bar{\chi}(x) \gamma_{\mu}\gamma_{5} \frac{\tau^{a}}{2} \chi(x)~,\qquad
P^{a}(x) = \bar{\chi}(x) \gamma_{5} \frac{\tau^{a}}{2} \chi(x)~,
\label{eq:Axial_Pseudo}
\end{equation}
where $\chi=(\chi_1, \chi_2)^T$ is a doublet of degenerate quark fields and $a \in \{1,2,3\}$ denotes an adjoint representation flavour index, which here can only take the values of 1 or 2 since $r_1=-r_2$.

\begin{table}[b]
\centering
\begin{tabular}{lccccc}
\toprule
Ensemble     &  $(L,T)$   &  $a\mu_{\rm{sea}}$  & $\kappa_{\rm cr}^{\rm sim}$  & MDUs  & $am_{\rm{PCAC}}$ \\ 
\midrule\midrule
\multicolumn{6}{c}{ $\beta=1.726$, \quad $\csw=1.74$, \quad $a = 0.09069(51)$~fm} \\ 
\midrule
A.d.60.24   &   \multirow{4}{*}{(24,\,48)}   &   0.0060  &   0.139886    &   4151    &   $-4.1\,(1.4)\times 10^{-4}$     \\
A.d.80.24   &             &   0.0080  &   0.139888    &   3069    &   $-0.4\,(1.1)\times 10^{-4}$    \\
A.d.100.24  &             &   0.0100  &   0.139890    &   3373    &   $+1.5\,(1.3)\times 10^{-4}$     \\
A.d.115.24  &             &   0.0115  &   0.139898    &   2997    &   $+1.7\,(1.1)\times 10^{-4}$     \\
\midrule
\multicolumn{6}{c}{$\beta=1.778$, \quad $\csw=1.69$, \quad $a=0.07969(17)$~fm} \\
\midrule
B.d.60.24   &  \multirow{4}{*}{(24,\,48)}  &   0.0060  &   0.139305    &   3889    & $+7.3\,(7.9) \times 10^{-5}$ \\
B.d.75.24   &       &   0.0075  &   0.139308    &   2730    & $-2.3\,(0.8) \times 10^{-4}$  \\
B.d.88.24   &       &   0.0088  &   0.139310    &   2829    & $-8.6\,(8.0) \times 10^{-5}$ \\
B.d.100.24  &       &   0.0100  &   0.139312    &   2590    & $-1.6\,(0.8) \times 10^{-4}$ \\ 
\midrule
\multicolumn{6}{c}{$\beta=1.836$, \quad $\csw=1.6452$, \quad $a=0.068071(95)$~fm} \\ 
\midrule
C.d.50.32   &   \multirow{4}{*}{(32,\,64)}   &   0.0050  &   0.1386735   &   4720   & $-4.3\,(3.1) \times 10^{-5}$ \\
C.d.65.32   &      &   0.0065  &   0.1386740   &   3894   & $+5.9\,(2.1) \times 10^{-5}$ \\
C.d.80.32   &      &   0.0080  &   0.1386745   &   3114   & $+1.6\,(0.3) \times 10^{-4}$ \\
C.d.95.32   &      &   0.0095  &   0.1386760   &   3933   & $+2.0\,(0.3) \times 10^{-4}$ \\
\midrule
\multicolumn{6}{c}{$\beta=1.900$, \quad $\csw=1.6112$, \quad $a=0.05685(11)$~fm} \\ 
\midrule
D.d.40.48   &   \multirow{4}{*}{(48,\,96)}   &   0.0040  &   0.13793128  &  3456    & $-7.9\,(1.6)\times 10^{-5}$ \\
D.d.50.48   &      &   0.0050  &   0.13793128  &  2760    & $-5.6\,(1.2)\times 10^{-5}$ \\
D.d.65.48   &      &   0.0065  &   0.13793128  &  3336    & $+6  \,(12) \times 10^{-6}$ \\
D.d.80.48   &      &   0.0080  &   0.13793128  &  2740    & $+3.4\,(1.7)\times 10^{-5}$ \\
\midrule
\multicolumn{6}{c}{$\beta=1.960$, \quad $\csw=1.5792$, \quad $a=0.048833(88)$~fm} \\ 
\midrule
E.d.35.48     &   \multirow{4}{*}{(48,\,96)} &  0.0035        &     0.137386   & 3040  & $-5.1\,(1.2) \times 10^{-5}$ \\
E.d.43.48     &       &  0.0043        &     0.137386   & 3008  & $-1.1\,(1.2) \times 10^{-5}$ \\
E.d.56.48     &       &  0.0056        &     0.137386   & 2976  & $+7.1\,(1.2) \times 10^{-5}$ \\
E.d.70.48     &       &  0.0070        &     0.137386   & 3032  & $+1.4\,(0.1) \times 10^{-4}$ \\ 
\bottomrule
\end{tabular}
\caption{ Simulation parameters of the $N_f=4$ dynamical quark gauge configurations at five values of $\beta = 6/g_0^2$. 
From left to right, the columns list the ensemble name, the spatial and temporal lattice extents, $(L,T)$, the bare twisted quark mass, $a\mu_{\rm sea}$, the estimated critical hopping parameter, $\kappa_{\rm cr}^{\rm sim} = (8 + 2 a m_{\rm cr}^{\rm sim})^{-1}$, the total number of molecular-dynamics units (MDUs), and the PCAC quark mass, $a m_{\rm PCAC}$ (see~\cref{eq:def_mpcac}). 
We use the lattice spacings obtained by tuning the bare theory to match the isoQCD definition of FLAG 24~\cite{FlavourLatticeAveragingGroupFLAG:2024oxs}, as detailed in Ref.~\cite{ExtendedTwistedMass:2026nbv} and refer to each group of ensembles with the same $a$ by the initial letter in their names. }
\label{tab:sim_details}
\end{table}

As discussed in Ref.~\cite{Boucaud:2008xu}, up to numerically negligible systematic errors the condition of vanishing $m_{\rm{PCAC}}$ can be safely relaxed to 
\begin{equation}
\dfrac{Z_A |m_{\rm{PCAC}}|}{\mu_{\rm{sea}}} < 0.1\, ,
\label{eq:mtw_cond}
\end{equation}
where $Z_A$ is the axial current renormalisation constant. We recall that the combined use of the condition above and the clover term with a sufficiently accurate determination of $\csw$ is shown to reduce $\mathcal{O}(a^2)$ cutoff effects, in particular for the neutral pion mass, which controls the  lattice phase structure of the theory~\cite{Becirevic:2006ii, Dimopoulos:2009es, Abdel-Rehim:2015pwa, Alexandrou:2018egz}.  

\begin{figure*}[tbh]
\centering
\includegraphics[width=0.5\linewidth]{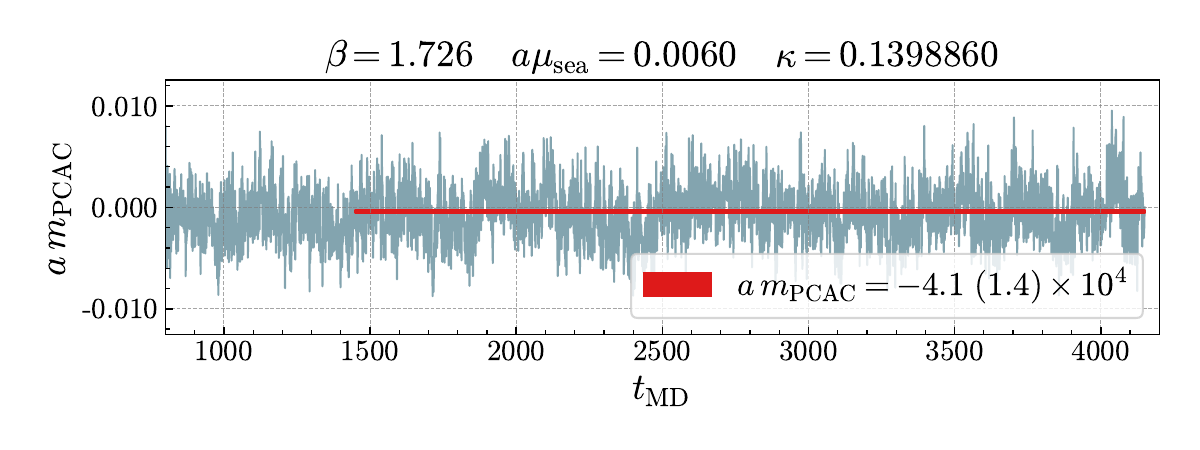}\hfill
\includegraphics[width=0.5\linewidth]{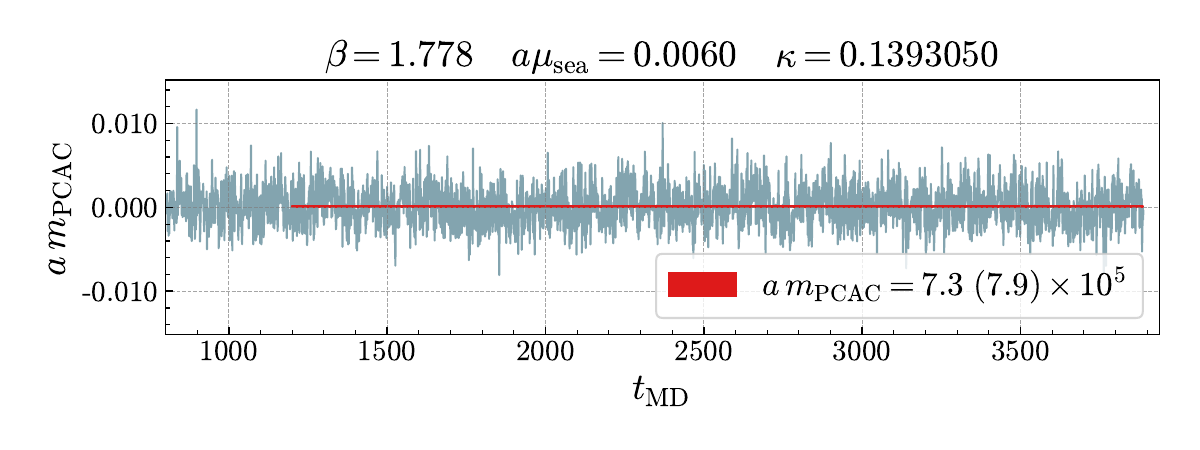}\\
\includegraphics[width=0.5\linewidth]{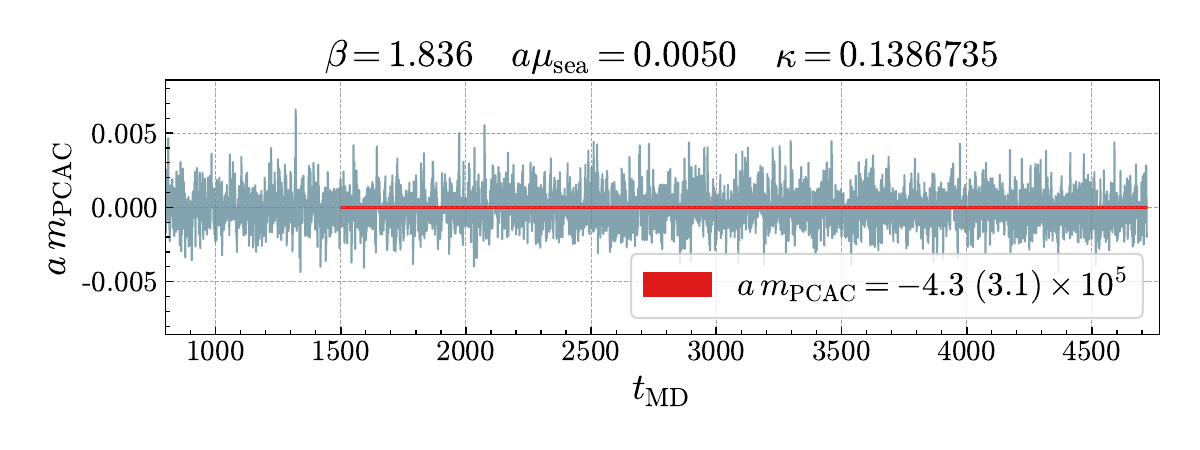}\hfill
\includegraphics[width=0.5\linewidth]{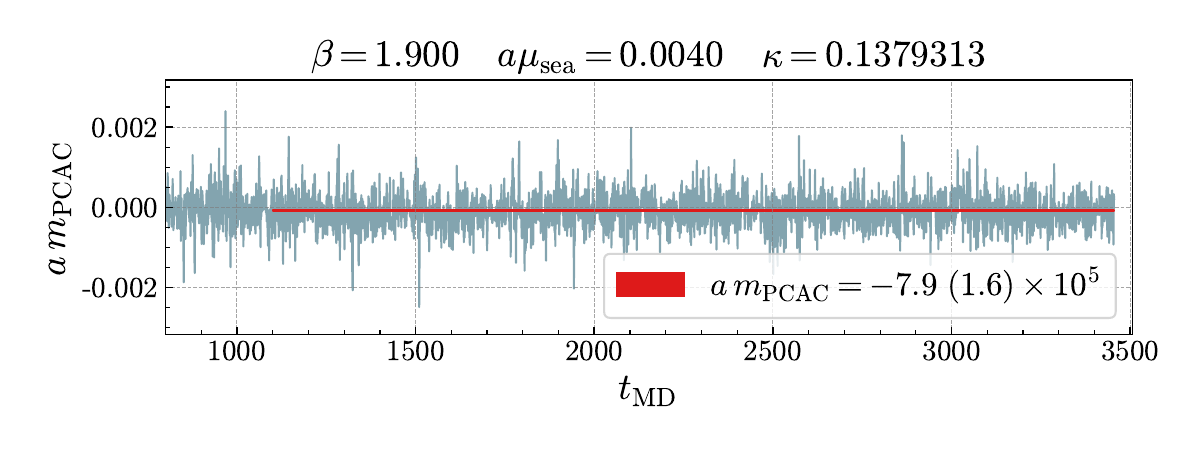}\\
\includegraphics[width=0.5\linewidth]{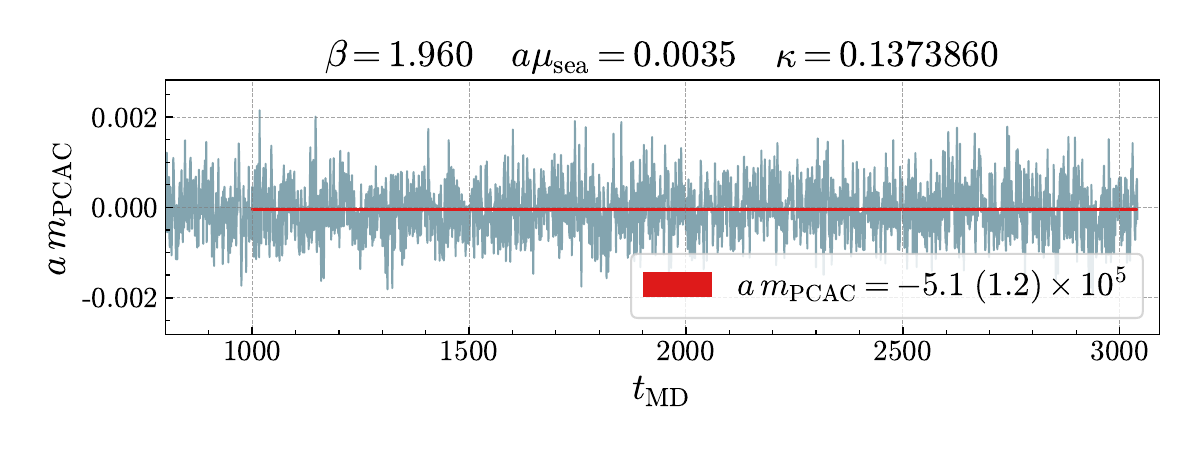}
\caption{ Molecular-dynamics histories of $a m_{\rm PCAC}$ for one representative ensemble at each lattice spacing A--E, ordered from top left to bottom. Each panel also reports the corresponding value of the hopping parameter $\kappa$ (top) and the resulting PCAC quark mass $a m_{\rm PCAC}$ (bottom).}
\label{fig:mpcac_MD}
\end{figure*}

In~\cref{tab:sim_details}, we give the simulation parameters used for the generation of the $N_f=4$ gauge ensembles and the accuracy of the maximal twist tuning that is achieved. In particular, the last column of the table contains the values of $m_{\rm{PCAC}}$ corresponding to each gauge ensemble. It is noted that the central values of $m_{\rm{PCAC}}$ and their uncertainties are sufficiently small compared to $\mu_{\rm sea}$ that the maximal-twist condition in~\cref{eq:mtw_cond} is satisfied for all ensembles.
In~\cref{fig:mpcac_MD}, we show the molecular dynamics history of $m_{\rm{PCAC}}$,  or more precisely its noisy estimator on individual gauge configurations, for representative ensembles at the five lattice spacings used in this work.

\section{Non-perturbative renormalisation in the RI-MOM scheme}
\label{sec:RCS_RIMOM}

In this section, we discuss the non-perturbative computation of the RCs of quark non-singlet bilinear operators using the dedicated gauge ensembles with $N_f=4$ degenerate dynamical quarks discussed in~\cref{sec:compu-setup}.
Building on the analysis of the pseudoscalar operator presented in Ref.~\cite{ExtendedTwistedMass:2021gbo}, we extend the computation to the full set of bilinear non-singlet operators. We also update the preliminary results of Ref.~\cite{DiCarlo:2021kak}, expanding the study to five lattice spacings and implementing significant improvements across various parts of the analysis.

In general, bilinear operators are written in the form
\begin{equation}
\label{eq:O_Gamma}
    O_\Gamma(z) = \bar \chi_u(z) \,  \Gamma \, \chi_d(z)\, ,
\end{equation}
where $\chi_u$ and $\chi_d$ are the quark fields in the twisted basis and $\Gamma \in \left\{\mathbbm{1}, \gamma_5, \gamma_\mu, \gamma_\mu\gamma_5, \sigma_{\mu\nu}\right\}$ is the Euclidean Dirac matrix defining the scalar, pseudoscalar, vector, axial and tensor operator, respectively, where $\sigma_{\mu\nu}=[\gamma_\mu,\gamma_\nu]/2$. In what follows, we will also refer to such Dirac structures simply as $\left\{S,P,V,A,T\right\}$, respectively, according to their Lorentz properties.

In the RI-MOM scheme~\cite{Martinelli:1994ty}, the RC of a bilinear operator is extracted by imposing that, in a fixed gauge and in the chiral limit, the renormalised Green function of the operator $O_\Gamma$ computed between off-shell quark and anti-quark states with equal momentum $p$ coincides with its tree-level value at the renormalisation scale $p^2=\mu^2$. This condition can be written in terms of the amputated Green function ${\Lambda}_{\Gamma}(p)$ and the vertex 
$\mathcal{V}_{\Gamma}(p)$ as
\begin{equation}
Z_q^{-1} Z_{\Gamma} \, \mathcal{V}_{\Gamma}(p)\, \Big|_{p^2=\mu^2} \equiv Z_q^{-1} Z_{\Gamma} \ \mathrm{Tr}\left[{\Lambda}_{\Gamma}(p) \, P_{\Gamma}\right]\Big|_{p^2=\mu^2} = 1~.
\label{eq:RIcondGamm}
\end{equation}
Here $Z_q$ is the quark field RC, defined as $q^{\mathrm{R}} = Z_q^{1/2}\,q$, $Z_{\Gamma}$ is the RC of the operator $O_\Gamma$ ($O_\Gamma^{\mathrm{R}} = Z_\Gamma \, O_\Gamma$) and $P_{\Gamma}$ projects the amputated Green function ${\Lambda}_{\Gamma}(p)$ on its tree-level value, namely
\begin{equation}
    \mathrm{Tr}\left[{\Lambda}_{\Gamma}^{\mathrm{tree}} \, P_{\Gamma}\right] = \mathrm{Tr}\left[\Gamma \, P_{\Gamma}\right] = 1~,
    \label{eq:tree-level-proj}
\end{equation}
where the possible sum over repeated Lorentz indices is understood and the trace acts over the spin and colour indices. In this work, we use the Landau gauge.

Different definitions of the projectors $P_{\Gamma}$ can be employed, which all satisfy the tree-level condition in~\cref{eq:tree-level-proj}. Different projectors can select different combinations of continuum form
factors in the Green's functions and can yield different discretisation effects.
For bilinear operators that do not carry a Lorentz index, such as $S$ and $P$, we adopt the usual set of projectors defined as $P_{\Gamma} = \Gamma^\dagger /\mathfrak{L}_\Gamma$, where $\mathfrak{L}_\Gamma = \mathrm{Tr}[\Gamma \Gamma^\dagger]$ ensures the correct normalisation of the trace at tree-level. 
For bilinear operators with one or more Lorentz indices, such as $V$, $A$, and $T$, the amputated Green functions can be decomposed into multiple structures, as dictated by Lorentz symmetry in the continuum and hypercubic symmetry on the lattice. These structures can include continuum terms beyond those appearing at tree level, as well as further terms allowed by the reduced rotational symmetry
on the lattice.
In these cases, the projectors are specifically chosen to isolate the tree-level structure and to suppress all other terms that can appear in the interacting case.
The conventional choice $P_{\Gamma} = \Gamma^\dagger /\mathfrak{L}_\Gamma$ does not exclusively isolate the leading-order structure but instead yields a mixture of contributions from all structures. 
This point is particularly relevant for the axial operator, corresponding to the physical vector current, as discussed below.
After investigating various projector choices, we select those that minimise ${O}(4)$ symmetry-breaking effects. A comparison of the different options is provided in~\cref{App:Projectors}.

The definitions of the amputated and projected vertices $\mathcal{V}_{\Gamma}(p)$ adopted in this work are the following:
\begin{alignat}{3}
    \mathcal{V}_S(p) &= \operatorname{Tr} \left[ \Lambda_S(p) P_S \right], &\quad
    \mathcal{V}_P(p) &= \operatorname{Tr} \left[ \Lambda_P(p) P_P \right], \\[4pt]
    \mathcal{V}_V(p) &= {\sum_{\mu}}^{\,\prime} \operatorname{Tr} \left[ \Lambda_{V_\mu}(p) P_{V_\mu} \right], &\quad
    \mathcal{V}_A(p) &= {\sum_{\mu}}^{\,\prime} \operatorname{Tr} \left[ \Lambda_{A_\mu}(p) P_{A_\mu} \right], &\quad
    \mathcal{V}_T(p) &= {\sum_{\mu < \nu}}^{\,\prime} \operatorname{Tr} \left[ \Lambda_{T_{\mu\nu}}(p) P_{T_{\mu\nu}} \right], \label{ZV}
\end{alignat}
where the projectors are defined as
\begin{align}
    P_S &= \frac{1}{12} \mathbbm{1}, \qquad 
    P_P = \frac{1}{12} \gamma_5, \\
    P_{V_\mu} &= \frac{1}{12(N_p - 1)} \sum_\nu \gamma_\nu \left( \delta_{\nu \mu} - \frac{1}{N_p}\frac{\tilde{p}_\nu}{\tilde{p}_\mu} \right), \qquad
    P_{A_\mu} = \gamma_5 P_{V_\mu}, \label{eq:ZV_proj} \\
    P_{T_{\mu\nu}} &= \frac{1}{12(N_p - 1)(N_p - 2)} \sum_{\rho, \tau} \sigma_{\rho \tau} \left[ \delta_{\rho \nu} \left( \delta_{\tau \mu} - \frac{2}{N_p}\frac{\tilde{p}_\tau}{\tilde{p}_\mu} \right) - \delta_{\rho \mu} \left( \delta_{\tau \nu} - \frac{2}{N_p}\frac{\tilde{p}_\tau}{\tilde{p}_\nu} \right) \right].
\end{align}
The primed sums in the expressions above run over the $N_p$ non-vanishing Lorentz components of the external lattice momentum $a\tilde{p}_\mu = \sin(a p_\mu)$. To ensure all projectors are well-defined, the momentum must have at most one vanishing component ($N_p \ge 3$). As detailed in \cref{sec:RCS_numerical}, all momenta used in our calculation satisfy this condition.

The definition of $Z_q$ in the RI-MOM scheme follows from the Ward-identity (WI) for the conserved \emph{physical} vector current and (in the continuum) it reads
\begin{equation}
\label{eq:Zq_RI}
    Z_q^{\mathrm{RI}} = -\frac{i}{48} \, \mathrm{Tr}\left.\left[\gamma^\rho\frac{\partial \langle S_q(p)\rangle^{-1}}{\partial p_\rho}\right]\right|_{p^2=\mu^2}~\,,
\end{equation}
where $\langle S_q(p)\rangle$ denotes the translationally invariant Landau-gauge fixed quark propagator in momentum space, averaged over the gauge configurations.
Given the practical disadvantage of computing derivatives on the lattice, it is common to adopt the so-called RI\textquotesingle-MOM scheme, where in the continuum $Z_q$ is defined instead as
\begin{equation}
\label{eq:Zq_RIprime}
Z_q^{\text{RI\textquotesingle}}
= \frac{1}{12} \, \mathrm{Tr}\left[ \langle S_q(p)\rangle^{-1} \,  S_q(p)^{\mathrm{tree}}_{m=0}\right]\Big|_{p^2=\mu^2} = -\frac{i}{12} \, \mathrm{Tr}\left.\left[ \frac{\langle S_q(p)\rangle^{-1} \,  \slashed{p}}{p^2}\right]\right|_{p^2=\mu^2}~.
\end{equation}
We note that combining $Z_q^{\text{RI\textquotesingle}}$ with the conventional projector $P_{A_\mu}=\gamma_5\gamma_\mu/48$ leads to a definition of the axial~RC, $Z_A^{\text{RI\textquotesingle}}\neq Z_A^{\text{RI}}$, which does not satisfy the WI. As discussed above, this originates from the fact that the conventional projector does not uniquely isolate the tree-level Lorentz structure. This effect is expected to be small, since it is $\mathcal{O}(g^4)$ in perturbation theory in Landau gauge~\cite{Franco:1998bm}. Following Refs.~\cite{Gockeler:1998ye, Green:2017keo, Harris:2019bih}, we employ instead the projector of~\cref{eq:ZV_proj} defined such that it enforces the WI when combined with $Z_q^{\text{RI\textquotesingle}}$. 

In this work we adopt the alternative definition of $Z_q^{\text{RI\textquotesingle}}$ introduced in Ref.~\cite{ETM:2010iwh},
\begin{equation}
Z_q^{\text{RI\textquotesingle}} = -\frac{i}{12\, N_p} \, {\sum_\mu}^{\,\prime} \, \Tr \left.\left[ \frac{\gamma^\mu}{\tilde{p}^\mu}\,\langle S_q(p)\rangle^{-1} \right]\right|_{p^2=\mu^2}\,.
\label{eq:Zq_RIprime_variant}
\end{equation}
\cref{App:Projectors} compares this estimator with the lattice implementation of~\cref{eq:Zq_RIprime} given in~\cref{eq:Zq_RIprime_lat}, which uses the projector $\slashed{\tilde p}/\tilde p^2$. The two lattice estimators of $Z_q^{\text{RI\textquotesingle}}$ differ by discretisation effects of $\mathcal{O}(a^2)$ and are normalised to unity at tree level.
They give compatible results, with smaller $O(4)$-breaking effects
for the estimator adopted here. In what follows, $Z_q$ denotes the estimator in~\cref{eq:Zq_RIprime_variant}.

The momentum-space propagator $\langle S_q(p)\rangle$ appearing in the above equations is defined, in the twisted basis, as
\begin{equation}
    \langle S_q(p)\rangle = \frac{a^8}{V} \sum_{x,y}  \langle S_q(x|y)\rangle\,e^{-ip(x-y)} \equiv \frac{a^8}{V} \sum_{x,y}  \langle \chi_q(x) \bar{\chi}_q(y)\rangle \, e^{-ip(x-y)}~,
\end{equation}
where $V$ is the volume of the lattice in physical units. Let us also define, for later use, the point-source momentum propagator as 
\begin{equation}
    S_q(x|p) = a^4 \sum_y S_q(x|y) \, e^{ipy}~, \qquad S_q(p|y) = a^4 \sum_x S_q(x|y) \, e^{-ipx}
\end{equation}
which is related to $S_q(p)$ by
\begin{equation}
    S_q(p) = \frac{a^4}{V} \sum_x S_q(x|p)\, e^{-ipx} = \frac{a^4}{V} \sum_y S_q(p|y)\, e^{ipy}~.
\end{equation}

\subsection{Evaluation of vertex functions}
\label{sec:vertex_functions}

The Green function of the non-singlet bilinear operators $O_\Gamma$ of~\cref{eq:O_Gamma} between quark and anti-quark states with equal momentum $p$ can be written in general as
\begin{equation}\label{eq:Green_O_Gamma}  
   G_{\Gamma}(p) = \frac{a^4}{V} \sum_z G_{\Gamma}(p|z) = 
   \frac{a^{12}}{V}\sum_{x,y,z} e^{-ip(x-y)} \langle \chi_u(x) \, {O_\Gamma}(z) \, \bar \chi_d(y) \rangle \, ,
\end{equation}
where again $V$ is the volume of the lattice and the fields $\chi_{u,d}$ are the quark fields in the twisted basis, having different values of the Wilson parameter, $r_u=-r_d=1$. Here, for simplicity, we have suppressed the Dirac and colour indices and defined $G_{\Gamma}(p|z)$ as the Green function with the operator $O_\Gamma$ inserted at a fixed position $z$. This reads
\begin{align}
    G_{\Gamma}(p|z) 
    &= a^8 \sum_{x,y} \, e^{-ip(x-y)}  \langle S_u(x|z) \, \Gamma \,  S_d(z|y) \rangle \\
    &= \langle \gamma_5 \left[S_d(z|p)\right]^\dagger \gamma_5 \, \Gamma \, S_d(z|p)\rangle  = \langle S_u(p|z) \, \Gamma \, \gamma_5 \left[S_u(p|z)\right]^\dagger \gamma_5 \rangle\,,
\end{align}
where we have used $\gamma_5$-hermiticity to write $S_u(x|z)=\gamma_5 S_d(z|x)^\dagger \gamma_5$. As a consequence, we notice that the Green function $G_{\Gamma}(p|z) $ can be extracted, for a fixed momentum $p$, with only one inversion of the Dirac operator per configuration, namely
\begin{equation}
    \sum_z D_q(x|z)\,  S_q(z|p) = \mathbbm{1} \, e^{ipx}~,
\end{equation}
where $\mathbbm{1}$ is the identity matrix in colour and Dirac space.
We note that the gauge average is then performed over gauge-fixed configurations, obtained using a stochastic over-relaxation algorithm~\cite{deForcrand:1989im}. The final gauge transformation minimises the functional
\begin{equation}
   F = -\sum_{x,\mu} \,{\rm Re}\ {\rm tr} \left[ U_\mu(x) + U^\dagger_\mu(x-a\hat\mu)\right] \, .
\end{equation}

Another possible approach to compute the above Green function, which relies on translational invariance, would be to define it simply as $G_{\Gamma}(p) \equiv G_{\Gamma}(p|0)$, i.e. without performing the volume average in~\cref{eq:Green_O_Gamma} and making use of point-source propagators $S_q(p) \equiv S_q(p|0)$. The advantage of this approach is that the propagator $S_q(p)$ is easily obtained for any number of momenta $p$ by Fourier transforming the solution of the following Dirac equation with a point source
\begin{equation}
    \sum_z D_q(x|z)\,  S_q(z|0) = \mathbbm{1} \, \delta(x)~.
\end{equation}
This approach, although less numerically demanding, does not exploit the whole lattice to compute the quark propagators and hence yields, in principle, larger statistical uncertainties, while the momentum-source method offers high-statistical precision using just ${\cal O}(10)$ configurations. 
While our previous work on quark masses employed the point-source method to compute the quark-mass RC~\cite{ExtendedTwistedMass:2021gbo}, here we adopt the momentum-source propagator method due to its higher statistical precision, noting that both approaches yield compatible vertex functions within errors.

Finally, the RI renormalisation condition in~\cref{eq:RIcondGamm} requires the Green function to be amputated of its external legs, 
\begin{equation}
   \Lambda_{\Gamma}(p) = \langle S_u(p)\rangle^{-1}\, G_{\Gamma}(p)\, \langle S_d(p)\rangle^{-1}~, 
   \label{VertexGam}
\end{equation}
and then projected onto its tree-level value with the use of suitably defined projectors $P_{\Gamma}$, as described above, to give the vertex function $\mathcal{V}_{\Gamma}(p)$.

\subsection{Strategy for the extraction of RI-MOM estimators}
\label{Strategy}

Lattice estimators of the RCs are computed from appropriate quark propagators and Green functions by imposing the RI\textquotesingle-MOM conditions defined in~\cref{sec:RCS_RIMOM} for each lattice gauge coupling $\beta$, momentum $p$, sea quark mass and valence quark mass.
Therefore, the building blocks of our calculation are lattice  estimators of the form
\begin{equation}
{Z_q}\big|_{\beta,p^2,\msea, \mval} \quad {\rm and} \quad
\qquad   
{\mathcal{V}_{\Gamma}}\big|_{\beta,p^2,\msea, \mval}\,.
\label{eq:lattice_estimators}
\end{equation}
We adopt a partially quenched setup, in which propagators and vertices are computed for multiple values of the valence quark mass $\mval$, while keeping the sea quark mass $\msea$ fixed. 
This approach proves to be particularly useful in the calculation of $Z_P$~\cite{ExtendedTwistedMass:2021gbo}, since this allows a good control of the mass dependence of the pseudoscalar vertex $\mathcal{V}_P$ and hence a more precise subtraction of the Goldstone boson pole. 

For each ensemble, we compute quark propagators and bilinear vertices for several external momenta, which are filtered to reduce the effect of Lorentz non-invariant cut-off effects. In particular, for the final analysis, we select the ones that are isotropic (``democratic'') in the spatial directions, thus satisfying: 
\begin{equation}
\frac{\sum_\mu \tilde{p}_\mu^4}{(\sum_\mu \tilde{p}_\mu^2)^2} < 0.28\,. 
\label{dem_ratio}
\end{equation}
The above constraint ensures that unwanted hypercubic lattice artefacts are suppressed~\cite{ETM:2010iwh}. 

The non-perturbative estimators of $Z_q$ and $Z_{\Gamma}$ can be improved using one-loop lattice perturbation theory~\cite{Constantinou:2014fka, Alexandrou:2015sea} to remove the leading discretisation effects. More precisely, we subtract the one-loop lattice artefacts computed at fixed lattice momentum $ap$ to all orders in $a$, denoted as ${\cal O}(g^2 a^\infty)$, from both the quark propagator and the operator vertex functions. Since these one-loop corrections are not available as closed analytic expressions, they are evaluated for each value of $ap$ by computing the corresponding one-loop integrals numerically.
In practice, the one-loop quantities contain both the continuum-like terms $\mathcal{O}(g^2a^0)$, including a logarithmic dependence on $ap$, and pure lattice artefacts. 
To isolate the latter, we subtract the continuum limit of the one-loop expression, while retaining its logarithmic dependence on $ap$, by defining
\begin{align}
\Delta Z_q^{(1)}(ap) & =  Z^{(1)}_q(\log(ap),ap) - Z^{(1)}_q(\log(ap),0)\,,
\label{Eq:Zq_sub} \\
\Delta \mathcal{V}_{\Gamma}^{(1)}(ap) & =  {\cal V}^{(1)}_{\Gamma}(\log(ap),ap) - {\cal V}^{(1)}_{\Gamma}(\log(ap),0)\,,
\label{Eq:VG_sub}
\end{align}
where $Z_q^{(1)}$ and $\mathcal{V}_{\Gamma}^{(1)}$ denote the one-loop contributions to the quark field RC and to the vertex functions, respectively. 

Using these quantities, we define an improved estimator for the quark field RC as
\begin{equation}
    Z_q^{\mathrm{impr}} \equiv Z_q - g^2\,\Delta Z_q^{(1)}(ap)\,.
\label{eq:Zq_impr}
\end{equation}
For the $Z_{\Gamma}$ estimators we impose the RI condition using $Z_q^{\mathrm{impr}}$, namely
\begin{equation}
    (Z^{\rm impr}_q)^{-1}\,Z^{\rm impr}_{\Gamma} \ \left[{\cal V}_{\Gamma} - g^2 \, \Delta \mathcal{V}_{\Gamma}^{(1)}(ap)\right] = 1\, .
    \label{eq:ZO_impr}
\end{equation}
In both cases we choose $g^2$ as the bare coupling $g^2=g_0^2=6/\beta$.

Since RI\textquotesingle-MOM  is a mass-independent scheme, an extrapolation of $Z_q$ and $\mathcal{V}_{\Gamma}$ to the chiral limit is necessary to extract the RCs. In the partially-quenched setup used in this work, the vertex estimators $\mathcal{V}_{\Gamma}$ and the quark RC $Z_q$, evaluated at different values of valence and sea quark masses, approach the corresponding unitary vertices from which the RCs are computed as $(\mu_{\mathrm{val}},\msea)\to(0,0)$. 
For all RCs except $Z_P$, for which the Goldstone boson contamination is chirally divergent, we observe, at fixed values of $p^2$ and $\msea$, a mild linear dependence of the RCs on the valence quark masses, $\mval$. This dependence decreases with increasing $p^2$ and becomes negligible at sufficiently large momenta. The enhancement of the $\mval$-dependence at low values of $p^2$ is due to the contribution of hadronic contaminations that scale as $1/p^2$, discussed later in~\cref{sec:hadr_cont_RIMOM}. 

In order to remove the dependence on the valence quark mass, at fixed $\beta$, $p^2$ and $\msea$, we fit the data with the following linear Ansatz
\begin{align}
\myeval{Z_q(\mval)}_{\beta,p^2,\msea} & = \myeval{[Z_q]}_{\beta,p^2,\msea} + c_{q,1}\,\mval  
\label{Eq:chiral_val_Zqfit} \\[2pt]
\myeval{\mathcal{V}_{\Gamma}(\mval)}_{\beta,p^2,\msea} & = \myeval{[\mathcal{V}_{\Gamma}]}_{\beta,p^2,\msea} + c_{\Gamma,1}\,\mval 
\label{Eq:chiral_val_vertexfit}
\end{align}
for the quark field RC and for all bilinear vertices, with the exception of $\mathcal{V}_P$, for which we modify the Ansatz to include a pole term $\propto 1\slash m_{\pi}^2$ due to  the Goldstone boson, 
\begin{align}
\myeval{\mathcal{V}_{P}(\mval)}_{\beta,p^2,\msea} & = \myeval{[\mathcal{V}_{P}]}_{\beta,p^2,\msea} + c_{P,1}\,\mval + \frac{c_{P,2}}{\mval}\;.
\label{Eq:chiral_val_vertexfit_P}
\end{align}
Such a fit Ansatz is motivated by the fact that, at leading order in partially-quenched chiral perturbation theory, ${m_{\pi}^2 \sim \mval}$.
In the equations above $[Z_q]|_{\beta,p^2,\msea}$, $[\mathcal{V}_{\Gamma}]|_{\beta,p^2,\msea}$, $c_{q,1}$, $c_{\Gamma,1}$ and $c_{P,2}$ are free fit parameters determined separately for each combination of $(\beta,p^2,\mu_{\rm sea})$.

After performing the valence chiral extrapolation, we construct the RCs for all bilinear operators by using \cref{eq:RIcondGamm,eq:ZO_impr}. 
The dependence of the RCs on the sea quark mass $\msea$ is then eliminated through a sea chiral extrapolation. For each RC estimator, and at fixed $\beta$ and $p^2$, we perform linear and constant fits w.r.t. $\msea$, using the Ansatz
\begin{align}
\myeval{Z_{q}^{-1}(\msea)}_{\beta,p^2} & =  \myeval{[Z_{q}^{-1}]}_{\beta,p^2} + \tilde{c}_{q,1}\,\msea\,, 
\label{Eq:chiral_sea_vertexfit_q}\\[2pt]
\myeval{Z_{\Gamma}^{-1}(\msea)}_{\beta,p^2} & = \myeval{[Z_{\Gamma}^{-1}]}_{\beta,p^2} + \tilde{c}_{\Gamma,1}\,\msea\,,
\label{Eq:chiral_sea_vertexfit}
\end{align}
where $[Z_{q}^{-1}]|_{\beta,p^2}$, $[Z_{\Gamma}^{-1}]|_{\beta,p^2}$, $\tilde{c}_{q,1}$ and $\tilde{c}_{\Gamma,1}$ are free parameters determined separately for each $\beta$ and $p^2$. 

In order to distinguish between residual $p$-dependent lattice artefacts and the natural dependence on $p^2=\mu^2$ of scale-dependent renormalised operators, all RC estimators are evolved to a common reference scale $\mu_{\mathrm{ref}}$. Then, scheme-dependent RCs can be converted to the $\overline{\rm MS}$ scheme. 
This procedure requires the perturbative running of the strong coupling and the anomalous dimensions of the quark field and bilinear operators.
We define the QCD beta function and the anomalous dimensions as follows,
\begin{equation}
    \beta(\alpha_s) = \frac{\dd\alpha_s}{\dd\log\mu^2} = -4\pi\sum_{n\geq 0}\beta_n\left(\frac{\alpha_s}{4\pi}\right)^{n+2}\,,\qquad \frac{\gamma_{\mathrm{x}}(\alpha_s)}{2} = -\frac{\dd \log Z_{\mathrm{x}}}{\dd\log\mu^2}
    = \sum_{n\ge0} \frac{\gamma_{\mathrm{x}}^{(n)}}{2} \left(\frac{\alpha_s}{4\pi}\right)^{n+1},
    \quad \mathrm{x}\in\{q,\Gamma\}\,.
    \label{eq:anom_dim_expansion}
\end{equation}
The perturbative orders used in our work and the truncation uncertainties associated with the evolution and the $\overline{\rm MS}$ conversion are specified in~\cref{sec:evolution}.
In the extraction of the light, strange and charm quark masses, discussed in~\cref{sec:qm}, we perform the conversion to the $\overline{\rm MS}$ scheme only after the continuum extrapolation.

Due to residual lattice artefacts and possible $\mathcal{O}(a^0)$ hadronic contaminations, the lattice estimators of the RCs may still show a dependence on the initial scale, $p^2=\mu^2$. The final RC estimates are then obtained at each lattice spacing by applying an appropriate fit procedure. Depending on the operator and the size of hadronic contaminations, we  use different fit procedures, which will be discussed case by case in~\cref{sec:RCS_numerical}.

\subsection{Hadronic contamination in RI-MOM estimators}
\label{sec:hadr_cont_RIMOM}

As a key part of our analysis, we study low-energy hadronic contamination in the RI-MOM estimators of the bilinear RCs, extending the discussion of
Refs.~\cite{ExtendedTwistedMass:2021gbo,DiCarlo:2021kak} to a generic non-singlet bilinear $O_\Gamma$.
In the RI-MOM scheme the two external quarks carry equal momenta, so that no momentum flows through the operator. Because of these exceptional kinematics, the Green functions entering the renormalisation condition receive contributions from long-distance hadronic states even when $p^2 \gg \Lambda_{\mathrm{QCD}}^2$, giving corrections suppressed by powers of $\Lambda_{\mathrm{QCD}}^2/p^2$~\cite{Martinelli:1994ty}.

At finite lattice spacing, an artefact of order $a^2p^2$ in the off-shell Green function can multiply a hadronic correction of order $\Lambda_{\mathrm{QCD}}^2/p^2$, yielding a cutoff effect of order $a^2\Lambda_{\mathrm{QCD}}^2$ in the RI-MOM RC estimator. The same mechanism gives a term of order $a^2\Lambda_{\mathrm{QCD}}^2\log(a^2p^2)$ when the lattice artefact contains a term of the form $a^2p^2\log(a^2p^2)$, as it can occur beyond leading order in perturbation theory. Thus, while working at large $p^2$ suppresses the continuum hadronic contamination, the associated $\mathcal{O}(a^2)$ cutoff effects are constant or logarithmic in $a^2 p^2$ and have non-perturbative coefficients. Both effects must be controlled in the extraction of the RI-MOM RCs and the extrapolation of renormalized observables to the continuum.

The section is organised as follows: we first separate the Green function into a short-distance part, which yields the RC we are after, and a long-distance part, which is the source of the hadronic contamination (\cref{sec:factorisation}). We then determine the size of the latter for each operator (\cref{sec:subleading_had}), showing how the anomalous dimension of the operator affects this contribution.
The case of the RI-MOM RCs of operators with vanishing anomalous dimension, in practice here $Z_A$ and $Z_V$, requires separate treatment due to the symmetries (valid up to $\mathcal{O}(a)$) underlying the current conservation and can be in fact best analysed by arguments based only on Ward-Takahashi identities (\cref{sec:WTI_protection}). 
Finally, we discuss discretisation effects (\cref{sec:latt_subleading}) and compare with the RI-SMOM scheme (\cref{sec:summary_rismom}).

\subsubsection{Separation of short- and long-distance contributions}
\label{sec:factorisation}

It is convenient to allow for a generic momentum transfer through the operator. Placing the bilinear at the origin and using continuum notation by replacing lattice sums  by integrals, we define
\begin{equation}
    G_\Gamma(p_1,p_2) = \int \dd^4x\,\dd^4y\; e^{-ip_1x + ip_2y}\,
    \big\langle \chi_u(x)\, O_\Gamma(0)\, \bar\chi_d(y) \big\rangle
    = \int \dd^4z\,\dd^4\xi\; e^{-i\bar p z}\,e^{-iq\xi}\,
    \Big\langle \chi_u\Big(\xi + \tfrac{z}{2}\Big) O_\Gamma(0)\, \bar\chi_d\Big(\xi - \tfrac{z}{2}\Big) \Big\rangle\,,
    \label{eq:G3p2}
\end{equation}
where $z = x-y$ is the separation between the two quark fields, $\xi = (x+y)/2$ their average position, and
\begin{equation}
    \bar p = \tfrac{1}{2}(p_1+p_2)\,, \qquad q = p_1 - p_2\,.
\end{equation}
The momentum $\bar p$ is conjugate to $z$ and the momentum transfer $q$ is conjugate to $\xi$. The RI-MOM scheme corresponds to $q=0$ and $\bar p = p$, which we assume from now on until \cref{sec:summary_rismom}. With $q=0$, nothing suppresses the propagation of zero-momentum hadronic states from any region where $\chi_u$ and $\bar\chi_d$ are localized relatively close to each other to the origin, where $O_\Gamma$ is inserted.
This gives rise to the hadronic contamination studied here.

To analyse the RC estimator directly, we introduce the renormalised propagator $\widehat{S}_q(p) \equiv Z_q(p) \langle S_q(p)\rangle$ and Green function $\widehat{G}_\Gamma(p) \equiv Z_q(p) G_\Gamma(p)$, and define the projected RI-MOM estimator
\begin{equation}
    \mathcal{E}_\Gamma(p) \equiv \mathrm{Tr}\Big[ \widehat{S}_u(p)^{-1} \, \widehat{G}_\Gamma(p) \, \widehat{S}_d(p)^{-1} P_\Gamma \Big] = Z_q^{-1}(p)\, \mathcal{V}_\Gamma(p) \,,
    \label{eq:RI_estimator_def}
\end{equation}
so that the renormalisation condition of \cref{eq:RIcondGamm} reads $\mathcal{E}_\Gamma(p)\big|_{p^2=\mu^2} = Z_\Gamma^{-1}(\mu)$.

The separation of scales is made explicit by introducing an intermediate factorisation scale $\mu_F$ with
\begin{equation}
     \Lambda_{\mathrm{QCD}} \ll \mu_F \ll |p|
\end{equation} 
and a smooth function $\Omega_S(u)$ with compact support that equals one for $|u|\lesssim1$ and vanishes for large $|u|$, together with $\Omega_L = 1-\Omega_S$. Inserting the identity
\begin{equation}
    1 = \underbrace{\Omega_S(\mu_F z)\,\Omega_S(\mu_F \xi)}_{\text{both } z,\xi \text{ short}}
      + \underbrace{\Omega_S(\mu_F z)\,\Omega_L(\mu_F \xi)}_{z \text{ short}, \; \xi \text{ hadronic}}
      + \underbrace{\Omega_L(\mu_F z)}_{z \text{ hadronic}}
\end{equation}
into \cref{eq:G3p2} gives the exact decomposition
\begin{equation}
    G_\Gamma(p) = G_\Gamma^{\mathrm{lead}}(p;\mu_F) + G_\Gamma^{\mathrm{sublead}}(p;\mu_F) + G_\Gamma^{\mathrm{rem}}(p;\mu_F)\,.
    \label{eq:G_exact_decomposition}
\end{equation}
The first term comes from the short-distance region where both quark fields approach the operator. In the second, the two quark fields are close to each other but far from the operator. The third term arises instead from a region with no short-distance singularity at $z=0$, since $\Omega_L(\mu_F z)$ vanishes there, and therefore it falls off faster than any power of $1/|p|$, and is therefore entirely negligible. 
Changing $\mu_F$ or the shape of the windows redistributes contributions among the three terms of \cref{eq:G_exact_decomposition}. This dependence cancels in their exact sum, although it can remain in a truncated expansion.
In the remainder of this subsection and in \cref{sec:subleading_had,sec:WTI_protection}, we work in the continuum, denoting by $[\dots]_{a^0}$ the corresponding continuum-limit quantities. Discretisation effects are restored in \cref{sec:latt_subleading}.

In the leading region, $|z|\sim|\xi|\sim1/|p|\ll 1/\Lambda_{\rm QCD}$, the operator product expansion (OPE) gives
\begin{equation}
    \chi_u(x)\, O_\Gamma(0) \xrightarrow[x \sim 0]{} \frac{\slashed{x}}{(x^2)^2} \, C_\Gamma(x;\mu)\, Z_\Gamma^{-1}(\mu) \, \Gamma\, \chi_d(0) + \ldots , \qquad
    \chi_d(0)\, \bar\chi_d(y) \xrightarrow[y \sim 0]{} \frac{\slashed{y}}{(y^2)^2} \, C_q(y;\mu)\, Z_q^{-1}(\mu) + \ldots \,,
    \label{eq:OPE_leading}
\end{equation}
with $C_\Gamma$ and $C_q$ short-distance Wilson coefficients and the ellipses denoting higher-dimensional operators. In the field product $\langle \chi_u(x)\, O_\Gamma(0)\, \bar\chi_d(y) \rangle$, at tree level, the two short-distance factors from \cref{eq:OPE_leading} Fourier-transform to a massless quark propagator $S^{(0)}(p)=(i\slashed p)^{-1}$ on each side of the Dirac matrix $\Gamma$. At $p^2=\mu^2$, the factor $Z_q^{-1}(\mu)$ in~\cref{eq:OPE_leading} cancels against $Z_q(p)$ in the definition of $\widehat G_\Gamma$, and the amputation removes the two propagators. The RI-MOM condition normalises the projected vertex to unity, giving at $p^2=\mu^2$
\begin{equation}
    \big[ \widehat{G}_\Gamma^{\mathrm{lead}}(p) \big]_{a^0} \sim Z_\Gamma^{-1}(\mu) \, S^{(0)}(p) \, \Gamma \, S^{(0)}(p) + \ldots 
    \qquad\Longrightarrow\qquad
    \big[\mathcal{E}_\Gamma^{\mathrm{lead}}(p)\big]_{a^0} = Z_\Gamma^{-1}(\mu) + \ldots\,,
    \label{eq:E_Gamma_lead}
\end{equation}
i.e.~the leading region reproduces the RC we want to determine, as it should.

\subsubsection{The subleading, long-distance contribution}
\label{sec:subleading_had}

We now turn to $G_\Gamma^{\mathrm{sublead}}$, in which $|z|\sim1/|p|$ is short but $|\xi|\sim1/\Lambda_{\mathrm{QCD}}$ is a hadronic distance. Since the two quark fields are close together, their product can be expanded in terms of local operators located at $\xi$,
\begin{equation}
    \Big[ \chi_u\Big(\xi + \tfrac{z}{2}\Big) \bar\chi_d\Big(\xi - \tfrac{z}{2}\Big) \Big]_{\alpha\beta}
    \; \xrightarrow[z \to 0]{} \;
    \sum_{\Gamma'} (h_{\Gamma'})_{\alpha\beta} \, D_{\Gamma'}(z;\mu) \, Z_q^{-1}(\mu) Z_{\Gamma'}(\mu) \, O_{\Gamma'}^\dagger(\xi) + \ldots \,,
    \label{eq:OPE_subleading}
\end{equation}
where $\alpha$ and $\beta$ are open Dirac indices, $h_{\Gamma'}$ are Dirac matrices, $D_{\Gamma'}$ denote Wilson coefficients, and the sum runs over the dimension-three non-singlet bilinears $\Gamma'\in\{S,P,V,A,T\}$. The ellipses stand for higher-dimensional operators, which are suppressed by further powers of $1/p^2$ once inserted into the Green function.
Inserting \cref{eq:OPE_subleading} into \cref{eq:G3p2} factorises the subleading term into a short-distance and a long-distance factor,
\begin{equation}
    \big[\widehat{G}_\Gamma^{\mathrm{sublead}}(p)\big]_{a^0}
    \simeq
    \sum_{\Gamma'} h_{\Gamma'}\, Z_{\Gamma'}(\mu)\, \widetilde D_{\Gamma'}(p;\mu_F)\, \mathcal H_{\Gamma'\Gamma}(q;\mu_F)\Big|_{q=0}\,,
    \label{eq:Gsub_factorised}
\end{equation}
with 
\begin{align}
    \widetilde D_{\Gamma'}(p;\mu_F) &\equiv \int \dd^4z\; e^{-ipz}\, \Omega_S(\mu_F z)\, D_{\Gamma'}(z;p)\,,
    \label{eq:Dtilde_def} \\[2pt]
    \mathcal H_{\Gamma'\Gamma}(q;\mu_F) &\equiv \int \dd^4\xi\; e^{-iq\xi}\, \Omega_L(\mu_F\xi)\, \big\langle O_{\Gamma'}^\dagger(\xi)\, O_\Gamma(0) \big\rangle\,,
    \label{eq:H_Gamma_def}
\end{align}
where we have set $\mu=|p|$ and keep the momentum transfer $q$ explicit in \cref{eq:H_Gamma_def} for later use.

\paragraph{Short-distance factor.}
The large-$p$ behaviour of $\widetilde D_{\Gamma'}(p;\mu_F)$ is controlled by the non-analyticity of $D_{\Gamma'}(z;p)$ as $z\to0$. At tree level $D_{\Gamma'}(z;p)$ is constant in $z$, while evolving from the scale $\mu_z\equiv1/|z|$ to $p$ generates the first logarithm in the leading-logarithmic (LL) approximation, proportional to $\alpha_s(\mu)(\gamma_{\Gamma'}^{(0)}-\gamma_q^{(0)})\log(z^2p^2)$. 

The smooth window in \cref{eq:Dtilde_def} restricts the integral to distances of order $1/\mu_F$ and smaller. A constant term in $D_{\Gamma'}$ gives a contribution proportional to the Fourier transform of this window. For $|p|\gg\mu_F$, rapid oscillations across the window suppress this contribution faster than any inverse power of $|p|/\mu_F$, as follows from repeated integration by parts.
On the other hand, a logarithmic term in $D_{\Gamma'}$ is singular at $z=0$, where the window equals one. The leading large-$p$ term is therefore given by the four-dimensional Fourier transform of the logarithm itself
\begin{equation}
    \int \dd^4z\; e^{-ipz}\, \Omega_S(\mu_F z)\, \log(z^2p^2) = \mathcal{O}\!\left(\frac{1}{(p^2)^2}\right)\,.
    \label{eq:FT_log}
\end{equation}
Changing $\mu_F$ modifies the integrand only away from the singularity, where it is smooth, giving only contributions that vanish faster than any power of $|\mu_F|/p$.

In Landau gauge $\gamma_q^{(0)}=0$, so applying \cref{eq:FT_log} to the one-loop logarithm gives the leading contribution at this order, 
\begin{equation}
    \widetilde D_{\Gamma'}(p;\mu_F) \;\propto\; \frac{\alpha_s(|p|)\,\gamma_{\Gamma'}^{(0)}}{(p^2)^2}\,.
    \label{eq:Dtilde_LL}
\end{equation}
This contribution vanishes when $\gamma_{\Gamma'}^{(0)}=0$.

Beyond LL, higher orders can generate a $z$-dependence even for a bilinear with vanishing anomalous dimension. With $\alpha_z\equiv\alpha_s(\mu_z)$, the renormalisation-group solution reads
\begin{equation}
    D_{\Gamma'}(z;p) = C_{\Gamma'}(\alpha_z)\,
    \exp\left\{ -\int_{\alpha_z}^{\alpha_s(p)} \dd\alpha_s\,
    \frac{\gamma_q(\alpha_s)-\gamma_{\Gamma'}(\alpha_s)}{2\beta(\alpha_s)} \right\}\,,
    \label{eq:D_Gamma_all_order}
\end{equation}
where $C_{\Gamma'}(\alpha_z)=D_{\Gamma'}(z;\mu_z)$ is a finite matching coefficient, set to its tree-level value at LL.
Differentiating at fixed $p$ gives
\begin{equation}
    \frac{\dd D_{\Gamma'}}{\dd\log\mu_z^2}
    = \left[ \beta(\alpha_z)\,\frac{\dd\log C_{\Gamma'}(\alpha_z)}{\dd\alpha_z}
    + \frac{\gamma_q(\alpha_z)}{2}
    - \frac{\gamma_{\Gamma'}(\alpha_z)}{2} \right] D_{\Gamma'}\,.
    \label{eq:DGamma_short_distance_variation}
\end{equation}
The first two terms, arising from the running of the coupling inside the matching coefficient $C_{\Gamma'}$ and from the quark-field anomalous dimension, respectively, yield a $z$-dependence even when $\gamma_{\Gamma'}$ vanishes identically.
Since $\beta(\alpha_s)=\mathcal{O}(\alpha_s^2)$ and $C_{\Gamma'}=C_{\Gamma'}^{(0)}+\mathcal{O}(\alpha_s)$, the first contribution starts at $\mathcal{O}(\alpha_s^2)$. The same holds also for the second contribution, since we work in the Landau gauge, where $\gamma_q(\alpha_s) = \mathcal{O}(\alpha_s^2)$.

\paragraph{Long-distance factor.} The correlator in \cref{eq:H_Gamma_def} determines which states can propagate from the quark pair to the bilinear. It vanishes unless the two operators carry the same quantum numbers, which for non-singlet bilinears restricts the sum in \cref{eq:Gsub_factorised} to $\Gamma'=\Gamma$. 
Writing $\Omega_L(\mu_F\xi)=1-\Omega_S(\mu_F\xi)$ in~\cref{eq:H_Gamma_def} separates
$\mathcal H_{\Gamma\Gamma}(q;\mu_F)$ into the full two-point
correlator minus a short-distance subtraction.
The window $\Omega_S(\mu_F\xi)$ restricts the subtraction to $|\xi|\lesssim 1/\mu_F$, which is short compared with hadronic scales since $\Lambda_{\rm QCD}\ll\mu_F\ll|p|$. The Fourier transform over this finite range is regular at the hadronic poles, so $\mathcal H_{\Gamma\Gamma}(q;\mu_F)$ inherits their positions and residues from the full correlator.
Focusing for illustration on the contribution of light single-particle intermediate states to $\mathcal{H}_{\Gamma\Gamma}(q;\mu_F)$, its spectral representation can thus be written as
\begin{equation}
    \mathcal{H}_{\Gamma\Gamma}(q;\mu_F) \; \sim \sum_{H}
    \frac{\big\langle 0 \big| O_\Gamma^\dagger \big| H(\vec q) \big\rangle \big\langle H(\vec q) \big| O_\Gamma \big| 0 \big\rangle}{q^2 + m_H^2}\,.
    \label{eq:H_spectral}
\end{equation}
Here ``$\sim$'' indicates that only representative single-particle pole contributions are displayed. Multiparticle contributions and regular terms remain implicit, as well as numerical $\mathcal{O}(1)$ normalisation factors.
At the exceptional RI-MOM point $q=0$, the denominator reduces to $m_H^2$, so the size of the contribution is set by the hadronic scale rather than by the external momentum, and only matrix elements at zero momentum enter the sum.

Combining the two factors in \cref{eq:Gsub_factorised} and estimating the matrix elements in \cref{eq:H_spectral} in units of $\Lambda_{\mathrm{QCD}}$ yields
\begin{equation}
    \big[ \widehat{G}_\Gamma^{\mathrm{sublead}}(p) \big]_{a^0} \sim \sum_{H
    } \frac{w_H^{(\Gamma)}(p)\, \Lambda_{\mathrm{QCD}}^4}{(p^2)^2\, m_H^2}\,,
    \label{eq:G3p2sublead}
\end{equation}
with $w_H^{(\Gamma)}(p)$ a dimensionless weight depending on $\Gamma$, on $H$ and logarithmically on $p^2$. At LL in Landau gauge, this weight is proportional to
$\gamma_\Gamma^{(0)}$ by \cref{eq:Dtilde_LL} and therefore vanishes when $\gamma_\Gamma^{(0)}=0$. Comparing with $[\widehat{G}^{\mathrm{lead}}_\Gamma]_{a^0}\sim1/p^2$, the subleading term is suppressed by $\Lambda^2_{\mathrm{QCD}}/p^2$. Amputation multiplies 
by $p^2$ and preserves the ratio between leading and subleading terms, so that
\begin{equation}
\big[\mathcal E_\Gamma^{\rm sublead}(p)\big]_{a^0} \sim 
\sum_{H
} w_H^{(\Gamma)}(p)\, 
\frac{\Lambda_{\rm QCD}^4}{p^2\, m_H^2}\,.
    \label{eq:estimator_had_cont}
\end{equation}
For $m_H=\mathcal{O}(\Lambda_{\mathrm{QCD}})$, \cref{eq:estimator_had_cont} gives an $\mathcal{O}(\Lambda^2_{\mathrm{QCD}}/p^2)$ correction. This is the expected power in the scalar and tensor channels. The contamination can be larger for $S$ than for $T$ because $|\gamma_S^{(0)}|>|\gamma_T^{(0)}|$ and the states contributing to $\mathcal{H}_{SS}$ are lighter. In the pseudoscalar channel, the intermediate state can be a pion and $\langle0|O_P|\pi\rangle$ stays finite in the chiral limit, so that \cref{eq:estimator_had_cont} develops the well-known Goldstone pole $\propto \Lambda^4_{\mathrm{QCD}}/(p^2m_\pi^2)$~\cite{Martinelli:1994ty}, which diverges at fixed $p^2$ as $m_\pi\to0$ and is subtracted through \cref{Eq:chiral_val_vertexfit_P}. The vector and axial channels have $\gamma^{(0)}_V=\gamma^{(0)}_A=0$, so that the LL counting gives no contribution.

\subsubsection{Vector and axial channels}
\label{sec:WTI_protection}

Although the vanishing anomalous dimensions of the vector and axial
currents eliminate the LL contribution in \cref{eq:Dtilde_LL}, the OPE
still allows hadronic corrections at higher orders. The
Ward-Takahashi identities further constrain these corrections. For
the conserved current $O_{A_\mu}$ in the twisted basis at maximal
twist, corresponding to the physical vector charged channel, the forward Ward identity  relates the vertex to the momentum
derivative of the inverse quark propagator. With the vertex projector and
$Z_q$ defined in \cref{eq:ZV_proj,eq:Zq_RIprime_variant}, this gives
\begin{equation}
    \big[\mathcal E_A(p)\big]_{a^0}=Z_A^{-1}\,.
    \label{eq:EA_WTI}
\end{equation}
Together with automatic $\mathcal O(a)$ improvement, this yields
$Z_A^{\mathrm{RI}}=Z_A^{\mathrm{WI}}+\mathcal O(a^2)$,
which we test numerically in \cref{sec:RIvsWI}.

The forward identity for $O_{V_\mu}$, corresponding to the physical axial charged channel, also involves the pseudoscalar vertex, whose contribution can remain finite in the chiral limit.
Within the OPE power counting of \cref{sec:subleading_had}, this can give an $\mathcal O(\alpha_s^2)$-suppressed $1/p^2$ correction of hadronic nature.
As discussed below, in practice we do not observe any statistically significant $1/p^2$ behaviour in the estimator $\mathcal{E}_V(p)$ after extrapolation to the chiral limit. This suggests that this residual finite hadronic contamination is strongly suppressed over the range of $p^2$ explored in our analysis.

We derive these constraints from the Ward-Takahashi identities and
discuss their implications for both channels in \cref{app:WTI_protection}.

\subsubsection{Discretisation effects}
\label{sec:latt_subleading}

We now restore the lattice spacing using Symanzik effective field theory~\cite{Luscher:1996sc}. At maximal twist the leading corrections to the quantities considered here are of $\mathcal{O}(a^2)$, since the $\mathcal{O}(a)$ terms cancel automatically~\cite{Frezzotti:2003ni}. A complete off-shell Symanzik expansion of $\langle\chi_u(x)O_\Gamma(0)\bar\chi_d(y)\rangle$ would involve many gauge-variant operators in fixed Landau gauge and is beyond our scope. For the present power counting, it is sufficient to consider derivative corrections to the external quark fields,
\begin{equation}
    \chi(x)
    \longrightarrow
    \chi(x)
    + a\,c_1\,\slashed{\partial}\chi(x)
    + a^2\,c_2\,\partial^2\chi(x)
    + \ldots\,,
    \label{eq:symanzik_field_exp}
\end{equation}
and similarly for $\bar\chi$. In momentum space these generate relative corrections of order $\mathcal{O}(a^2p^2)$.

Their effect depends, however, on whether they multiply the leading short-distance contribution or the subleading hadronic one. Writing $\Delta_{\mathrm{latt}}\mathcal{E}_\Gamma \equiv\mathcal{E}_\Gamma-[\mathcal{E}_\Gamma]_{a^0}$, we distinguish:

\begin{enumerate}
    \item \emph{Short-distance artefacts.}
    Acting on $[\widehat G_\Gamma^{\mathrm{lead}}]_{a^0}\sim1/p^2$, the Symanzik corrections generate terms of the form
    \begin{equation} \Delta_{\mathrm{latt}}^{\mathrm{pert}} \mathcal{E}_\Gamma(p) = \mathcal{O}(a^2p^2) + \mathcal{O}\big[a^2p^2\log(a^2p^2)\big] + \mathcal{O}(a^4p^4) +\ldots\,. \label{eq:pert_artefacts} 
    \end{equation}
    These terms originate from short-distance physics and their coefficients are perturbatively calculable, so they can be subtracted using lattice perturbation theory, as described in \cref{Strategy}.

    \item \emph{Long-distance artefacts.}
    Acting instead on $[\widehat G_\Gamma^{\mathrm{sublead}}]_{a^0} \sim\Lambda_{\mathrm{QCD}}^4/[(p^2)^2m_H^2]$, the same relative
    correction gives
    \begin{equation}
        \Delta_{\mathrm{latt}}
        \widehat G_\Gamma^{\mathrm{sublead}}(p)
        \sim
        \frac{a^2\Lambda_{\mathrm{QCD}}^4}
             {p^2m_H^2}\,,
        \label{eq:a2G3p2sublead}
    \end{equation}
    and after amputation
    \begin{equation}
        \Delta_{\mathrm{latt}}^{\mathrm{had}}
        \mathcal{E}_\Gamma(p)
        \sim
        \frac{\Lambda_{\mathrm{QCD}}^2}{m_H^2}
        \left\{
            \mathcal{O}\big[(a\Lambda_{\mathrm{QCD}})^2\big]
            +
            \mathcal{O}\big[(a\Lambda_{\mathrm{QCD}})^2
            \log(a^2p^2)\big]
        \right\}.
        \label{eq:estimator_nonpert_artifact}
    \end{equation}
\end{enumerate}

Unlike the continuum hadronic contamination, the contribution in \cref{eq:estimator_nonpert_artifact} does not decrease with increasing $p^2$ at fixed lattice spacing. Its coefficient contains long-distance matrix elements and is therefore not easily accessible to lattice perturbation theory, so it must instead be controlled through the continuum extrapolation.%
\footnote{In principle it would be possible to soften this kind of lattice artifact, stemming from off-shell external quark states, by carrying out an $\mathcal{O}(a^2)$ off-shell improvement of both the lattice action and the quark field operators, at least to some fixed order in perturbation theory, and then evaluating the RC-estimators in such an improved framework.}
Logarithms of $a^2p^2$ can appear in both the short- and long-distance artefacts. The distinction is that in the former their coefficients are perturbatively calculable, whereas in the latter they multiply non-perturbative hadronic matrix elements.

\subsubsection{Summary and comparison with RI-SMOM}
\label{sec:summary_rismom}

Collecting our results, the RI-MOM estimator at large momentum has the structure
\begin{equation}
    \mathcal{E}_\Gamma(p) = \underbrace{Z_\Gamma^{-1}(\mu)}_{\text{target RC}}
    + \underbrace{\sum_H w_H^{(\Gamma)}(p)\, \frac{\Lambda_{\rm QCD}^4}{p^2m_H^2}}_{\substack{\text{continuum hadronic}\\\text{contamination}}}
    + \underbrace{\Delta_{\mathrm{latt}}^{\mathrm{pert}} \mathcal{E}_\Gamma(p)}_{\substack{\text{short-distance}\\\text{artefacts}}}
    + \underbrace{\Delta_{\mathrm{latt}}^{\mathrm{had}} \mathcal{E}_\Gamma(p)}_{\substack{\text{long-distance}\\\text{artefacts}}}
    + \ldots \, ,
    \label{eq:estimator_full_summary}
\end{equation}
where the second term is absent for $A$ by \cref{eq:EA_WTI},
$\mathcal{O}(\alpha_s^2(p))$-suppressed for $V$ and enhanced by $1/m_\pi^2$ for $P$.
The continuum contamination is reduced by working at large $p^2$ and the short-distance artefacts can be subtracted, while the long-distance artefacts require a continuum extrapolation. 
It should be noted that among the long-distance artefacts in \cref{eq:estimator_nonpert_artifact} the term of 
$\mathcal{O}\big[(a\Lambda_{\mathrm{QCD}})^2 \log(a^2p^2)\big] $
can be removed by large-$p^2$ momentum fits exploiting its $\log (a^2p^2)$-dependence. Instead the term of $\Delta_{\mathrm{latt}}^{\mathrm{had}}
\mathcal{E}_\Gamma(p)$, that is
$\mathcal{O}\big[(a\Lambda_{\mathrm{QCD}})^2\big] $, remains
in principle as a cutoff effect in the RI-MOM estimate of
the quark bilinear RC $Z_\Gamma$ ($\Gamma \neq A$). No such
long-distance lattice artifact can of course occur in the RI-MOM
determination of $Z_q$.

For comparison, the RI-SMOM scheme~\cite{Sturm:2009kb} uses non-exceptional
kinematics,
\begin{equation}
    p_1^2=p_2^2=q^2=P^2\,,
    \label{eq:smom_kinematics}
\end{equation}
so that a non-zero momentum flows through the operator. The long-distance
factor is then probed at $q^2=P^2$ rather than at $q=0$, replacing the
exceptional hadronic denominator $1/m_H^2$ by $1/(P^2+m_H^2)$. Consequently,
\begin{equation}
    \big[\mathcal{E}^{\mathrm{sublead}}_\Gamma(P)\big]_{a^0}^{\mathrm{SMOM}}
    \sim
    \frac{\Lambda_{\mathrm{QCD}}^4}
         {P^2(P^2+m_H^2)}
    \sim
    \frac{\Lambda_{\mathrm{QCD}}^4}{P^4}
    \qquad
    (P^2\gg\Lambda_{\mathrm{QCD}}^2)\,,
\end{equation}
showing the stronger infrared suppression of non-exceptional kinematics. In
particular, the $1/m_\pi^2$ enhancement of the pseudoscalar channel is absent.
Long-distance discretisation effects are suppressed for the same reason, namely
\begin{equation}
    \big[\Delta_{\mathrm{latt}}^{\mathrm{had}} \mathcal{E}_\Gamma(P)\big]^{\mathrm{SMOM}} \sim
    \frac{a^2\Lambda^4_{\mathrm{QCD}}}{P^2+m_H^2} + \frac{a^4 P^2\,\Lambda^4_{\mathrm{QCD}}}{P^2+m_H^2} + \ldots
    \;\xrightarrow[\;P^2\gg m_H^2\;]{}\;
    \frac{a^2\Lambda^4_{\mathrm{QCD}}}{P^2} + \mathcal{O}\big[(a\Lambda_{\mathrm{QCD}})^4\big]\,,
    \label{eq:nonpert_artifact_smom}
\end{equation}
possibly enhanced by logarithms of $a^2P^2$ as discussed above. The first term now {\it decreases} with the momentum scale, and the momentum-independent piece that survives at large $P^2$ is of $\mathcal{O}[(a\Lambda_{\mathrm{QCD}})^4]$ rather than $\mathcal{O}[(a\Lambda_{\mathrm{QCD}})^2]$. 

These asymptotic estimates nevertheless assume $p^2, P^2 \gg \Lambda^2_{\mathrm{QCD}}$. As the renormalisation scale approaches the hadronic region the power counting breaks down in both schemes, and hadronic contaminations and non-perturbative cutoff effects must be studied and disentangled explicitly.
\section{Numerical determination of the renormalisation constants}
\label{sec:RCS_numerical}

In this section, we describe the non-perturbative numerical determination of the bilinear RCs in the RI\textquotesingle-MOM scheme. Since different operators are affected by distinct hadronic contaminations and cut-off effects, we discuss the strategy for extracting each RC. For each value of $\beta$, the final estimate of a given RC is obtained by performing an appropriate fit as a function of $p^2$.

In this calculation, we employ five sets of $N_f = 4$ ensembles with lattice spacings ranging from $0.091~\mathrm{fm}$ to $0.049~\mathrm{fm}$. For each value of $\beta$, the relevant Green’s functions are computed in a partially quenched setup. Specifically, we consider four values of the sea-quark mass, $a\mu_{\rm sea}$ (see~\cref{tab:sim_details}), and for each of these we evaluate the correlators using nine different valence-quark masses, $a\mu_{\rm val}$.

For each of the five sets of $N_f=4$ ensembles used in this study, the employed valence-quark masses are:
\begin{align}
a \mu_{\mathrm{val}}^{\mathrm{A}} & = \{\bm{0.0060},~\bm{0.0080},~\bm{0.0100},~\bm{0.0115},~0.0130,~0.0150,~0.0170,~0.0190,~0.0210\}~,\nonumber\\
a \mu_{\mathrm{val}}^{\mathrm{B}} & = \{0.0050,~\bm{0.0060},~\bm{0.0075},~\bm{0.0090},~\bm{0.0100},~0.0110,~0.0130,~0.0150,~0.0170\}~,\nonumber\\
a \mu_{\mathrm{val}}^{\mathrm{C}} & = \{0.0040,~\bm{0.0050},~\bm{0.0065},~\bm{0.0080},~\bm{0.0095},~0.0110,~0.0125,~0.0140,~0.0155\}~,\nonumber\\
a \mu_{\mathrm{val}}^{\mathrm{D}} & = \{0.0035,~\bm{0.0040},~\bm{0.0050},~\bm{0.0065},~\bm{0.0080},~0.0090,~0.0100,~0.0110,~0.0120\}~,\nonumber\\
a \mu_{\mathrm{val}}^{\mathrm{E}} & = \{0.0030,~\bm{0.0035},~\bm{0.0043},~\bm{0.0056},~\bm{0.0070},~0.0080,~0.0085,~0.0095,~0.0105\}~. \nonumber
\end{align}
The boldfaced entries indicate the valence-quark masses that match the corresponding sea-quark masses.\,\footnote{Note that in the case of ensemble B, the matching is only approximate: the simulated sea-quark mass is $a\mu^{\rm sea} = 0.0088$, which is close to but does not exactly coincide with any of the chosen valence masses.}

Quark propagators and bilinear Green's functions are calculated at a large number of lattice momenta. Having employed antiperiodic boundary conditions in the temporal direction, the lattice momenta take the form
\begin{align}
    a p=\frac{2\pi}{L} \bigg\{ \frac{L}{T}\bigg(\frac{1}{2}+n_t\bigg),\, n_x,\, n_y,\, n_z\bigg\}  \,,
\end{align}
with $n_i \in \mathbbm{Z}$, while $L$ and $T$ denote the spatial and temporal extents of the lattice, respectively. The values of $n_i$ are taken to be isotropic in the spatial directions, i.e. $n_x=n_y=n_z=n$, with the values of $n$ and $n_t$ chosen in such a way that, at each lattice spacing, the physical momenta range from ${\sim}1.9~\gev$ to ${\sim}7.0~\gev$. In particular, we choose $n_t \in[1, 16]$ and $n \in [2, 8]$.

On each ensemble, we employed a total of $N_{\rm confs}=30$  configurations. In order to mitigate autocorrelation, configurations were separated by 40--80 MDUs, depending on the ensemble. 
The statistical analysis carried out is based on jackknife resampling. Furthermore, at each step of the data analysis, we take into account possible systematic uncertainties, and we propagate them in a way that preserves the correlation among observables. It is straightforward to show that, given a jackknife distribution $f$ with expectation value $\mathbb{E}(f) = \langle f \rangle$, the modified distribution  is
\begin{align}
    F = \langle f \rangle  + \kappa_f \, (f-\langle f \rangle)\,.
\end{align}
where $\kappa_f>0$ is a real tunable parameter that preserves the expectation value, i.e., $\langle F \rangle = \langle f \rangle$.
Furthermore, the covariance between two such modified distributions $F$ and $G$, corresponding to original jackknife samples $f$ and $g$, is simply rescaled as
\begin{align}
\mathrm{Cov}(F, G) = \kappa_f \kappa_g\, \mathrm{Cov}(f, g)\,.
\end{align}
This implies that the correlation between $F$ and $G$ remains unchanged from that of the original distributions $f$ and~$g$.
In the case $f = g$, we obtain the variance $\mathrm{Var}(f) = \mathrm{Cov}(f,f) = \sigma_f^2$. To incorporate an additional systematic uncertainty $\sigma_{\mathrm{sys}}$, we choose
\begin{align}
\kappa_f = \sqrt{1 + \frac{\sigma_{\mathrm{sys}}^2}{\sigma_f^2}}\,,
\end{align}
so that the resulting modified distribution $F$ has total variance
\begin{align}
\sigma_F^2 = \sigma_f^2 + \sigma_{\mathrm{sys}}^2\,.
\end{align}

In the following, we describe the procedure to extract our final results for $Z_q$ and $Z_{\Gamma}$ at each $\beta$, starting from the lattice estimators of the quark RC and the bilinear vertices as defined in \cref{eq:lattice_estimators}.

\subsection{Subtraction of one-loop discretisation effects}
\label{subsec:artefacts}

\begin{figure}[tbh]
\centering
\includegraphics[width=1.0\textwidth]{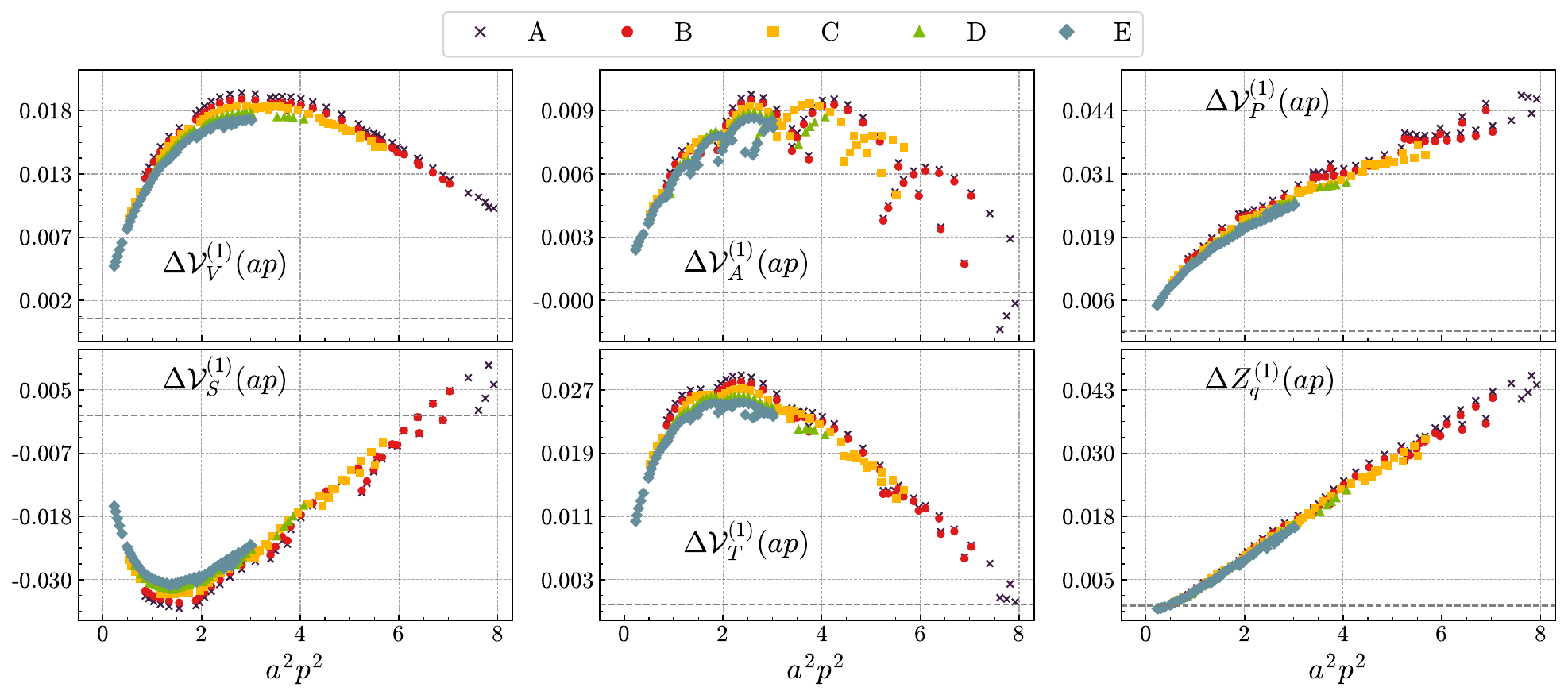}
\caption{ One-loop discretisation effects in the quark-field RC, $\Delta Z_q^{(1)}(ap)$, and in the projected bilinear vertex functions, $\Delta\mathcal{V}_{\Gamma}^{(1)}(ap)$, shown as functions of $a^2p^2$ for the five lattice spacings corresponding to ensembles A--E.}
\label{fig:artefacts}
\end{figure}

\begin{figure}[tbh!]
\centering
\includegraphics[width=1.0\linewidth]{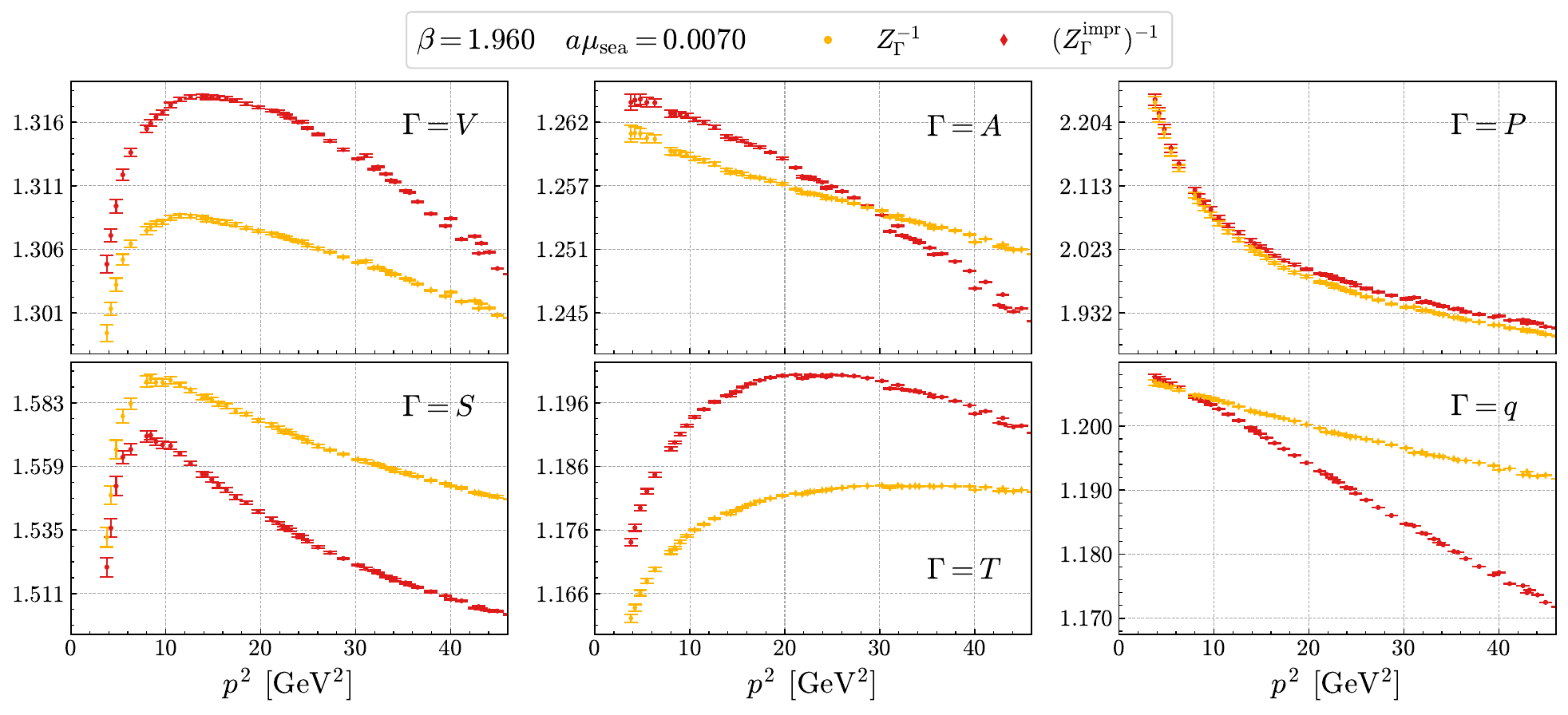}
\caption{ 
Comparison of inverse RC estimators for quark-field and bilinear operators before (yellow circles) and after (red diamonds) applying the subtraction of perturbative one-loop discretisation effects (see \cref{Eq:Zq_sub,Eq:VG_sub}). The data are at the unitary point $\mval=\msea$ for the largest sea mass $a\msea=0.0070$ at the finest lattice spacing (E ensemble) and evolved at the reference scale $\mu_{\mathrm{ref}}^2=21\,\gev^2$.
}
\label{Fig:oneloopsub1}
\end{figure}

The non-perturbative determinations of the RCs are improved by subtracting the one-loop discretisation effects calculated in lattice perturbation theory at $\mathcal{O}(g^2)$, as discussed in \cref{Strategy}. 
\Cref{fig:artefacts} shows the momentum dependence of the one-loop
discretisation effects defined in \cref{Eq:Zq_sub,Eq:VG_sub},
$\Delta Z_q^{(1)}(ap)$ for the quark-field RC and
$\Delta\mathcal{V}_{\Gamma}^{(1)}(ap)$ for the bilinear vertex functions. As expected, when $a^2p^2 \rightarrow 0$, the corrections $\Delta Z_q^{(1)} (ap)$ and $\Delta \mathcal{V}_{\Gamma}^{(1)} (ap)$ approach zero.
In \cref{Fig:oneloopsub1} we compare the raw data (yellow circles) with the improved data (red diamonds) obtained after subtracting the one-loop lattice artefacts. The data shown correspond to the unitary point where $\mval=\msea$, for the largest sea-quark mass at the finest lattice spacing (E ensembles). The RC estimators are evolved to the common reference scale $\mu_{\mathrm{ref}}^2=21~\gev^2$ to remove the curvature arising from their anomalous dimensions. 
We observe that the subtraction generally reduces the dependence of the RCs on $a^2p^2$, with the exception of $Z_P$, and effectively mitigates $O(4)$-symmetry-breaking effects, such as those proportional to $a^2\sum_\mu p_\mu^4/p^2$. Residual curvature can arise from higher-order discretisation effects not removed by the one-loop subtraction, from hadronic contaminations scaling as inverse powers of $p^2$, and from truncation effects associated with the finite-order perturbative evolution to the reference scale.
In particular, the approximately linear behaviour of $Z_q^{-1}$ and $Z_A^{-1}$ as functions of $a^2p^2$ indicates that no sizeable $1/p^2$ contamination is present in these estimators over the momentum range considered. A more pronounced curvature is instead visible in the $Z_V^{-1}$ estimator at finite quark mass and is compatible with the presence of a hadronic power correction. Notably, this curvature is strongly reduced after the chiral extrapolation and is no longer statistically significant in the chirally extrapolated data, as discussed below. 

\subsection{Extrapolations to the chiral limit}
\label{subsec:chiral}

In order to extrapolate the quark field RC $Z_q$ and the bilinear vertices $\mathcal{V}_{\Gamma}$ to the chiral limit in our partially quenched setup, we divide the extrapolation into two steps. First, we extrapolate the vertices in the valence quark mass $a\mval$ at fixed $a\msea$. Then, we form the inverse RCs $Z_{\Gamma}^{-1}$ according to the RI-MOM condition \cref{eq:RIcondGamm} (see \cref{eq:ZO_impr,eq:Zq_impr} for the improved version) and extrapolate them to $a\msea\to 0$.

We extrapolate the subtracted data by a linear fit in the quark mass, and include a term proportional to $1/\mval$ in the case of $\mathcal{V}_P$ to account for the contamination of the Goldstone boson, as discussed in~\cref{sec:RCS_RIMOM}. To avoid unwanted effects of the partially quenched setup, we  perform the valence chiral extrapolation using only the data computed at values of $\mval$ such that
\begin{equation}
    \mval/\msea \geq \rho_\mu\,,
\label{eq:rhomu}
\end{equation}
with the exception of the vertex $\mathcal{V}_P$, where this condition is relaxed to include all available values of $\mval$ and increase sensitivity to the Goldstone boson pole. The parameter $\rho_\mu$ is fixed to $\rho_\mu =1.0$, which allows us to have at least five data points.
Given the strong correlation among data points, and to avoid underestimating the uncertainty in the extrapolation, we repeat the fit excluding the data corresponding to the heaviest and the two heaviest $\mu_{\mathrm{val}}$ values. Additionally, we perform the same procedure using the lower value of the cut $\rho_\mu = 0.75$, which has the effect of adding at least one valence mass lower than $\msea$. Defining $x_k$ as the set of all fit results, with $x_1$ corresponding to the case $\rho_\mu=1$ and all selected valence masses retained, and $x_{k}$ with $k>1$ corresponding to fit variations, we estimate the systematic uncertainty in the valence chiral extrapolation as
\begin{equation}
    \sigma_{\rm sys} \equiv \max_{k}\abs{x_1 - x_k}\;.
\end{equation}
\begin{figure}[!htbp]
\centering
\includegraphics[width=0.99\linewidth]{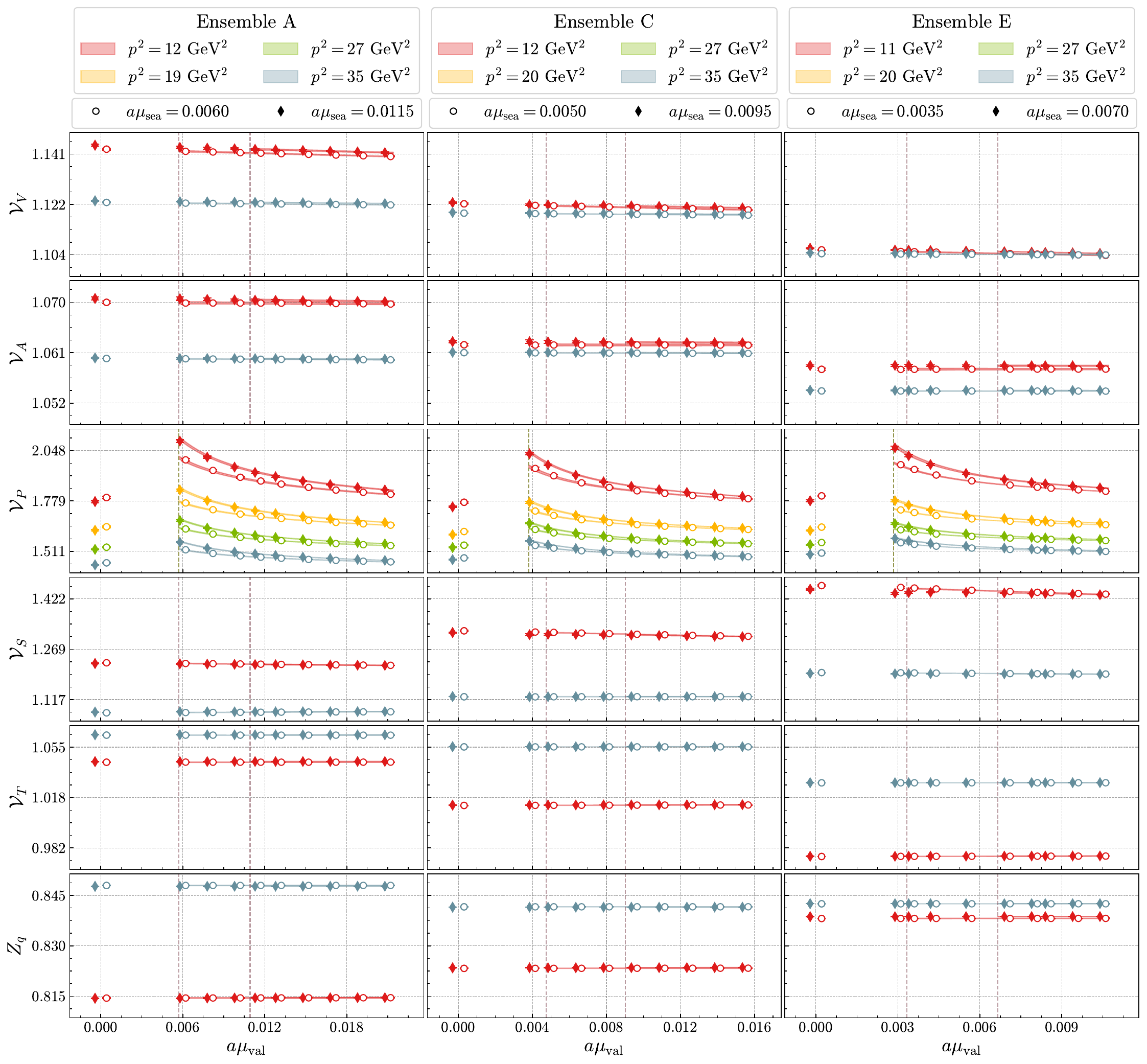}
\includegraphics[width=0.8\linewidth]{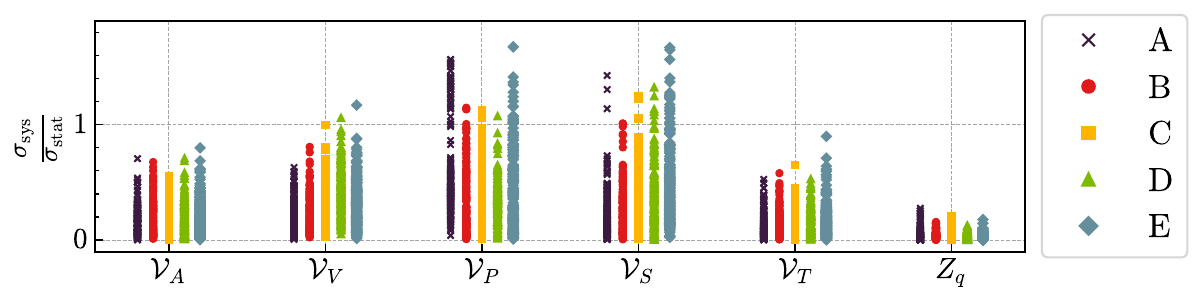}
\caption{  
(Top) Valence chiral fits of the lattice estimators of the bilinear-operator vertices, one operator per row, according to the ansatz of \cref{Eq:chiral_val_Zqfit,Eq:chiral_val_vertexfit,Eq:chiral_val_vertexfit_P}. Results are shown for ensembles A, C and E in the left, middle, and right panels, respectively. Different colours correspond to different values of $p^2$. Circles and diamonds denote the lightest and heaviest sea masses, respectively. To improve marker visibility, we slightly shift the data for different sea masses along the horizontal axes. The vertical dashed lines mark $\mu_{\rm val}=\mu_{\rm sea}$, the boundary of the $\rho_\mu=1$ cut on the valence masses; see \cref{eq:rhomu}. (Bottom) Distribution of the ratio $\sigma_{\mathrm{sys}}/\sigma_{\mathrm{stat}}$ in the valence-chiral fits for the quark-field RC and for all bilinear-operator vertices. Different colours correspond to different ensembles.
}
\label{Fig:val_chiral}
\end{figure}
The systematic error is then added in quadrature to the statistical error. In the top panel of \cref{Fig:val_chiral}, we present a set of valence chiral fits for each bilinear operator. Specifically, we show the fits at both the smallest and largest sea quark masses (circles and diamonds, respectively) across different values of $p^2$ for the coarsest, an intermediate, and the finest ensemble. 
In the bottom panel of \cref{Fig:val_chiral}, we show the distribution of the ratio $\sigma_{\mathrm{sys}}/\sigma_{\mathrm{stat}}$ for each ensemble and for each bilinear operator. In the case of $Z_q$, the systematic uncertainty associated with each valence chiral fit is always smaller than $0.3\,\sigma_{\mathrm{stat}}$. For $\mathcal{V}_{V}$, $\mathcal{V}_{A}$, and $\mathcal{V}_{T}$, more than $80\%$ of the valence chiral fits exhibit a systematic uncertainty smaller than half of the statistical one, and in almost all cases it is smaller than the statistical uncertainty. Finally, for $\mathcal{V}_{S}$ and $\mathcal{V}_{P}$, the systematic uncertainty exceeds the statistical one in fewer than $10\%$ of the fits.
As expected, the dependence on the valence masses is very mild, except for the pseudoscalar vertex, where the presence of the $1/a\mval$ pole obscures this behaviour. Furthermore, the figure also shows that the slopes decrease in magnitude as the momentum increases.

For the sea chiral fits, we perform both constant and linear fits, following the strategy outlined in \cref{Strategy} and \cref{Eq:chiral_sea_vertexfit}. The corresponding results are then combined using a procedure similar to the one introduced in Ref.~\cite{EuropeanTwistedMass:2014osg}. For completeness, we briefly summarise this method in a general form, as it will also be employed to combine the momentum-fit results discussed in \cref{sec:momentum_fits}.
Denoting by $x_k^{(j)}$ the result of fit $k$ on jackknife sample $j$, and by $x_k$ its central value, we construct the model-averaged jackknife samples as $x^{(j)}=\sum_k\omega_k x_k^{(j)}$, keeping the weights $\omega_k$ fixed at their central values.
The statistical uncertainty, $\sigma_{\rm stat}$, is determined from the jackknife
variance of $x^{(j)}$, thereby retaining the correlations
among the different fits. The systematic uncertainty, $\sigma_{\rm syst}$, is
estimated from the weighted spread of the central fit results.
The resulting central value and total uncertainty are
\begin{equation}
  x = \sum_k \omega_k x_k,\qquad
  \sigma_x^2 = \sigma_{\mathrm{stat}}^2+\sigma_{\mathrm{syst}}^2,\qquad
  \sigma_{\mathrm{syst}}^2 =
  \sum_k \omega_k (x_k-x)^2\,.
  \label{eq:averaging}
\end{equation}
In what follows, we refer to this procedure as BAIC averaging, since the normalised weights $\omega_k$ are determined from the Bayesian Akaike Information Criterion (BAIC) \,\cite{Neil:2022joj}, namely
\begin{equation}
\omega_k \propto \mbox{exp}[-(\chi_k^2 - 2 N_{\mathrm{dof}}) / 2]~ , ~
\label{eq:AIC}
\end{equation}
where $\chi_k^2$ is the value of the $\chi^2$ variable for the $k$-th computation, $N_{\mathrm{dof}} = N_{\mathrm{data}} - N_{\mathrm{par}}$ is the number of degrees of freedom in the fit. The weights are normalised such that $\sum_k\omega_k=1$.
\begin{figure}[!htbp]
\centering
\includegraphics[width=0.99\linewidth]{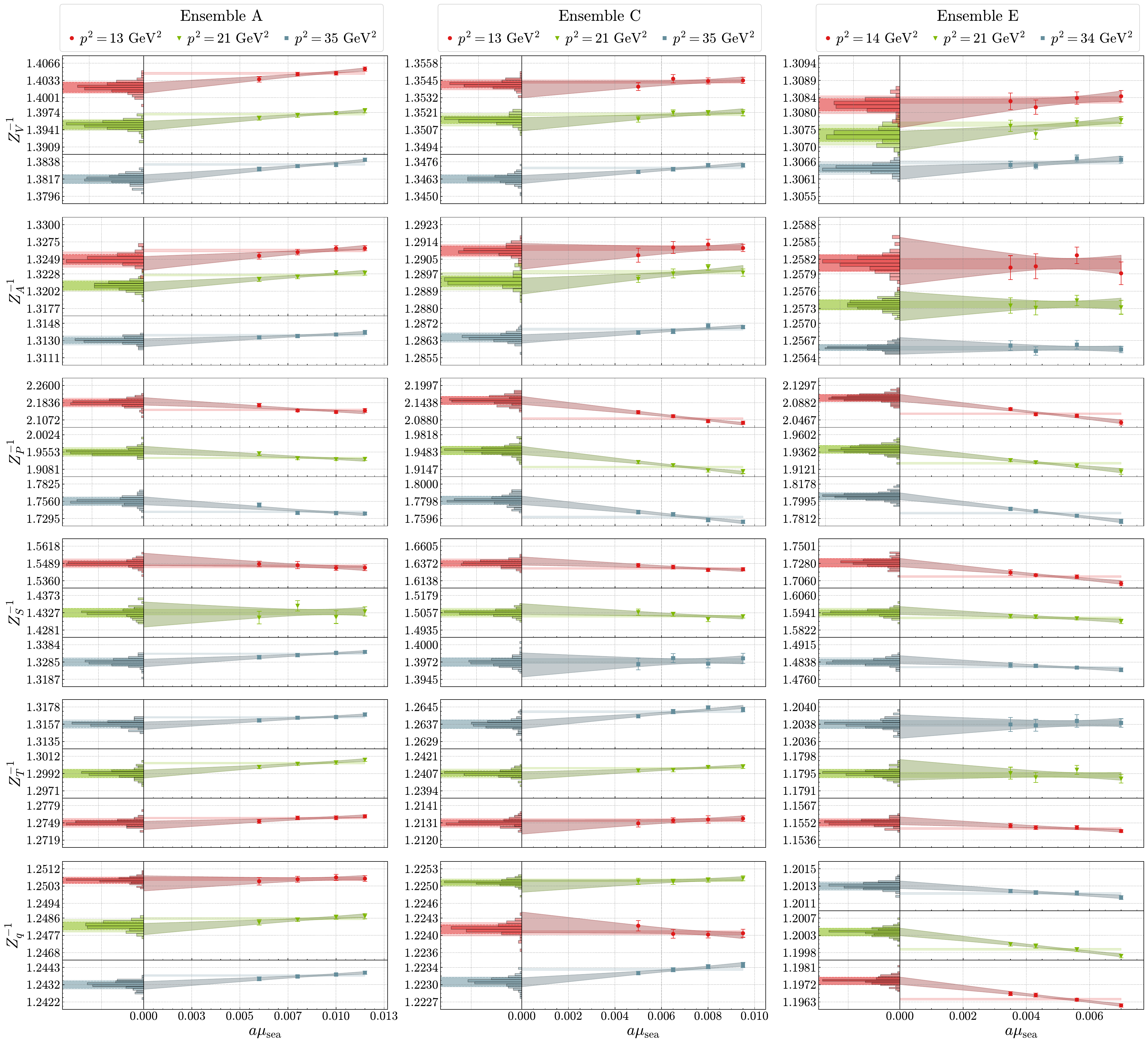}
\includegraphics[width=0.8\linewidth]{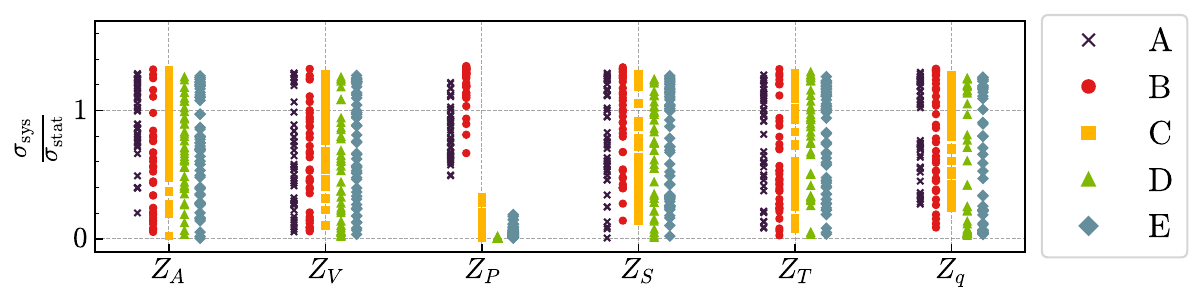}%
\caption{
(Top) For all quark-field and bilinear inverse RC estimators, we show fits for the sea-quark mass extrapolation using the Ansatz of \cref{Eq:chiral_sea_vertexfit_q,Eq:chiral_sea_vertexfit} for the ensembles A, C and E. As an example, results at $p^2 \simeq 13, 21, 35~\gev^2$ are shown with three different colours and markers; for each colour, the lightest shade represents the constant fit, and the darkest the linear fit. In the leftmost part of each subpanel, we show the histogram of the results weighted by the BAIC, according to \cref{eq:AIC}. The darkest band with a dashed line indicates statistical errors only, while the lightest band with a solid line includes both statistical and systematic uncertainties.
(Bottom) Distribution of the ratio $\sigma_{\mathrm{sys}}/\sigma_{\mathrm{stat}}$ in the sea-chiral fits for the quark-field RC and for all bilinear-operator vertices. Different colours correspond to different ensembles.
}
\label{Fig:sea_chiral}
\end{figure}
 
In the top panel of \cref{Fig:sea_chiral}, for all the RCs and for three representative values, $p^2 \simeq 13, 21, 35~\gev^2$, we show the results of the individual fits (right part of each panel) together with their BAIC combination (histogram and horizontal bands). In all cases except the pseudoscalar RC, the dependence on the sea-quark mass is quite mild, and the data can be consistently described by either a constant or a linear fit. To avoid any bias, we adopt the BAIC combination throughout: in cases where the constant fit is not appropriate, it receives a small weight, and the final result is effectively given by the linear fit. As shown in the bottom panel of \cref{Fig:sea_chiral}, the systematic error arising from this procedure is always smaller than $1.2$ times the statistical error for each ensemble and RC, so that the total error never exceeds $1.6$ times the statistical error.

\subsection{Evolution to a common reference scale}
\label{sec:evolution}
Before performing the momentum fits required to remove the $p$-dependent lattice artefacts, we evolve all RCs to a common reference scale $\mu_{\mathrm{ref}}^2 = 21~\mathrm{GeV}^2$. 
This scale is chosen to lie in a region where perturbation theory is expected to be reliable and where the sensitivity to discretisation effects is enhanced, enabling their isolation and removal through an appropriate fit in $p^2$, while remaining below the lattice UV cutoff $(\pi/a)^2$.
This procedure disentangles discretisation effects from the physical dependence on $p^2 = \mu^2$ of the renormalised scale-dependent operators. 
This is done using the five-loop QCD beta function and the anomalous dimensions $\gamma_\Gamma$ of the relevant operators, evaluated at five-loop order for $Z_q$, $Z_P$ and $Z_S$, and at four-loop order for $Z_T$~\cite{Chetyrkin:1999pq, Gracey:2003yr, Chetyrkin:2017bjc, Gracey:2022vqr, Gracey:2022vjc}. 
We define the corresponding evolution function by
\begin{equation}
    Z_{\Gamma}(\mu_{\rm ref}^2) = U_\Gamma(\mu_{\rm ref}^2,\mu^2; \Lambda_{\rm QCD}) \, Z_{\Gamma}(\mu^2)\;,
\end{equation}
where
\begin{equation}
    U_\Gamma(\mu_{\rm ref}^2,\mu^2;\Lambda_{\rm QCD}) = \exp\left\{ -\int_{\alpha_s(\mu)}^{\alpha_s(\mu_{\rm ref})} \!\dd\alpha_s \,\frac{\gamma_\Gamma(\alpha_s)}{2\beta(\alpha_s)} \right\}\,,
\end{equation}
with the anomalous dimension $\gamma_\Gamma(\alpha_s)$ and the QCD $\beta$ function defined in~\cref{eq:anom_dim_expansion}.
The dependence of the evolution function on $\Lambda_{\rm QCD}$ enters via the strong coupling constant $\alpha_s(\mu)$. In this work, we adopt the value quoted by FLAG for $N_f=4$ flavours,  $\Lambda_{\rm QCD} = \Lambda_{\overline{\rm MS}}^{(4)} = 295(10)~{\rm MeV}$~\cite{FlavourLatticeAveragingGroupFLAG:2024oxs, DallaBrida:2022eua, Petreczky:2020tky, Ayala:2020odx, Bazavov:2019qoo, Cali:2020hrj, Bruno:2017gxd, Chakraborty:2014aca, McNeile:2010ji, PACS-CS:2009zxm, Maltman:2008bx}.

In order to estimate a systematic uncertainty associated with the incomplete knowledge of the anomalous dimensions of the operators, we denote by $U_\Gamma^{(\ell)}(\mu_{\rm ref}^2,\mu^2; \Lambda_{\rm QCD})$ the evolution function evaluated at $\ell$ loops and define the following error
\begin{equation}
    \Delta U_\Gamma^{(\ell)}(\mu^2) = 
    \begin{cases}
        \ \Big|{ \, U_\Gamma^{(\ell)}(\mu_{\rm ref}^2,\mu^2; \Lambda_{\rm QCD}) - U_\Gamma^{(\ell-1)}(\mu_{\rm ref}^2,\mu^2; \Lambda_{\rm QCD}) \, }\Big| \,, \quad \mu^2 > \mu^2_{\rm ref}\\[5pt]
        \ \Big|{ \, U_\Gamma^{(\ell)}(\mu_{\rm ref}^2,\mu^2; \Lambda_{\rm QCD}) - U_\Gamma^{(\ell-2)}(\mu_{\rm ref}^2,\mu^2; \Lambda_{\rm QCD}) \, }\Big| \,, \quad \mu^2 < \mu^2_{\rm ref}
    \end{cases}\;.
\label{Eq:evo_err1}
\end{equation}
Here we use the central value of $\Lambda_{\rm QCD}$, with $\ell=5$ for $\Gamma=q,P,S$ and $\ell=4$ for $\Gamma=T$.
This prescription assigns a more conservative truncation uncertainty at low $p^2=\mu^2$, where perturbation theory is expected to be less reliable.

\begin{figure}[!htbp]
\centering
\includegraphics[width=0.9\linewidth]{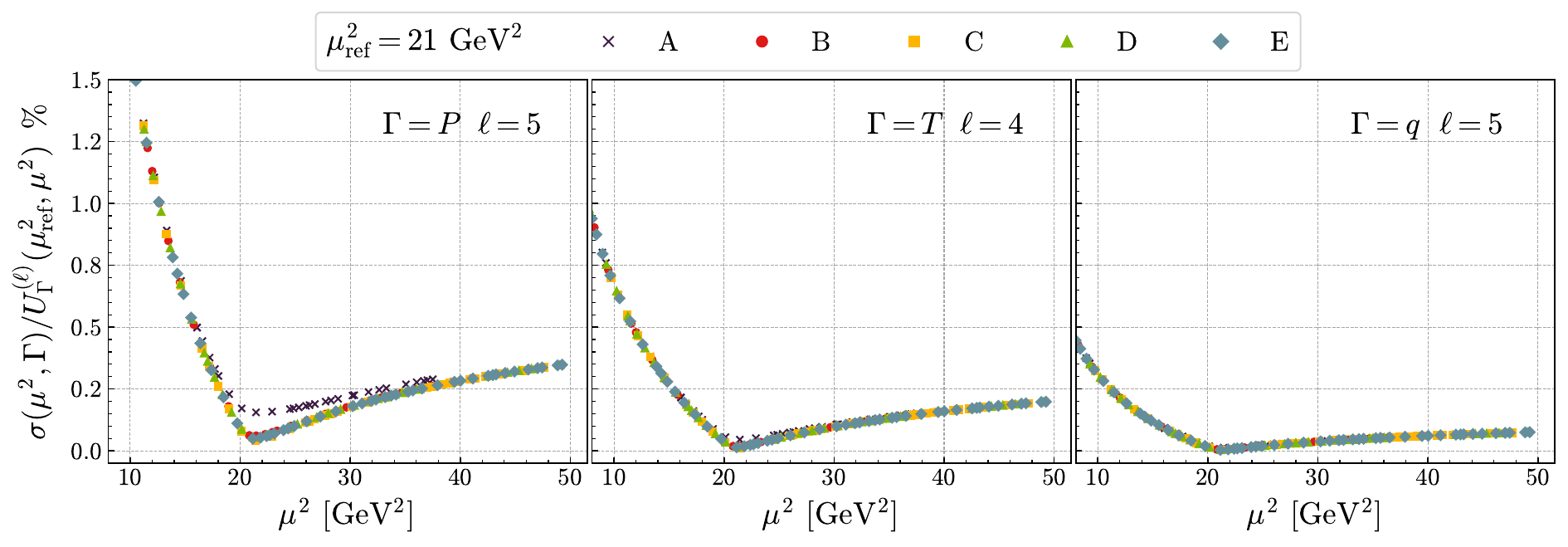}
\caption{
Relative systematic uncertainty of the evolution functions $U_\Gamma(\mu_{\rm ref}^2,\mu^2)$, with $\mu_{\mathrm{ref}}^2=21\,\gev^2$, as a function of the initial scale $\mu^2$ for $\Gamma=P$, $T$ and $q$. The contributions associated with the truncation of the anomalous dimensions, $\Delta U_\Gamma^{(\ell)}$, and with the uncertainty on $\Lambda_{\rm QCD}$, $\Delta U_\Gamma^{(\Lambda)}$, are estimated according to \cref{Eq:evo_err1,Eq:evo_err2} and combined in quadrature. }
\label{Fig:evo_err}
\end{figure}

In addition, to also estimate systematic effects in the evolution factor coming from the strong coupling, we vary the value of $\Lambda_{\rm QCD}$, adding or subtracting its uncertainty, i.e. using the values $\Lambda_- = 285~\mev$ and $\Lambda_+ = 305~\mev$ and estimating\footnote{In a similar way, we also add a systematic uncertainty coming from the error on the lattice spacing determination~\cite{ExtendedTwistedMass:2026nbv}. The lattice spacing enters via the scale $\mu^2_{\rm ref}$, since the lattice momenta $ap$ are in lattice units. We verified that this additional uncertainty is negligible in all cases. Only on the A ensemble do we observe an increase in the error compared to the other ensembles (see \cref{Fig:evo_err}). This source of systematic error, however, is negligible compared to the other two.
}
\begin{equation}
    \Delta U_\Gamma^{(\Lambda)}(\mu^2) = 
    \max_{i=+,-} \Big|\,{U_\Gamma^{(\ell)}(\mu_{\rm ref}^2,\mu^2; \Lambda_{\rm QCD}) -U_\Gamma^{(\ell)}(\mu_{\rm ref}^2,\mu^2; \Lambda_{i})}\,\Big|\;.
\label{Eq:evo_err2}
\end{equation}
Finally, the momentum-dependent systematic uncertainty is defined as 
\begin{equation}
\sigma_{\rm sys}^2(\mu^2) = \Delta U_\Gamma^{(\ell)}(\mu^2)^2 + \Delta U_\Gamma^{(\Lambda)}(\mu^2)^2\,.
\end{equation}

In \cref{Fig:evo_err}, we show the relative error on the evolution factors of the RCs (from left to right, $Z_P$, $Z_T$, and $Z_q$), estimated according to \cref{Eq:evo_err1,Eq:evo_err2}. For all of them, the relative error is below $1\%$ for scales $\mu^2 \gtrsim 12~\gev^2$. Since momenta below this scale are not used in the subsequent momentum analysis, the evolution factors are determined with subpercent precision throughout the relevant range.

\subsection{Momentum fits}
\label{sec:momentum_fits}

Even after evolution to a common reference scale, the RCs may retain a residual dependence on the renormalisation scale $p^2=\mu^2$, originating from lattice artefacts or hadronic contaminations in their lattice estimators. 
The final step of the analysis therefore consists in fitting this residual momentum dependence over suitable high-momentum windows and extracting the momentum-independent parameters $Z^{-1}_{\Gamma}(\beta)|_{\mu_{\rm ref}^2}$ defined below in~\cref{eq:M1n}. These parameters provide estimates of the inverse RCs at the reference scale after subtraction of the explicitly modelled momentum-dependent contributions. They may still contain momentum-independent cutoff effects, which are addressed in continuum extrapolations of renormalised quantities.
 
Hadronic contaminations are expected to be most relevant at low momentum, where non-perturbative contributions suppressed by inverse powers of $p^2$ can become sizeable (see \cref{sec:hadr_cont_RIMOM}). We therefore restrict the fits to sufficiently large momenta, where such effects are suppressed and the residual scale dependence is expected to be dominated by discretisation effects. We parametrise this dependence by a polynomial in $a^2p^2$, supplemented, where appropriate, by a logarithmic term accounting for the non-perturbative lattice artefacts discussed in~\cref{sec:latt_subleading}.

For a given operator, the same RI-MOM condition, kinematics, and projectors are used at all five lattice spacings. We therefore adopt a common functional form for the momentum dependence and parametrise it through the same coefficients $c_i$ and $c_\ell$ across all values of $\beta$:
\begin{equation}
Z_{\Gamma}^{-1}(\beta, p^2)\big|_{\mu_{\rm ref}^2} =  Z^{-1}_{\Gamma}(\beta)\big|_{\mu_{\rm ref}^2}
+ U_\Gamma^{-1}(\mu_{\mathrm{ref}}^2, p^2) \cdot
    \begin{cases}
    \sum_{i=1}^{n} c_{i,\Gamma} \, (a^2 p^2)^i 
    &  \quad \Gamma = q, A\\[6pt]    
    \sum_{i=1}^{n} c_{i,\Gamma} \, (a^2 p^2)^i + c_{\ell,\Gamma}\, a^2 \log(a^2 p^2) 
    &  \quad  \Gamma = V, P, S, T 
    \end{cases}
    \; .
\label{eq:M1n}
\end{equation}
The inverse evolution function $U_\Gamma^{-1}$ is included explicitly because the evolution of the RC estimators to the reference scale $\mu_{\mathrm{ref}}^2$ also modifies the momentum dependence of the lattice artefacts.
We refer to this fitting strategy as method~M1$_n$, where $n$ denotes the degree of the polynomial. This notation generalises the linear-fit procedure denoted as method~M1 in Refs.~\cite{ETM:2010iwh,EuropeanTwistedMass:2014osg,ExtendedTwistedMass:2021gbo}. In this work, we consider polynomial degrees up to $n=3$.
Following the discussion in \cref{sec:latt_subleading}, for the vector, scalar, pseudoscalar and tensor operators we allow for an additional logarithmic term in the fit ansatz. We do not include this term for the axial currents, for which continuum hadronic contaminations are expected to be absent. The same ansatz without a logarithmic term is used for $Z_q$. 

\begin{table}[tb]
\centering
\begin{tabular}{ccc}
\toprule
 $\Gamma$  &  $p^2_{\mathrm{min}}\,[\gev^2]$&  $p^2_{\mathrm{max}}\,[\gev^2]$\\
\midrule
$q$, $A$    &  $16-30$  &  $34-46$ \\[4pt]
$V$, $P$, $S$, $T$    &  $24-30$  &  $34-46$ \\
\bottomrule
\end{tabular}
\caption{Ranges of $p^2_{\mathrm{min}}$ and $p^2_{\mathrm{max}}$ considered in the momentum fits for the different RCs.}
\label{Tab:mome_kinlimits}
\end{table}
The momentum ranges entering the fit are reported in~\cref{Tab:mome_kinlimits} for each RC. For the vector, scalar, pseudoscalar, and tensor operators, where hadronic contributions scaling as inverse powers of $p^2$ are expected to be more relevant, we impose a larger lower bound on the fit range to suppress their impact. To avoid excessively narrow fit windows, we further require $p^2_{\mathrm{max}}-p^2_{\mathrm{min}} \ge 8\,\gev^2$ for all RCs.

\begin{figure}[!htbp]
\centering
\includegraphics[width=.99\linewidth]{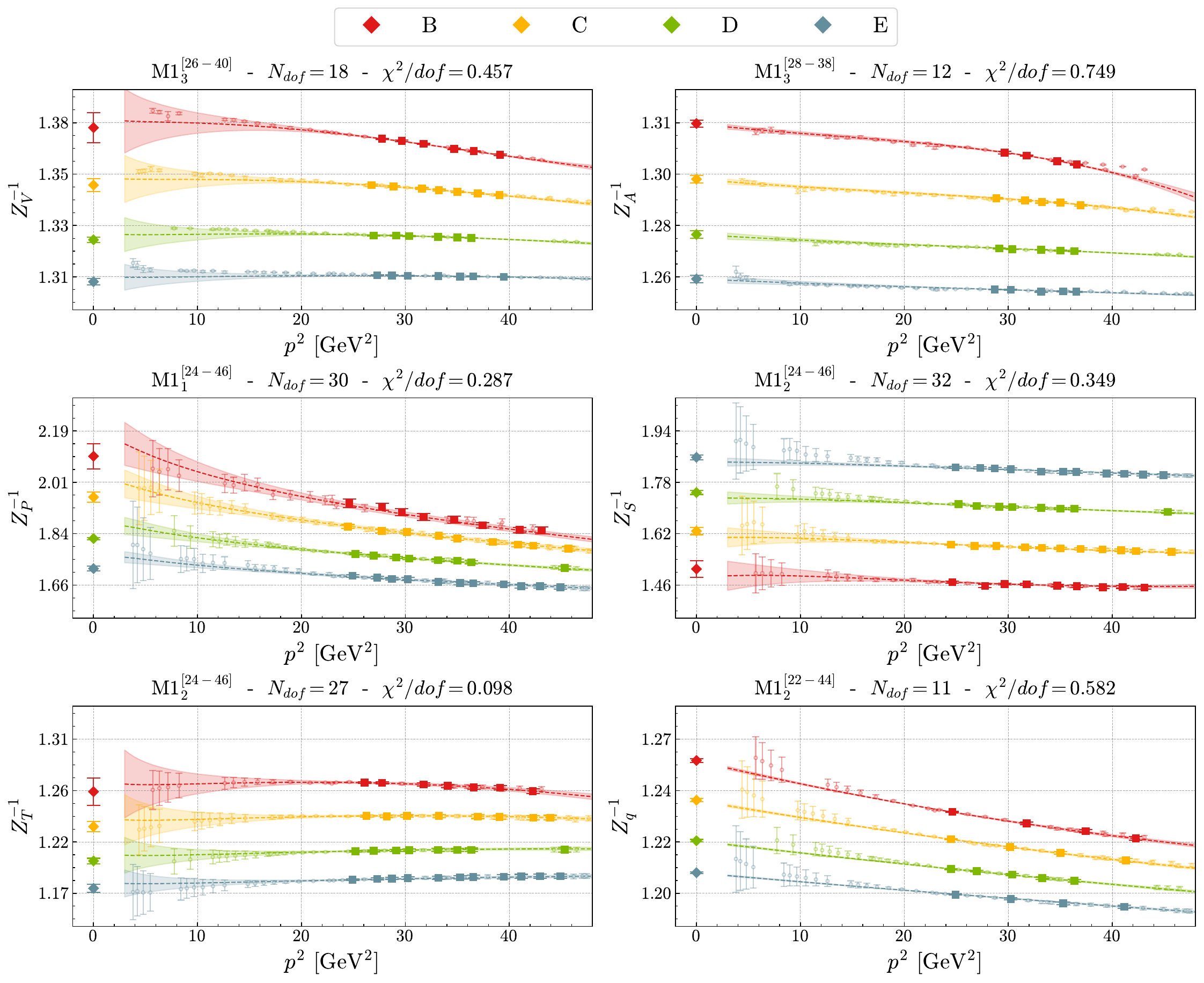}
\caption{For each inverse RC, we show the best combined momentum fit among those entering the BAIC average of \cref{eq:AIC}, obtained using the four finest lattice spacings. All data points are evolved to the reference scale $\mu_{\mathrm{ref}}^2=21~\gev^2$. Data points included in the fit are shown in bold with filled markers. For clarity, data points and fit bands for the pseudoscalar and scalar RC estimators for ensembles B, C, D and E have been shifted vertically by $-0.08$ and $+0.08$, respectively, relative to the previous ensemble's data points.}
\label{fig:pbfit_4b}
\end{figure}

To perform correlated momentum fits, while avoiding ill-conditioned correlation matrices, we reduce the number of data points entering each fit at fixed $\beta$. Starting from a given interval $p^2\in[p^2_{\mathrm{min}},p^2_{\mathrm{max}}]$, we partition it into bins of width $\Delta p^2=2~\gev^2$.  In each non-empty bin, we retain the momentum with $p^2$ closest to the bin midpoint.%
\footnote{We have also considered alternative prescriptions in which either the lowest-$p^2$ or the highest-$p^2$ point in each bin is retained, obtaining compatible results.}
Using the selected points, we construct the correlation matrix
$\mathcal{C}$ separately for each value of $\beta$.
If the condition $\det(\mathcal{C}) \ge 5\cdot 10^{-4}$ is satisfied, the selected data are used in the combined momentum fits. Otherwise, we increase the bin width as $\Delta p^2 \to \Delta p^2 + 0.25~\gev^2$ and repeat the procedure. 
We additionally require at least four non-empty bins for each $\beta$, so that a minimum of $4N_\beta$ data points enter the combined fit, to be compared with at most $N_\beta+4$ fit parameters.

The results obtained from the different fits, varying both the momentum range and the fit ansatz, are  combined using the BAIC procedure described in \cref{subsec:chiral}. Although the procedure above provides good control over the correlations among the selected data points, we impose an additional selection criterion on the fits entering the BAIC average. For each fixed choice of data points and fit Ansatz, we first perform an uncorrelated fit. The corresponding correlated fit is retained only if, for all fitted RCs, the difference between the central values obtained from the correlated and uncorrelated fits is smaller than twice the statistical uncertainty of the correlated result.

\begin{figure}[t]
    \centering
    \includegraphics[width=0.325\linewidth]{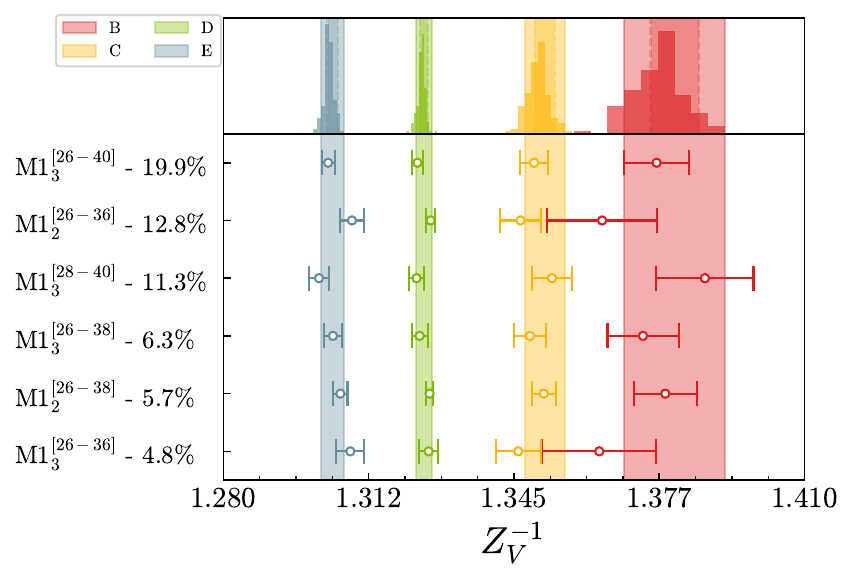}
    \includegraphics[width=0.325\linewidth]{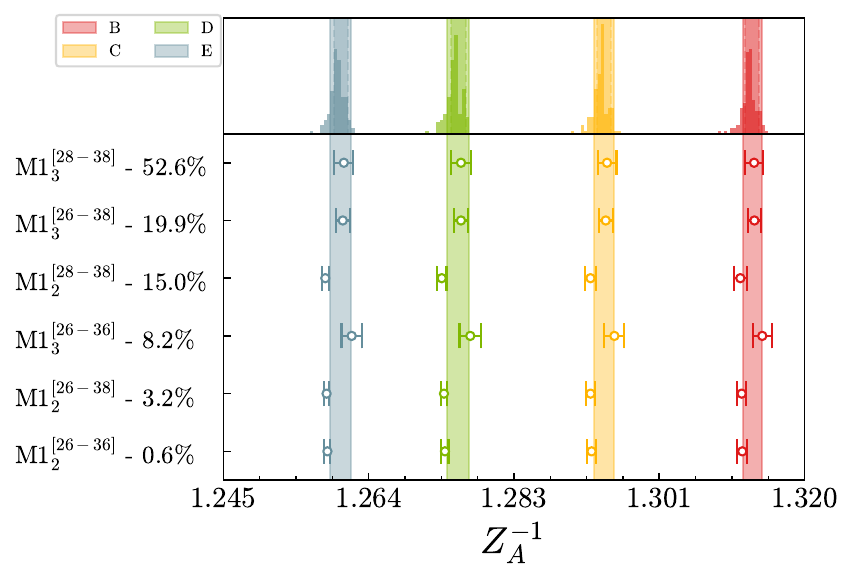} 
    \includegraphics[width=0.325\linewidth]{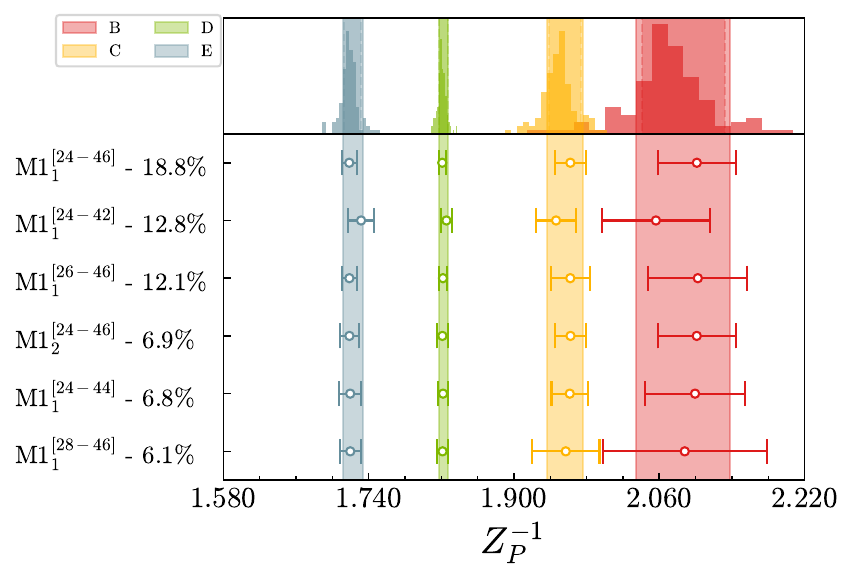} \\
    \includegraphics[width=0.325\linewidth]{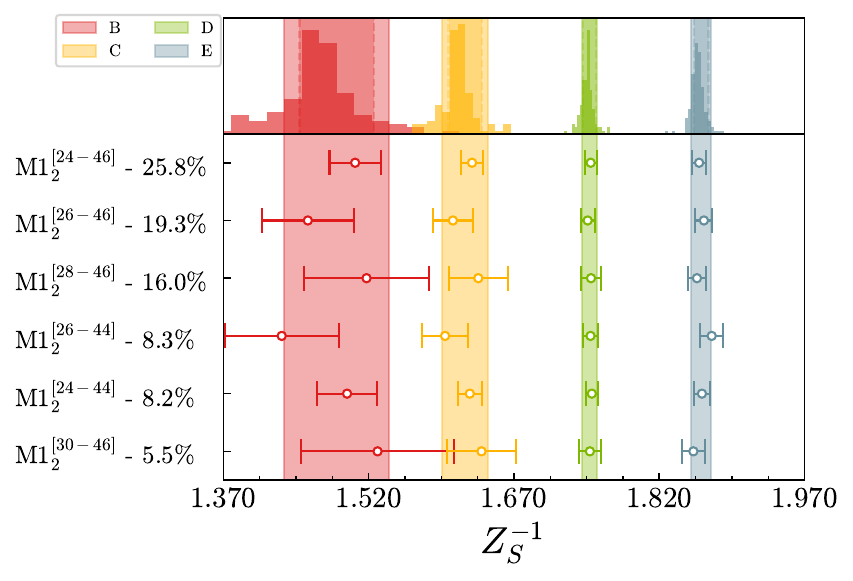}
    \includegraphics[width=0.325\linewidth]{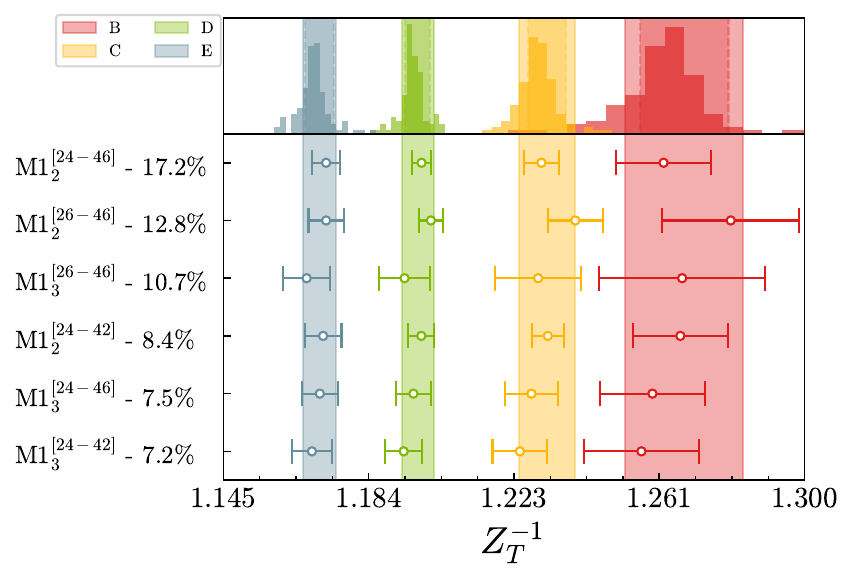}
    \includegraphics[width=0.325\linewidth]{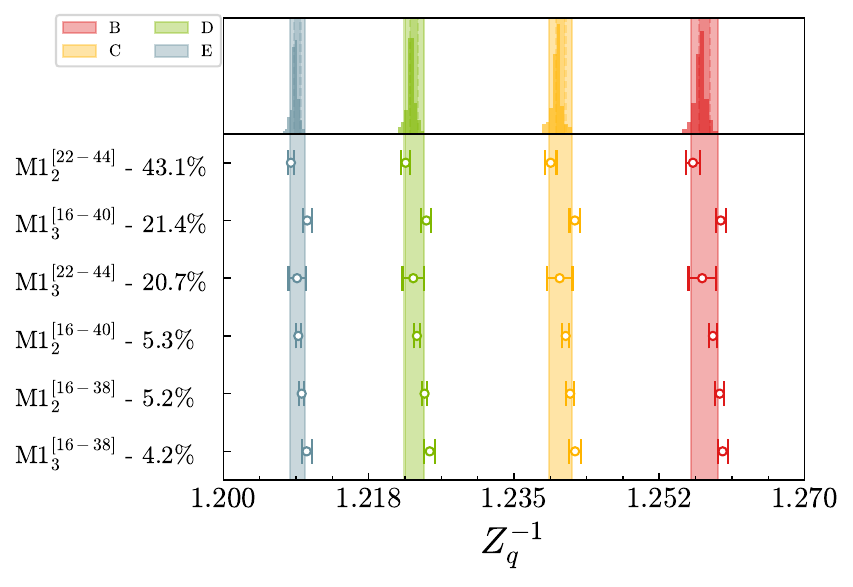}
    \caption{ Six highest-weight momentum fits entering the BAIC average for the inverse RCs in the $N_\beta=4$ analysis. Only fits with BAIC weight larger than $0.5\%$ are shown. The upper part of each panel displays the corresponding BAIC-weighted distribution. For clarity, data points and bands for the pseudoscalar and scalar RC estimators for ensembles B, C, D and E have been shifted horizontally by $-0.08$ and $+0.08$, respectively, relative to the previous ensemble's data points.
    }
    \label{fig:AIC_4b}
\end{figure}

We compute separate BAIC averages of the momentum fits performed using all five lattice spacings or excluding the coarsest one, corresponding to $N_\beta=5$ and $N_\beta=4$, respectively.
BAIC weights are normalised separately within each analysis.
As discussed in the next section, we adopt the $N_\beta=4$ determinations as our reference values and assign an additional systematic uncertainty from their spread with the $N_\beta=5$ determinations. This comparison tests the sensitivity to the inclusion of the coarsest lattice spacing and, in particular, to the assumption that the same functional form describes the momentum dependence of the lattice artefacts across the different values of $\beta$.
In~\cref{fig:pbfit_4b}, we show representative momentum fits from the $N_\beta=4$ analysis, selecting the highest-weight fit for each RC. In~\cref{fig:AIC_4b}, we display the six highest-weight fits for each RC, together with their BAIC weights. The upper part of each panel shows the corresponding BAIC-weighted distribution.
The coloured bands, one for each of the four lattice spacings B--E, indicate the $1\sigma$ intervals including both statistical and systematic uncertainties (solid edges), or statistical
uncertainties only (dashed edges).
The corresponding momentum fits and BAIC distributions for the $N_\beta=5$ analysis are presented in~\cref{app:five_beta_fits}.

For the quark-field RC and the axial current, we consider fit functions containing terms up to the third power in $a^2p^2$. We therefore retain both M1$_2$ and M1$_3$ fits in the BAIC pool and discard the M1$_1$ fits. The $N_{\beta}=4$ analysis gives more than 15 fits for $Z_q$ and more than 50 for $Z_A$, with respective fractions above the $0.5\%$ BAIC-weight threshold exceeding $30\%$ and $10\%$.
For $Z_V$, the pool contains both M1$_2$ and M1$_3$ fits, supplemented by the logarithmic term. More than 40 fits are retained, of which more than $60\%$ exceed the $0.5\%$ weight threshold.
For the scalar and pseudoscalar RCs, the pool instead comprises the M1$_1$ and M1$_2$ methods, again supplemented by the logarithmic term. More than 40 fits are retained for each RC, with BAIC weights above $0.5\%$ for more than $40\%$ of them for $Z_P$ and $30\%$ for $Z_S$.
Finally, the data for the tensor RC show a clear change in slope from positive to negative towards the continuum limit (see \cref{fig:pbfit_4b} and \cref{fig:AIC_5b}). Given the precision of the data, we therefore adopt the M1$_2$ and M1$_3$ methods with the logarithmic term and discard M1$_1$. Of the more than 40 fits retained, more than $50\%$ lie above the $0.5\%$ threshold.

\subsection{Final RI-MOM results}
\label{sec:results_RI}
\begin{table}[b]
\centering
\setlength{\tabcolsep}{0.7em}
\begin{tabular}{lcccccc}
\toprule
            &  & A & B & C & D & E \\
\midrule
\midrule
\multirow{3}{*}{$Z_V$} & $N_{\beta}=4$ &  & 0.7242(59) & 0.7397(25) & 0.7548(10) & 0.7666(16) \\
 & $N_{\beta}=5$ & 0.7092(54) & 0.7233(32) & 0.7396(15) & 0.75515(62) & 0.76724(71) \\
 & this work &  0.7092(54) & 0.7242(59)(04)\,[59] & 0.7397(25)(01)\,[25] & 0.7548(10)(02)\,[10] & 0.7666(16)(03)\,[16] \\
\midrule
\midrule
\multirow{3}{*}{$Z_A$} & $N_{\beta}=4$ &  & 0.76147(71) & 0.77271(77) & 0.78413(88) & 0.79355(84) \\
 & $N_{\beta}=5$ & 0.75341(52) & 0.76301(45) & 0.77439(48) & 0.78611(57) & 0.79552(52) \\
 & this work & 0.75341(52) & 0.7615(07)(08)\,[10] & 0.7727(08)(08)\,[11] & 0.7841(09)(10)\,[13] & 0.7936(08)(10)\,[13] \\
\midrule
\midrule
\multirow{3}{*}{$Z_P$} & $N_{\beta}=4$ &  & 0.479(12) & 0.4910(48) & 0.5044(13) & 0.5096(29) \\
 & $N_{\beta}=5$ & 0.471(18) & 0.485(10) & 0.4933(40) & 0.5043(13) & 0.5083(27) \\
 & this work &  0.471(18) & 0.479(12)(03)\,[12] & 0.4910(48)(11)\,[49] & 0.5044(13)(01)\,[13] & 0.5096(29)(06)\,[30] \\
\midrule
\midrule
\multirow{3}{*}{$Z_S$} & $N_{\beta}=4$ &  & 0.673(25) & 0.6495(99) & 0.6296(31) & 0.6160(39) \\
 & $N_{\beta}=5$ & 0.673(37) & 0.659(21) & 0.6461(99) & 0.6315(33) & 0.6199(27) \\
 & this work &  0.673(37) & 0.673(25)(07)\,[25] & 0.650(10)(02)\,[10] & 0.6296(31)(10)\,[32] & 0.6160(39)(19)\,[43] \\
\midrule
\midrule
\multirow{3}{*}{$Z_T$} & $N_{\beta}=4$ &  & 0.7887(97) & 0.8121(49) & 0.8355(30) & 0.8542(33) \\
 & $N_{\beta}=5$ & 0.778(10) & 0.7940(67) & 0.8142(40) & 0.8354(30) & 0.8531(29) \\
 & this work & 0.778(10) & 0.789(10)(03)\,[10] & 0.8121(49)(11)\,[50] & 0.8355(30)(01)\,[30] & 0.8542(33)(06)\,[33] \\
\midrule
\midrule
\multirow{3}{*}{$Z_q$} & $N_{\beta}=4$ &  & 0.7949(10) & 0.80605(87) & 0.81766(78) & 0.82719(60) \\
 & $N_{\beta}=5$ & 0.78432(40) & 0.79361(35) & 0.80482(36) & 0.81657(32) & 0.82627(29) \\
 & this work & 0.78432(40) & 0.7949(10)(07)\,[12] & 0.8061(09)(06)\,[11] & 0.81766(78)(54)\,[95] & 0.82719(60)(46)\,[76] \\
\bottomrule
\end{tabular}
\caption{
RI-MOM results for the RCs at the common reference scale $\mu_{\mathrm{ref}}^2=21~\gev^2$. For each RC, we report the BAIC-averaged results obtained from combined momentum fits with $N_\beta=4$ and $N_\beta=5$, together with our final result choice. In the latter, the first parenthesis represents the uncertainty from the momentum-fit analysis, the second the systematic uncertainty associated with the variation of $N_\beta$ defined in \cref{eq:mome_ave_syst}, and the square brackets the total uncertainty obtained by adding the two contributions in quadrature.
}
\label{tab:ZqAV_RI}
\end{table}

We adopt as reference the RC determinations from the $N_\beta=4$ analysis, which includes the four finest lattice spacings used in the quark-mass analysis of~\cref{sec:qm}. For the corresponding $N_f=2+1+1$ ensembles, simulations are available very close to the physical pion mass, and we have carefully corrected small mismatches between the simulated parameters and the target FLAG-scheme isoQCD point~\cite {ExtendedTwistedMass:2026nbv}. For the coarsest lattice spacing, i.e.\ ensembles A, the isoQCD FLAG-scheme point is instead reached through a chiral extrapolation, which results in larger uncertainties on the lattice spacing (see Appendix A of Ref.~\cite{ExtendedTwistedMass:2022jpw} and Appendix B of Ref.~\cite{ExtendedTwistedMass:2024nyi}). We therefore use the RC estimators at this lattice spacing in the combined $N_\beta=5$ momentum fits to test the stability of the $N_\beta=4$ analysis, and take the resulting differences as an additional systematic uncertainty, as defined below.

Denoting by $Z_\Gamma^{(N_\beta)}$ the RC obtained from combined momentum fits including $N_\beta$ lattice spacings,  we  define our final estimate and additional systematic uncertainty for ensembles B--E as
\begin{equation}
Z_\Gamma = Z_\Gamma^{(4)}
\qquad \qq{and} \qquad
\sigma_{\mathrm{syst}}
= \frac{1}{2}\big|Z_\Gamma^{(5)}-Z_\Gamma^{(4)}\big|\,.
\label{eq:mome_ave_syst}
\end{equation}
For ensemble A, which enters only the $N_\beta=5$ analysis, we use the corresponding $N_\beta=5$ determination without this additional systematic uncertainty. Since the comparison between the two analyses does not provide a stability test for this ensemble, its quoted uncertainty may underestimate the full systematic error.\footnote{At this level of precision, even small uncertainties in the lattice spacings used to convert momenta to physical units can become relevant to the combined fits. This is particularly important for the coarsest spacing, since the physical-point mistuning of the corresponding $N_f=2+1+1$ ensemble A may affect the scale determination and hence the physical momenta assigned to the data.}
The results obtained with $N_\beta=4$ and $N_\beta=5$, together with our final estimates and the additional systematic uncertainty defined in~\cref{eq:mome_ave_syst}, are reported in~\cref{tab:ZqAV_RI}, while their correlation matrices are provided in \cref{app:correlation}.

The quoted total relative uncertainties of the final determinations of $Z_A$ and $Z_q$ are below $0.2\%$ at all lattice spacings. For fits with $N_\beta=4$, the BAIC systematic error (see \cref{eq:averaging}) dominates the uncertainty for both RCs; in the $N_\beta=5$ analysis, the uncertainty is completely dominated by the statistical error. Finally, the uncertainty associated with the variation between the $N_\beta=4$ and $N_\beta=5$ fits is comparable with the statistical error for both $Z_A$ and $Z_q$.
Although the fit ansatz for $Z_V$ includes a logarithmic term, its total relative uncertainty remains below $1\%$, decreasing from approximately $0.8\%$ at the coarsest lattice spacing to $0.2\%$ at the finest. Statistical and systematic errors contribute comparably in both the $N_\beta=4$ and $N_\beta=5$ analyses, while the additional uncertainty associated with the variation between the two analyses is subdominant.
The pseudoscalar, scalar, and tensor RCs are determined with lower precision. For $Z_P$ and $Z_S$, the total relative uncertainty is approximately $4\%$ and $5\%$, respectively, at the coarsest lattice spacing and decreases to below $1\%$ at finer lattice spacings. For $Z_T$, it decreases towards the continuum limit, from slightly above $1\%$ at the coarsest lattice spacing to approximately $0.4\%$ at the finest. In all three cases, the systematic uncertainty associated with the BAIC procedure is slightly smaller than the statistical uncertainty, while the additional systematic uncertainty arising from the variation in $N_\beta$ is generally subdominant.
\section{Hadronic methods for the computation of scale-independent renormalisation constants}
\label{sec:RCS_altenative}

In this section, we describe the strategy adopted to determine with high precision the scale-independent RCs $Z_V$, $Z_A$, and the ratio $Z_S/Z_P$ using hadronic methods.
A detailed discussion of the methods appears in Appendix B of Ref.~\cite{ExtendedTwistedMass:2022jpw}. 
Here we briefly summarise the strategy and give the main equations needed to define the corresponding estimators. The construction relies on three ingredients:
\begin{enumerate}
\item the use of a mixed action setup with twisted-mass (TM) and Osterwalder-Seiler (OS) valence regularisations;
\item the exact lattice Ward identities (WI) associated with the conserved point-split currents;
\item universality, implying that violations of the continuum relations at maximal twist are cutoff effects of $\mathcal{O}(a^2)$.
\end{enumerate}
Combined with high-statistics determinations of two-point correlation functions evaluated directly with the $N_f=2+1+1$ isoQCD ensembles used for physical observables~\cite{ExtendedTwistedMass:2022jpw, ExtendedTwistedMass:2024myu, ExtendedTwistedMass:2024nyi,ExtendedTwistedMass:2026nbv}, this strategy yields sub-percent determinations of these RCs. 

We consider the physical-basis valence action for two distinct quark flavours, $f$ and $f'$, with a common twisted-mass parameter $\mu_{f}$ and Wilson parameters $r_{f}$ and $r_{f'}$,
\begin{equation}
S_{\mathrm{val}}^{\mathrm{reg}}  =
a^4 \sum_x \bar{\psi}_{\mathrm{val}}^{\mathrm{reg}}(x) \left[
\gamma\!\cdot\!\widetilde\nabla + \mu_f
-i\gamma_5 \mathbf{T}^{\mathrm{reg}} \left(
W^\mathrm{cl}[U]+m_\mathrm{cr}
\right)\right]\psi_{\mathrm{val}}^{\mathrm{reg}}(x)\,,
\label{eq:SvalFFp_hadronic_RCs}
\end{equation}
where $\psi_{\mathrm{val}}^{\mathrm{reg}}$ is the doublet accommodating the two flavours and $\text{``reg''}= \{\mathrm{TM}, \mathrm{OS}\}$ denotes either the twisted-mass~(TM) or Osterwalder-Seiler~(OS) regularisation. These are defined by
\begin{equation}
\mathrm{TM}\,:\;
\begin{cases}
r_{f} = -r_{f'} = 1 \\
\mathbf{T}^{\mathrm{TM}} = \tau^3
\end{cases}
\qquad \qq{and} \quad
\mathrm{OS}\,:\;
\begin{cases}
r_{f} = r_{f'} = 1 \\
\mathbf{T}^{\mathrm{OS}} = \mathbbm{1}
\end{cases}
\end{equation}
where $\tau^3$ is the third Pauli matrix and $\mathbbm{1}$ the unit matrix acting on the doublet space.
As  customary, when computing renormalisation constants, it is convenient to rotate the fields to the twisted basis,
\begin{align}
\chi_{\mathrm{val}}^{\mathrm{reg}} \equiv 
\exp{-i\frac{\pi}{4}\gamma_5 \mathbf{T}^{\mathrm{reg}}} \psi_{\mathrm{val}}^{\mathrm{reg}}\,,
\qquad
\Bar{\chi}_{\mathrm{val}}^{\mathrm{reg}} \equiv 
\Bar{\psi}_{\mathrm{val}}^{\mathrm{reg}} \exp{-i\frac{\pi}{4}\gamma_5 \mathbf{T}^{\mathrm{reg}}}\, ,
\end{align}
so that the mass term becomes twisted and the action takes the form
\begin{align}
S_{\mathrm{val}}^{\mathrm{reg}} &=
a^4\sum_x \Bar{\chi}_{\mathrm{val}}^{\mathrm{reg}}(x) \left[
\gamma\!\cdot\!\widetilde\nabla + i\gamma_5\mathbf{T}^{\mathrm{reg}} \mu_f
+ 
W^\mathrm{cl}[U]+m_\mathrm{cr} \right]\chi_{\mathrm{val}}^{\mathrm{reg}} \, .
\label{eq:SvalFFp_chi_hadronic_RCs}
\end{align}

For later convenience, we summarise the relations between the vector, axial, scalar and pseudoscalar operators in the twisted and physical bases:
\begin{equation}
\begin{aligned}
V_{\mu}^{a} & \equiv \bar{\chi}^{\mathrm{TM}} \gamma_{\mu} \frac{\tau^a}{2} \chi^{\mathrm{TM}} = \epsilon^{3ab} \bar{\psi}^{\mathrm{TM}} \gamma_{\mu} \gamma_5 \frac{\tau_b}{2} \psi^{\mathrm{TM}} \equiv \epsilon^{3ab} \mathcal{A}_{\mu}^{b}\,, 
\\
P^{a} & \equiv \bar{\chi}^{\mathrm{TM}} \gamma_{5} \frac{\tau^a}{2} \chi^{\mathrm{TM}} = \bar{\psi}^{\mathrm{TM}} \gamma_{5} \frac{\tau_a}{2} \psi^{\mathrm{TM}} \equiv \mathcal{P}^{a}\,, 
\end{aligned}
\label{eq:TM_twistedrel}
\end{equation}
for $a=1,2$ in TM regularisation, and
\begin{equation}
\begin{aligned}
A_\mu^{a} \equiv \bar{\chi}^{\mathrm{OS}} \gamma_\mu\gamma_5\frac{\tau^a}{2} \chi^{\mathrm{OS}} = \bar{\psi}^{\mathrm{OS}} \gamma_\mu\gamma_5\frac{\tau^a}{2} \psi^{\mathrm{OS}} \equiv \mathcal{A}_\mu^{a}\,,
\\
S^{a} \equiv \bar{\chi}^{\mathrm{OS}} \frac{\tau^a}{2} \chi^{\mathrm{OS}} = -i\, \bar{\psi}^{\mathrm{OS}} \gamma_5 \frac{\tau^a}{2} \psi^{\mathrm{OS}} \equiv -i\, \mathcal{P}^{a}\,, 
\end{aligned}
\label{eq:OS_twistedrel}
\end{equation}
in OS regularisation.

\subsection{The \texorpdfstring{$Z_V$}{ZV} determination}

By working in the TM regularisation, we can make use of the exact flavour symmetry of Wilson fermions at $\mu_{f}=0$ and consider the following PCVC identity, 
\begin{align}
{\partial}^*_\mu \,  \langle{\widetilde{V}^a_\mu(x) \, O(0) }\rangle
= -2 \mu_f \epsilon^{3ab}\langle{P^b(x)\, O(0)}\rangle\,,
\label{eq:PCVC_hadronic_RCs0}
\end{align}
which holds at finite lattice spacing. Here, ${\partial}^*_\mu$ is the backward lattice derivative,
$\widetilde{V}_\mu^a$ is the point-split current
\begin{align}
\widetilde{V}^a_\mu(x)  =   
 \frac{1}{2} \left\{
 \Bar{\chi}^{\mathrm{TM}}(x)(\gamma_\mu\!-\!1)\frac{\tau^a}{2}
 U_\mu(x)\chi^{\mathrm{TM}}(x+a\hat\mu) 
 + 
 \bar{\chi}^{\mathrm{TM}}(x+a\hat\mu)(\gamma_\mu\!+\!1)\frac{\tau^a}{2} 
 U_\mu^{-1}(x)\chi^{\mathrm{TM}}(x)
 \right\}\,, 
\end{align}
and $P^b$ is the pseudoscalar density.

By using \cref{eq:PCVC_hadronic_RCs0} and the relations in \cref{eq:TM_twistedrel}, one can determine the finite RC $Z_V$ of the local non-singlet current $V_\mu^{a}$ ($a=1,2$), or equivalently of the physical-basis axial current $\mathcal{A}_\mu^{a}$,
through the large-time behaviour of the estimator
\begin{equation}
\Bar{R}_V (t; \mu_f) \equiv 2\mu_f \frac{C_{PP}^{\mathrm{TM}}(t)}{\Tilde{\partial}_0 C_{VP}^{\mathrm{TM}}(t)}
\;\xrightarrow[t/a\gg 1]{}\;
Z_V + \order{a^2\mu_f^2, a^2\mu_f\Lambda_{\mathrm{QCD}}} \,,
\end{equation}
where $\Tilde{\partial}_0$ is the lattice symmetric derivative in the time direction and
\begin{equation}
C_{PP}^{\mathrm{TM}}(t) \equiv  \frac{1}{L^3}\sum_{\vb*{x},\vb*{y}} \expval{\mathcal{P}^{1}(\vb*{x}, t) \mathcal{P}^{1}(\vb*{y}, 0)}\,,
\qquad
C_{VP}^{\mathrm{TM}}(t) \equiv  \frac{1}{L^3} \sum_{\vb*{x},\vb*{y}} \expval{\mathcal{A}_{0}^{1}(\vb*{x}, t) \mathcal{P}^{1}(\vb*{y}, 0)}\,.  
\label{eq:PP_VP_corr}
\end{equation}
Since any dependence of the RC estimator on the valence mass $\mu_f$ represents a mere discretisation effect, we fix $\mu_f$ in physical units across all ensembles by matching the ground-state mass extracted from the $C_{PP}^{\mathrm{TM}}$ correlator to the fictitious $\eta_{s}$ meson mass, $M_{\eta_s}=689.89(49)~\mev$~\cite{Borsanyi:2020mff}. Results are reported in \cref{tab:hadmethods}. 

\subsection{The \texorpdfstring{$Z_A$}{ZA} and \texorpdfstring{$Z_S/Z_P$}{ZS/ZP} determination}

The determination of the $Z_{A}$ renormalisation constant can be structured so that the ratio $Z_S/Z_P$
is obtained simultaneously from the same set of correlators.
The axial RC can be easily extracted from the large-time behaviour of the estimator
\begin{equation}
\bar{R}_{A}(t) \equiv
2\mu_f \, \bigg(\frac{C_{SS}^{\mathrm{OS}}(t)}{\tilde{\partial}_{0} C_{AS}^{\rm OS}(t)}\bigg)\,
\frac{ M_{P}^{\rm OS}\sinh\!\big( aM_{P}^{\rm OS} \big)}
     { M_{P}^{\rm TM}\sinh\!\big( aM_{P}^{\rm TM} \big)}\,
\frac{G_{P}^{\rm TM}}{G_{P}^{\rm OS}}
\;\xrightarrow[t/a\gg 1]{}\; Z_{A} + \order{a^2\mu_f^2, a^2\mu_f\Lambda_{\mathrm{QCD}}} \,, 
\label{eq:RAbar_estimator_hadronic_RCs}
\end{equation}
where, as before, $\Tilde{\partial}_0$ is the lattice symmetric derivative in the time direction and
\begin{align}
C_{SS}^{\mathrm{OS}}(t) & \equiv \frac{1}{L^3} \sum_{\vb*{x},\vb*{y}} \expval{\mathcal{P}^{1}(\vb*{x}, t) \mathcal{P}^{1}(\vb*{y}, 0)}\,, 
\qquad     
C_{AS}^{\mathrm{OS}}(t) = \frac{1}{L^3} \sum_{\vb*{x},\vb*{y}} \expval{\mathcal{A}_{0}^{1}(\vb*{x}, t) \mathcal{P}^{1}(\vb*{y}, 0)}\,,
\end{align}
while $M_P^{\mathrm{OS}, \mathrm{TM}}$ and $G_P^{\mathrm{OS}, \mathrm{TM}}$ denote the low-lying pseudoscalar mass and amplitude of $C_{SS}^{\mathrm{OS}}$ and $C_{PP}^{\mathrm{TM}}$ correlators, respectively.
Indeed, these can be extracted from the large-time behaviour
\begin{align}
C_{SS}^{\mathrm{OS}}(t) & \longrightarrow
\frac{\abs{G_{P}^{\mathrm{OS}}}^2}{M_{P}^{\rm OS}} 
\frac{e^{-M_{P}^{\mathrm{OS}}t}+e^{-M_{P}^{\mathrm{OS}}(T-t)}}{2} \qquad\text{(and equivalently for $C_{PP}^{\mathrm{TM}}$)}\,,
\label{eq:SS_corr}
\\
a\tilde{\partial}_{0}C_{AS}^{\mathrm{OS}}(t) & \longrightarrow
\frac{f_{P}^{\rm OS}}{Z_{A}} \left(G_{P}^{\mathrm{OS}}\right)^{\star} \sinh{\left(aM_{P}^{\mathrm{OS}}\right)}\,
\frac{e^{-M_{P}^{\mathrm{OS}}t}+e^{-M_{P}^{\mathrm{OS}}(T-t)}}{2}\,,
\label{eq:AS_corr}
\end{align}
where $f_P$ denotes the pseudoscalar decay constant of the lightest pseudoscalar meson composed of two degenerate valence quarks of mass $\mu_f$.

The estimator of \cref{eq:RAbar_estimator_hadronic_RCs} then follows from universality between the two valence regularisations. In particular
\begin{equation}
f_P^{\rm OS} = f_P^{\rm TM} + \mathcal{O}(a^2)\,, \qquad
f_{P}^{\mathrm{TM}} \equiv 2a\mu_f \frac{ G_{P}^{\rm TM}}{M_{P}^{\rm TM}\sinh\!\big(a M_{P}^{\rm TM}\big)}\,,
\end{equation}
so that $f_P^{\rm OS}$ can be replaced by the TM determination up to cutoff effects.

Crucially, the same large-time analysis provides $G_P^{\rm OS}$ and $G_P^{\rm TM}$,  and hence the
scale- and scheme-independent ratio
\begin{align}
\frac{Z_{S}}{Z_{P}} & = \frac{G_{P}^{\mathrm{TM}}}{G_{P}^{\mathrm{OS}}}\,.
\label{eq:ZPZS_hadronic_RCs}
\end{align}
Also in this case, the dependence of both $Z_{A}$ and $Z_{S}\slash Z_{P}$ on the valence mass $\mu_f$ is a cutoff effect. Therefore, we can fix the value of $\mu_f$ in physical units by matching the ground-state mass of the correlators to $M_{\eta_s}=689.89(49)~\mathrm{MeV}$~\cite{Borsanyi:2020mff}, as done in the $Z_{V}$ case. Results are reported in \cref{tab:hadmethods}.

\begin{table}[tbh]
\centering
\begin{tabular}{cccc}
\toprule
    ensemble & $Z_{V}$ & $Z_{A}$  & $Z_{S}\slash Z_{P}$  \\
\midrule
A  &  $0.68700\,(14)\ph$ &  $0.7280\,(17)\ph$ &  $1.3303\,(51)\ph$ \\
B  &  $0.706354\,(54)$   &  $0.74296\,(19)$   &  $1.26571\,(47)$   \\
C  &  $0.725440\,(33)$   &  $0.75814\,(13)$   &  $1.21466\,(28)$   \\
D  &  $0.744132\,(31)$   &  $0.77367\,(10)$   &  $1.17466\,(16)$   \\
E  &  $0.758238\,(18)$   &  $0.78548\,(09)$   &  $1.14852\,(16)$   \\
\bottomrule
\end{tabular}
\caption{
Results for $Z_{V}$, $Z_{A}$ RCs and the ratio $Z_{S}\slash Z_{P}$ on all the ensembles obtained through the hadronic methods~\cite{ExtendedTwistedMass:2022jpw, ExtendedTwistedMass:2024myu, ExtendedTwistedMass:2024nyi,ExtendedTwistedMass:2026nbv}.}
\label{tab:hadmethods}
\end{table}

\subsection{Consistency checks between hadronic methods and RI-MOM}
\label{sec:RIvsWI}

In this section, we compare the determinations of $Z_V$, $Z_A$, and
$Z_S/Z_P$ obtained from the RI-MOM analysis with those obtained using the hadronic WI methods described in the previous sections. Since these quantities are scale- and scheme-independent, their difference has a well-defined continuum limit, which is expected to vanish as $a \to 0$.

\begin{figure}[tbh]
\centering
\includegraphics[width=0.49\linewidth]{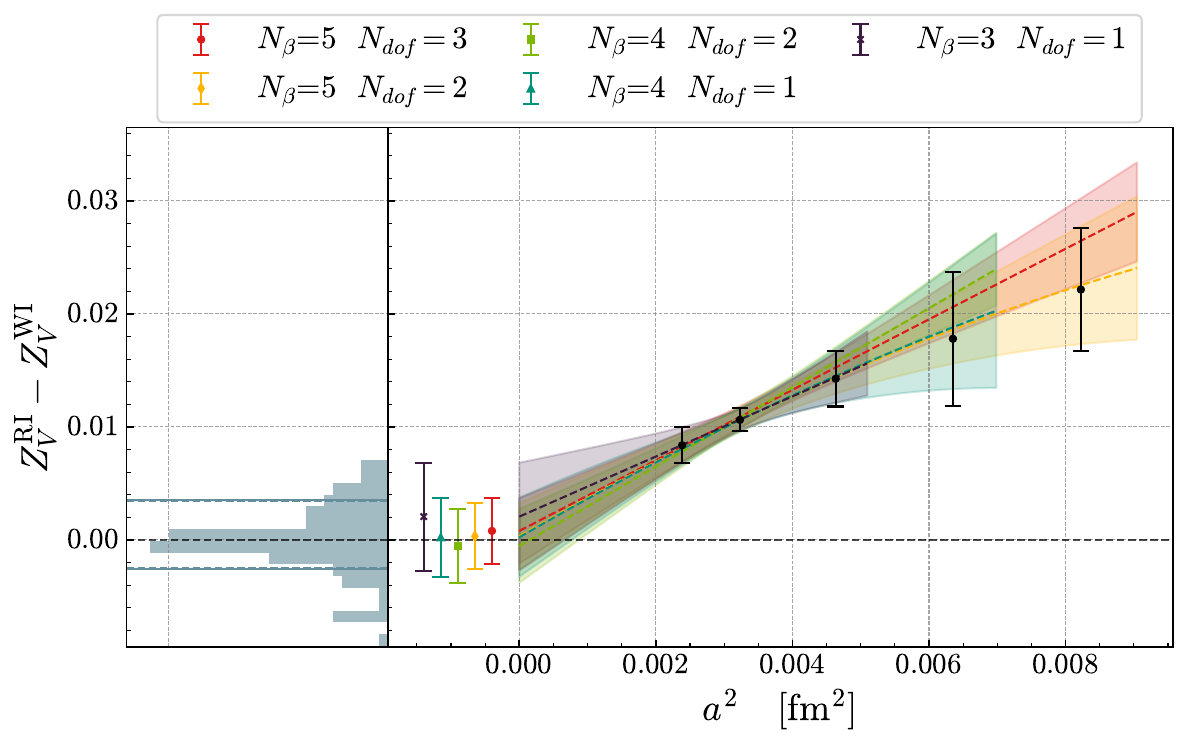}
\includegraphics[width=0.49\linewidth]{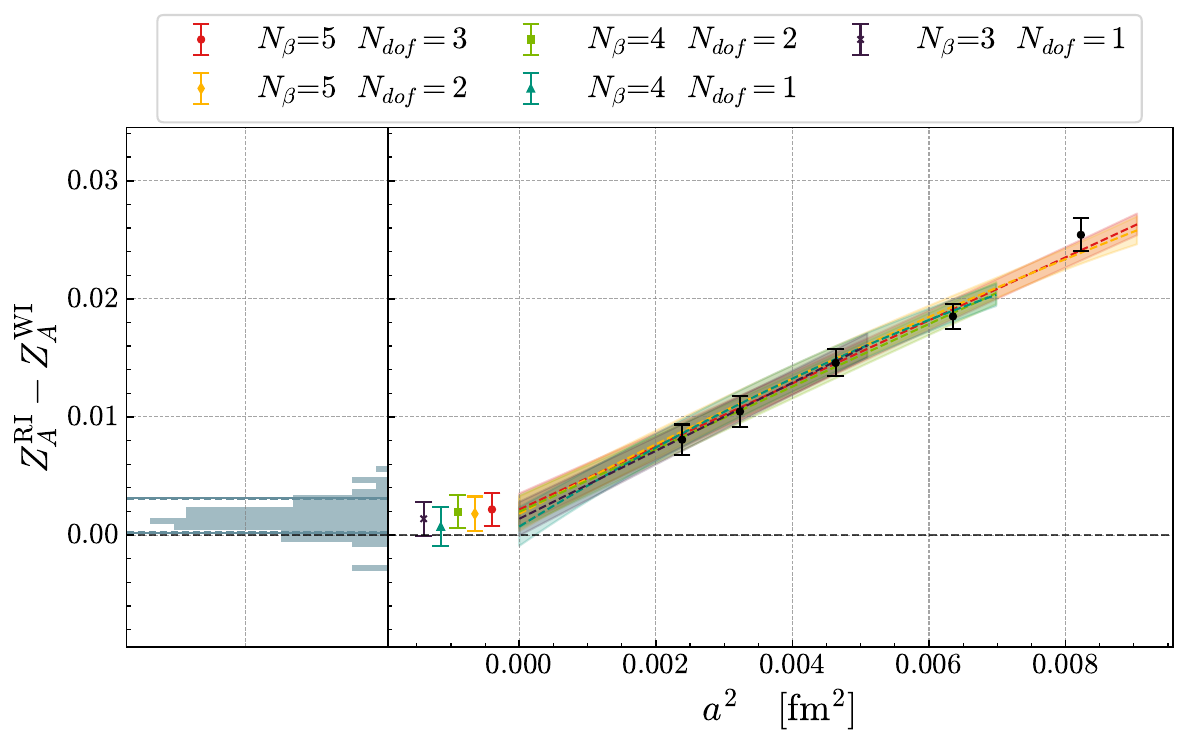} \\
\includegraphics[width=0.49\linewidth]{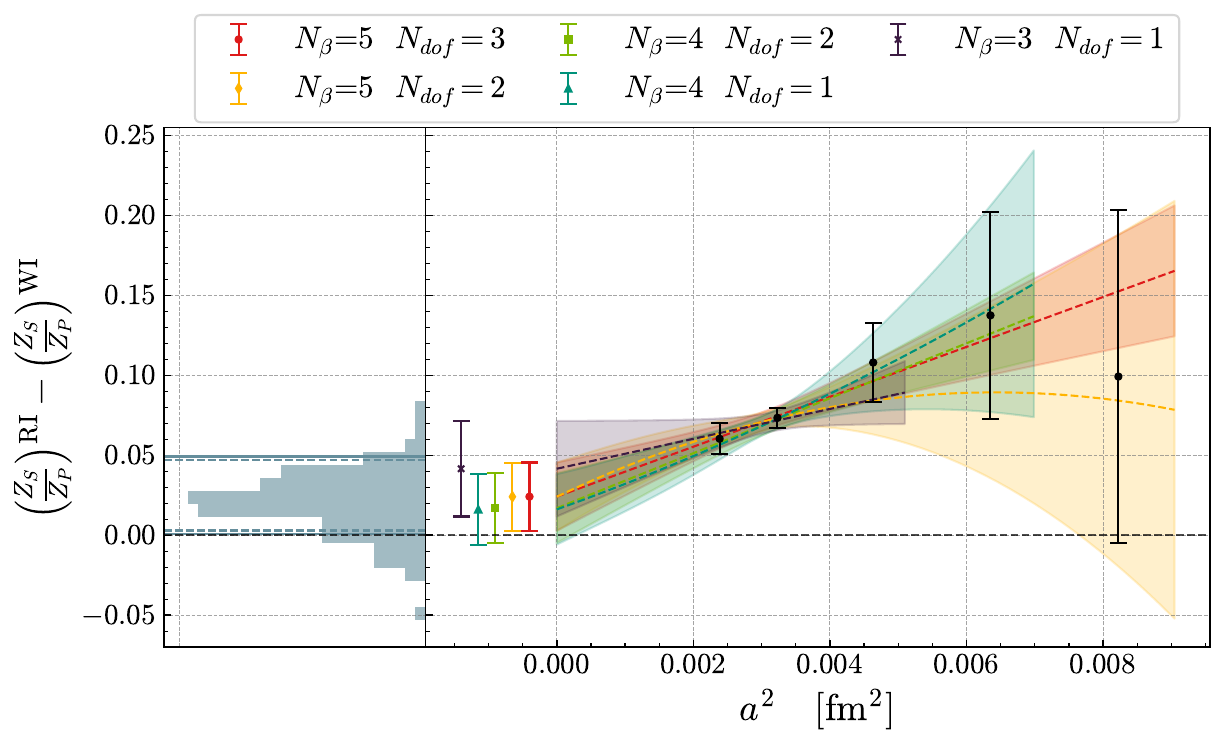} 
\caption{ 
Continuum extrapolation of the differences between the RI-MOM and Ward-identity (WI) determinations of $Z_V$ (top left), $Z_A$ (top right), and $Z_S/Z_P$ (bottom). For each quantity, the individual continuum extrapolations considered in the analysis and their BAIC combination are shown.}
\label{fig:RIvsWI}
\end{figure}

We test this expectation by fitting the differences between the RI-MOM and WI determinations with the ansatz
\begin{align}
& \mathcal{O}^{\mathrm{RI}} - \mathcal{O}^{\mathrm{WI}}
= c_0 + c_1 \cdot a^2 + c_2 \cdot a^4,
\label{eq:RIvsWI_poly}
\end{align}
where 
$\mathcal{O}$ denotes either $Z_{V}$, $Z_{A}$ or $Z_{S}/Z_{P}$. We consider only fits with at least one degree of freedom. Specifically, we consider linear fits in $a^2$ using the five, four, or three finest lattice spacings, together with quadratic fits in $a^2$ using either all five or the four finest lattice spacings. The resulting continuum extrapolations are then combined using the BAIC procedure described in \cref{eq:AIC}. The individual fits and their BAIC combinations are shown in \cref{fig:RIvsWI}.

The BAIC-averaged continuum differences are
\begin{equation}
    \Delta Z_V = 0.05\,(31)\times 10^{-2}\,,
    \qquad
    \Delta Z_A = 0.17\,(15)\times 10^{-2}\,,
    \qquad
    \Delta\!\left(\frac{Z_S}{Z_P}\right)=2.5\,(2.4)\times 10^{-2}\,.
\end{equation}
As shown in \cref{fig:RIvsWI}, in all three cases, the differences between hadronic and RI-MOM determinations are substantially reduced as one approaches the continuum limit compared with those observed at finite lattice spacing, indicating that cutoff effects account for the dominant part of the discrepancy between the two determinations. At the continuum limit, the  difference between hadronic and RI-MOM determinations of $Z_V$ is fully consistent with zero, and $\Delta Z_A$ is consistent with zero at the $1.1\sigma$ level. Finally, the difference in the determinations of  $Z_S/Z_P$ is compatible with zero within about $1\sigma$.

\begin{figure}[htb]
\centering
\includegraphics[width=0.54\linewidth]{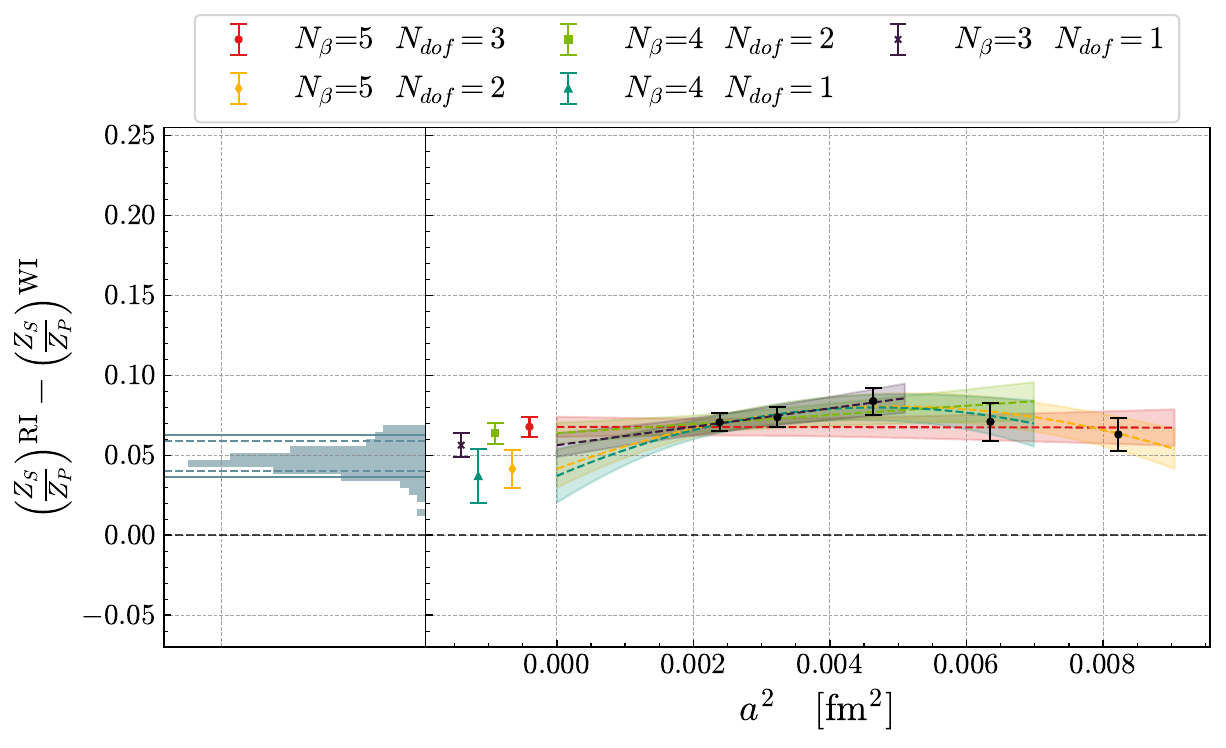} 
\caption{ 
Continuum extrapolation of the differences between the RI-MOM and Ward-identity (WI) determinations of $Z_S/Z_P$, when the logarithmic term is omitted from the momentum fits for $Z_P^{-1}$ and $Z_S^{-1}$.}
\label{fig:wrongZSvsZP}
\end{figure}
As an additional test of the logarithmically enhanced lattice artefacts discussed in~\cref{sec:hadr_cont_RIMOM}, we repeat the RI-MOM analysis of $Z_P^{-1}$ and $Z_S^{-1}$ omitting the logarithmic term from the momentum fit Ansatz. We use the same momentum intervals as in the standard analysis (see \cref{Tab:mome_kinlimits}) and repeat both the BAIC averaging and the continuum extrapolation of the difference between hadronic and RI-MOM values using \cref{eq:RIvsWI_poly}. The resulting continuum extrapolation is shown in \cref{fig:wrongZSvsZP}. In this case, we obtain $\Delta\!\left(Z_S/ Z_P\right)=5.0\,(1.3)\times 10^{-2}$, corresponding to a deviation from zero of about $3.8\sigma$, compared with the $1\sigma$ obtained in the standard analysis. The deterioration of the agreement in the continuum when the logarithmic term is omitted provides additional support for its inclusion in the momentum-fit Ansatz and indicates that a purely polynomial dependence on $a^2p^2$ is
insufficient to describe the cutoff dependence of the scalar and pseudoscalar estimators.

The comparison of $Z_S/Z_P$ is particularly relevant for the quark-mass analysis presented in the next section. Indeed, the equality of the RI-MOM and hadronic determinations in the continuum limit allows us to construct two equivalent estimators of the quark-mass renormalisation factor $Z_\mu$, the combined continuum extrapolation of which provides an additional handle on the associated cutoff effects and on systematic effects in the renormalisation procedure.

\section{Light, strange and charm quark masses}
\label{sec:qm}

Having precise values for the relevant RCs, we can determine the $ud$, $s$ and $c$ quark masses. The analysis combines the non-perturbative renormalisation factors determined from the reference $N_\beta=4$ analysis with the corresponding bare quark masses, followed by a continuum extrapolation of the resulting renormalised masses. The bare quark masses are determined in Ref.~\cite{ExtendedTwistedMass:2026nbv} from the $N_{f}=2+1+1$ lattice QCD ensembles B, C, D and E by matching the theory to the FLAG/Edinburgh definition of isoQCD~\cite{FlavourLatticeAveragingGroupFLAG:2024oxs}.
Their values are collected in \cref{tab:n211_info}.  
Ensemble A at $\beta = 1.726$ is excluded because it was not tuned sufficiently close to the physical pion point and would require a chiral extrapolation and careful matching to reach the same isoQCD point~\cite{ExtendedTwistedMass:2021gbo, ExtendedTwistedMass:2021qui, ExtendedTwistedMass:2022jpw}.
\begin{table}[tbh]
\centering
\begin{tabular}{ccccc}
\toprule
ensemble &  $a\mu_{ud}$ & $a\mu_{s}$ & $a \mu_{c}$ \\
\midrule 
B & $0.0006672(37)$ & $0.018334(85)$   & $0.23219(83)$   \\
C & $0.0005844(21)$ & $0.015989(52)$   & $0.19783(42)$   \\
D & $0.0004946(25)$ & $0.013551(60)$   & $0.16445(52)$   \\
E & $0.0004287(20)$ & $0.011754(45)$   & $0.14140(42)$   \\
\bottomrule

\end{tabular}
\caption{
Bare $ud$, $s$, and $c$ quark masses used in the subsequent analysis, determined in Ref.~\cite{ExtendedTwistedMass:2026nbv} by matching to the FLAG/Edinburgh definition of isoQCD~\cite{FlavourLatticeAveragingGroupFLAG:2024oxs}.}
\label{tab:n211_info}
\end{table}

In Wilson twisted-mass regularisation,  the quark masses are multiplicatively renormalised by the inverse of the pseudoscalar-density RC~\cite{Frezzotti:2003ni},
namely
\begin{equation}
m_f(\mu^2) \equiv Z_\mu(\mu^2) \, \mu_{f} = \frac{1}{Z_{P}(\mu^2)} \, \mu_{f}\,.
\end{equation}
Using the RI-MOM and WI determinations discussed in the previous sections, we can construct two estimators of $Z_\mu$ that are equivalent in the continuum limit,
\begin{equation}
    Z_\mu^{(1)} = \frac{1}{Z_P^{\mathrm{RI}}}\,,
    \qquad
    Z_\mu^{(2)} =
    \left(\frac{Z_S}{Z_P}\right)^{\mathrm{WI}}
    \frac{1}{Z_S^{\mathrm{RI}}}\,.
    \label{eq:Z_mu_variants}
\end{equation}
Indeed, the equality of the RI-MOM and WI determinations of $Z_S/Z_P$ in the continuum limit implies that the two definitions in \cref{eq:Z_mu_variants} approach the same quark-mass renormalisation factor as $a\to0$, while differing by cutoff effects at finite lattice spacing.

For each of the $ud$, $s$, and $c$ quark masses, we determine the continuum-limit value through a combined correlated extrapolation of the two estimators of the renormalized mass $m_f$ obtained using \cref{eq:Z_mu_variants}. The fit is performed with the Ansatz
\begin{equation}
    m_f^{(i)}(\beta)
    =
    m_f
    +
    \sum_{n=1}^{N_i} c_n^{(i)} (a^2)^n\,,
    \qquad i=1,2\,,
    \label{eq:renomass_fit}
\end{equation}
where the two estimators are constrained to share the same continuum-limit value $m_f$, while the coefficients $c_n^{(i)}$ and the polynomial degrees $N_i=1,2,3$ are allowed to differ between the two determinations.

The common continuum limit imposed in \cref{eq:renomass_fit} follows from the theoretical equivalence of the two definitions of $Z_\mu$. As discussed in \cref{sec:RIvsWI}, the continuum extrapolation of the difference between the RI-MOM and WI determinations of $Z_S/Z_P$ is compatible with zero at about the $1\sigma$ level. We therefore impose a common continuum limit in our  analysis, but assign an additional systematic uncertainty associated with this constraint.
To estimate this uncertainty, we repeat the continuum extrapolation, by employing a linear or quadratic fit in $a^2$ combined through a BAIC average, allowing the two estimators to have independent continuum limits and take half of the difference between the two continuum determinations as the associated systematic uncertainty, denoted by $\sigma_{\text{RI-WI}}$. This contribution is included in the final systematic uncertainty of the renormalised quark masses.

For each fit, the full correlation matrix among the data points is taken into account. The bare quark masses at different lattice spacings are treated as uncorrelated, since they are obtained from independent calculations. The WI determination of $Z_S/Z_P$ is also obtained independently of the RI-MOM analysis and does not introduce additional cross-correlations between the two $Z_\mu$ estimators in our treatment. On the other hand, both $Z_P^{\mathrm{RI}}$ and $Z_S^{\mathrm{RI}}$ are correlated across the different lattice spacings (see \cref{app:correlation}), while only weakly correlated with each other.

We consider $N_i=1,2,3$ in \cref{eq:renomass_fit}, corresponding to discretisation terms up to $\mathcal{O}(a^6)$. To avoid overfitting, we retain only combinations with at least three degrees of freedom. This leaves six fit Ans\"atze, the results of which are combined using the BAIC procedure of \cref{eq:AIC}. The uncertainty associated with the resulting BAIC average, including both the statistical and fit-systematic contributions, is denoted by $\sigma_{\mathrm{fit}}$.

\begin{figure}[tbh]
\centering
\includegraphics[width=.8\linewidth]{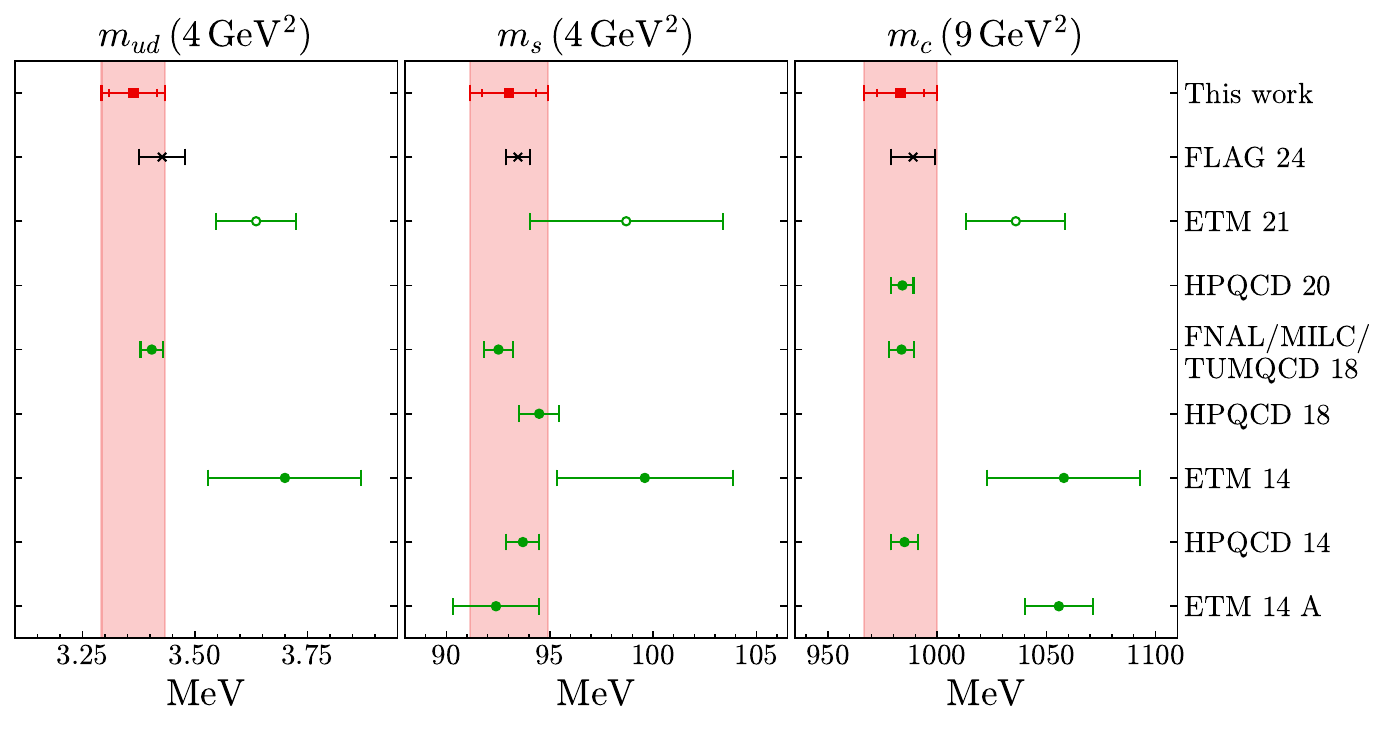}
\caption{ Comparison of the quark-mass determinations in the $\overline{\mathrm{MS}}$ scheme obtained in this work with the FLAG 24 averages~\cite{FlavourLatticeAveragingGroupFLAG:2024oxs} and with the individual lattice determinations entering the corresponding averages~\cite{EuropeanTwistedMass:2014osg,Chakraborty:2014aca,Alexandrou:2014sha, FermilabLattice:2018est,Hatton:2020qhk,ExtendedTwistedMass:2021gbo, Lytle:2018evc}. We also show the result for $m_s(4\,\gev^2)$ reported in Ref.~\cite{Alexandrou:2014sha}, but not included in the FLAG average.
}
\label{fig:comparison}
\end{figure}

After the continuum extrapolation, the results are converted to the $\overline{\mathrm{MS}}$ scheme and evolved to $4~\gev^2$ for the $ud$ and $s$ quarks and to $9~\gev^2$ for the $c$ quark. The corresponding RI-MOM to $\overline{\mathrm{MS}}$ conversion factor at the reference scale and the subsequent $\overline{\mathrm{MS}}$ evolution factors are
\begin{equation}
\frac{Z_{P}^{\overline{\text{MS}}}(21~\gev^2)}{Z_{P}^{\text{RI}}(21~\gev^2)} = 1.179\,(10)\,, \quad
\frac{Z_{P}^{\overline{\text{MS}}}(4~\gev^2)}{Z_{P}^{\overline{\text{MS}}}(21~\gev^2)} = 0.8296\,(29)
\,, \quad 
\frac{Z_{P}^{\overline{\text{MS}}}(9~\gev^2)}{Z_{P}^{\overline{\text{MS}}}(21~\gev^2)} = 0.9182\,(13)\,.
\end{equation}
The uncertainty associated with the perturbative evolution of the RCs is evaluated according to the prescription described in \cref{sec:evolution}, and an analogous procedure is used to determine the conversion uncertainty. We denote the combination of evolution and conversion systematic uncertainties as $\sigma_{\mathrm{match}}$.
The final uncertainty is then obtained by combining the three contributions in quadrature,
\begin{equation}
    \sigma_{\mathrm{tot}}^2 = \sigma_{\mathrm{fit}}^2 + \sigma_{\mathrm{match}}^2 + \sigma_{\text{RI-WI}}^2\,.
    \label{eq:mass_total_error}
\end{equation}
\begin{figure}[tb]
\centering
\includegraphics[width=0.48\linewidth, valign=c]{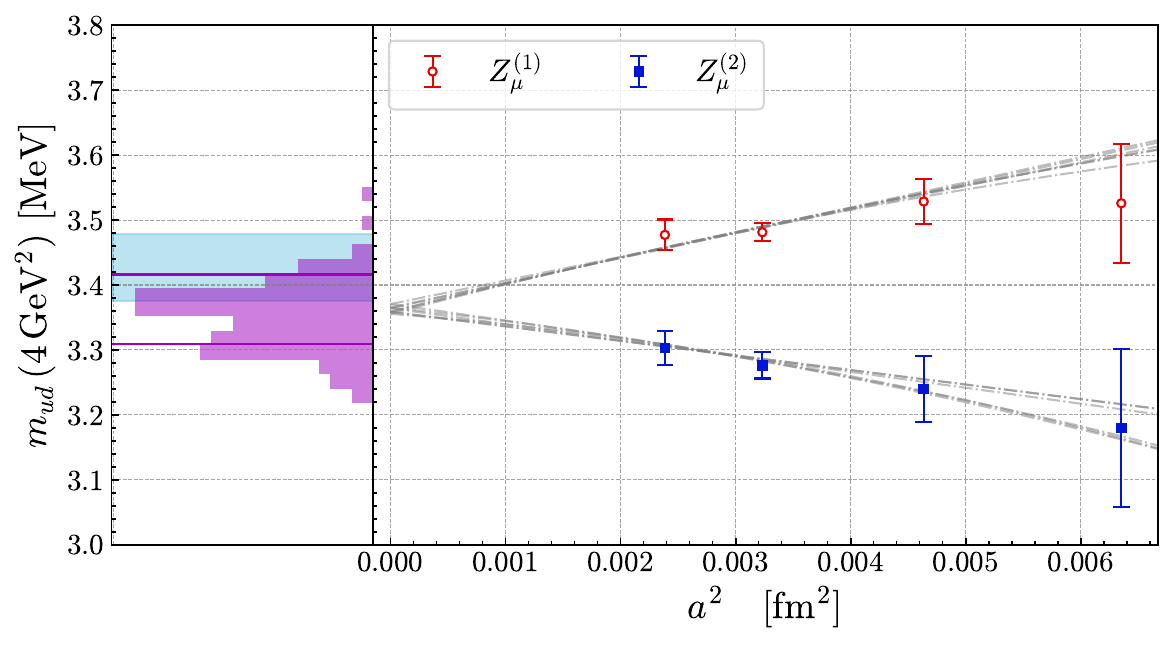}
\includegraphics[width=0.50\linewidth, valign=c]{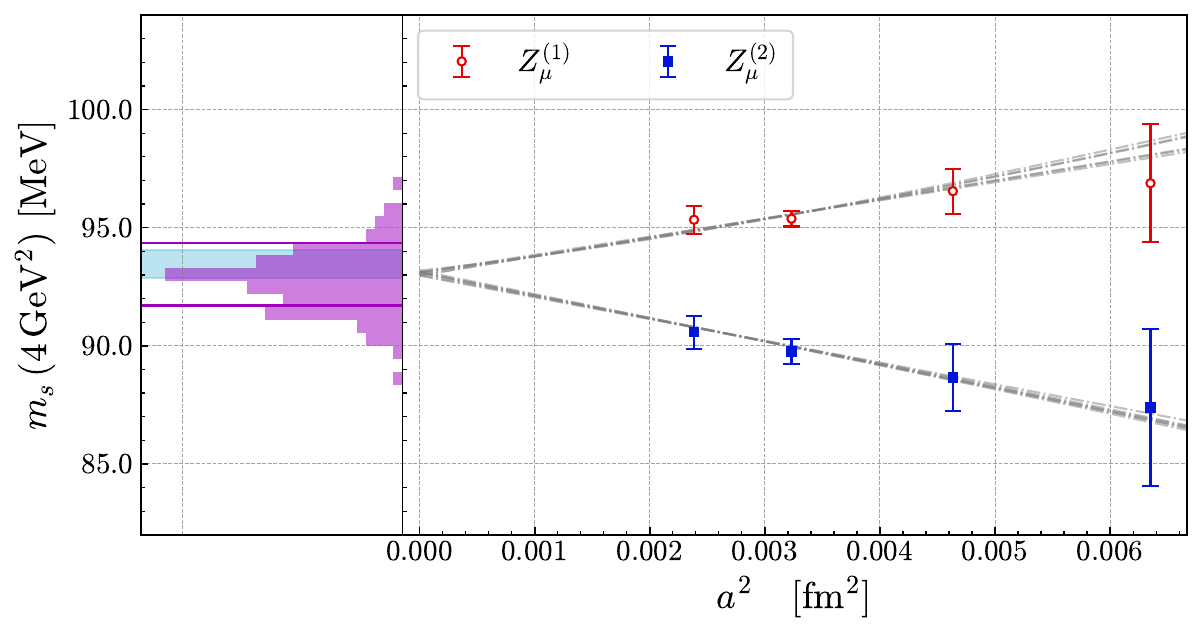}\\
\includegraphics[width=0.49\linewidth, valign=c]{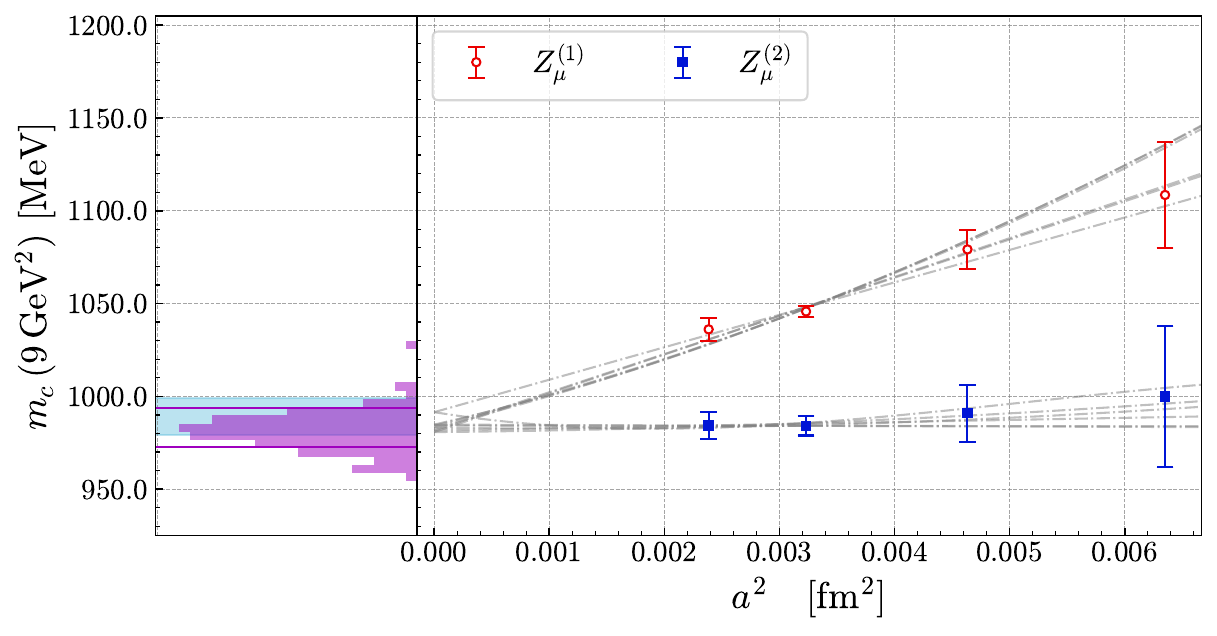}
\caption{ Continuum extrapolations of the renormalised $ud$, $s$, and $c$ quark masses in the $\overline{\rm MS}$ scheme. The red dots correspond to masses renormalised using $Z_\mu^{(1)}=1/Z_P^{\mathrm{RI}}$, while the blue squares use $Z_\mu^{(2)}=(Z_S/Z_P)^{\mathrm{WI}}/Z_S^{\mathrm{RI}}$. The results are converted to the $\overline{\rm MS}$ scheme and evolved to $4\,\gev^2$ for $ud$ and $s$ quarks and to $9\,\gev^2$ for the $c$ quark. The BAIC-weighted distributions are shown at the left edge of each panel and compared with the corresponding FLAG 24 average~\cite{FlavourLatticeAveragingGroupFLAG:2024oxs} (light-blue bands). The uncertainty associated with the perturbative conversion and evolution is not included in the figure.}
\label{fig:quarkmasses}
\end{figure}
The individual continuum fits and their BAIC combination are shown in~\cref{fig:quarkmasses}. For comparison with FLAG 24, the results displayed in the figure are converted to the $\overline{\mathrm{MS}}$ scheme. The corresponding perturbative uncertainty is not shown in the figure and enters only the final error budget.
Our final results are 
\begin{equation}
    m_{ud}(4\,\gev^2) = \mudR~\mev\,, \qquad 
    m_s   (4\,\gev^2) = \msR~\mev\,, \qquad 
    m_c   (9\,\gev^2) = \mcR~\mev\,,
    \label{eq:reno_mass}
\end{equation}
where the total uncertainties are obtained according to \cref{eq:mass_total_error}.
A detailed breakdown of the different contributions to the uncertainty is given in \cref{tab:quarkmasses}, together with the corresponding FLAG~24 averages and our previous ETM~21 determinations~\cite{ExtendedTwistedMass:2021gbo}. In~\cref{fig:comparison}, we plot our results alongside the FLAG~24 averages and the individual lattice determinations on which those averages are based.

Our results are in good agreement with the FLAG~24~\cite{FlavourLatticeAveragingGroupFLAG:2024oxs} determinations.
Compared to our previous ETM 21 determinations~\cite{ExtendedTwistedMass:2021gbo}, all three central values shift downwards. The largest relative shift is observed for the light and charm quark masses, while the strange quark mass remains compatible with the previous results. In terms of precision, once all systematic uncertainties are included, the total precision is substantially improved for $m_s$ and remains comparable to the previous determination for $m_{ud}$ and $m_c$.
\begin{table}[tb]
\centering
\renewcommand{\arraystretch}{1.4}
\begin{tabular}{lccc}
\toprule
 & $m_{ud}(4\,\gev^2)~[\mev]$
 & $m_s(4\,\gev^2)~[\mev]$
 & $m_c(9\,\gev^2)~[\mev]$
 \\
\midrule
This work & \mudRext & \msRext & \mcRext 
\\
FLAG 24~\cite{FlavourLatticeAveragingGroupFLAG:2024oxs}
& $3.427\,(51)$
& $93.46\,(58)$
& $989\,(10)$
\\
ETM 21~\cite{ExtendedTwistedMass:2021gbo} 
& $3.636(66)\smqty(+60 \\-57)$ 
& $98.7(2.4)\smqty(+4.0 \\ -3.2)$ 
& $1036\,(17)\smqty(+15 \\ -8)$ 
\\
\bottomrule
\end{tabular}
\caption{ Renormalised light, strange, and charm quark masses in the $\overline{\mathrm{MS}}$ scheme, compared with the FLAG 24 averages~\cite{FlavourLatticeAveragingGroupFLAG:2024oxs} and our previous ETM 21 determinations~\cite{ExtendedTwistedMass:2021gbo}. The lattice results entering the FLAG 24 averages are given in Refs.~\cite{EuropeanTwistedMass:2014osg,FermilabLattice:2018est,ExtendedTwistedMass:2021gbo} for $m_{ud}$, Refs.~\cite{EuropeanTwistedMass:2014osg,Chakraborty:2014aca,FermilabLattice:2018est,Lytle:2018evc,ExtendedTwistedMass:2021gbo} for $m_s$, and Refs.~\cite{EuropeanTwistedMass:2014osg,Chakraborty:2014aca,Alexandrou:2014sha,FermilabLattice:2018est,Hatton:2020qhk,ExtendedTwistedMass:2021gbo} for $m_c$. For the results of this work, the first uncertainty includes the statistical and continuum-fit systematic contributions, the second arises from the perturbative matching, and the third is obtained from the spread between the independent $m_f^{(1)}$ and $m_f^{(2)}$ continuum extrapolations. The total uncertainty is given in square brackets.}
\label{tab:quarkmasses}
\end{table}

The shifts in the central values reflect several changes in the current analysis. The previous determination used only the $Z_\mu^{(1)}$ estimator and the A, B, and C ensembles in the continuum extrapolation. 
The present analysis combines the two renormalisation prescriptions
$Z_\mu^{(1)}$ and $Z_\mu^{(2)}$, which differ by $\mathcal{O}(a^2)$
effects, providing an additional constraint on the extrapolation. The RCs are determined at five lattice spacings, including two finer than those available in ETM 21, while the final quark-mass continuum extrapolations use the four finer spacings, B--E.
In addition, the use of momentum sources greatly reduces the statistical uncertainties of the RI-MOM estimators and allows for a more detailed analysis of their quark-mass and momentum dependence. On the theoretical side, logarithmically enhanced non-perturbative lattice artefacts of the form $\big[(a\Lambda_{\mathrm{QCD}})^2\log(a^2p^2)\big]$, discussed in \cref{sec:hadr_cont_RIMOM}, are now explicitly accounted for in the numerical analysis.
Because of the improvements in the statistical accuracy of the primary lattice correlators and in the analysis of the cutoff effects inherent in the RI\textquotesingle-MOM RC estimators, we consider the results of \cref{eq:reno_mass} to supersede those of ETM 21~\cite{ExtendedTwistedMass:2021gbo}.

It is worth stressing that the difference between the ETM 21 results and other lattice determinations available at the time should not be attributed to the use of RI-MOM per se. Rather, the analysis presented here shows that RI-MOM estimators can be particularly sensitive to hadronic contaminations and to the associated cutoff effects, owing to the exceptional kinematics of the scheme. This includes the logarithmically enhanced contributions discussed in \cref{sec:hadr_cont_RIMOM}, the proper treatment of which is important for a controlled continuum extrapolation. Such effects are more strongly suppressed in RI-SMOM but  require greater care in RI-MOM analyses. Further improvements could be
achieved by developing a strategy to determine these cutoff effects
of hadronic origin independently and subtract them from the RI-MOM
estimators.

\begin{figure}[tbh]
\centering
\includegraphics[width=0.99\linewidth]{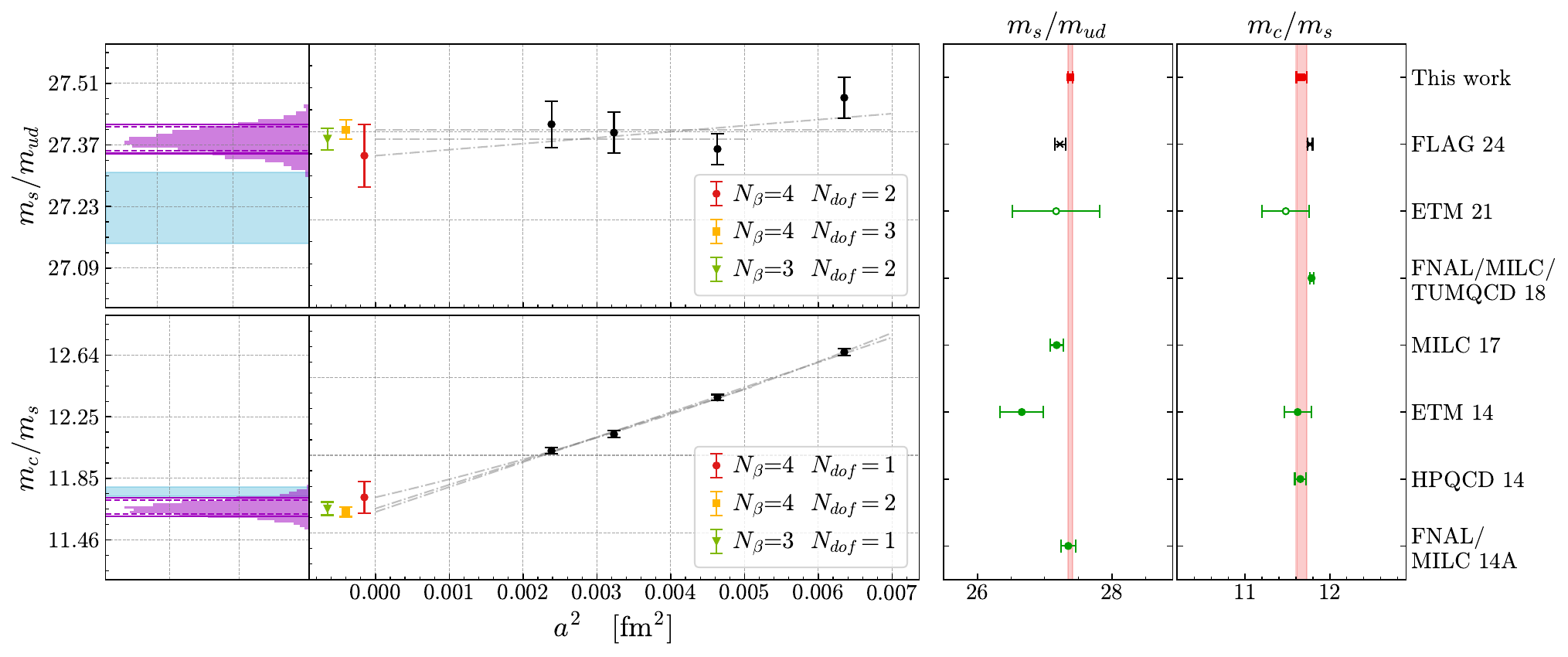}
\caption{Left: the continuum extrapolation of the quark mass ratios $m_s/m_{ud}$ (top) and $m_c/m_s$ (bottom). On the leftmost side, the BAIC distribution is shown in purple, while the FLAG 24 average is represented by the light-blue band. Right: the comparison of our results with the FLAG average~\cite{FlavourLatticeAveragingGroupFLAG:2024oxs} and with the individual lattice determinations entering the corresponding averages~\cite{EuropeanTwistedMass:2014osg,Chakraborty:2014aca,FermilabLattice:2018est,ExtendedTwistedMass:2021gbo, FermilabLattice:2014tsy, Bazavov:2017lyh} }
\label{fig:mass_ratio}
\end{figure}

We also determine the ratios of quark masses $m_c/m_s$ and $m_s/m_{ud}$ in the FLAG/Edinburgh definition of isoQCD. The common quark-mass RC cancels in each ratio, so we form both ratios directly from the tuned bare masses reported in~\cref{tab:n211_info}.
For $m_c/m_s$, we consider linear and quadratic fits in $a^2$ using the four finest lattice spacings, together with a linear fit using the three finest. For the nearly flat $m_s/m_{ud}$ data, we use instead constant and linear fits to the four finest spacings, supplemented by a constant fit to the three finest.
The BAIC averages of these fits give
\begin{equation}
\frac{m_s}{m_{ud}}=\msudRext
\qquad \qq{and} \qquad
\frac{m_c}{m_s}=\mcsRext
\label{eq:quark_mass_ratios}
\end{equation}
where the first uncertainty is statistical, the second is systematic and due to model averaging, and the brackets give their quadrature sum.
In \cref{fig:mass_ratio} we show the continuum extrapolations of $m_c/m_s$ and $m_s/m_{ud}$ and compare the extrapolated values with the FLAG~24 averages.
Our result for $m_c/m_s$ agrees closely with the $N_f=2+1+1$ average of $11.766\,(30)$, while $m_s/m_{ud}$ lies about $0.6\%$ above the corresponding average of $27.227\,(81)$ and is close to the $N_f=2+1$ value of $27.42\,(12)$~\cite{FlavourLatticeAveragingGroupFLAG:2024oxs}. 
Our results are also compatible with our previous ETM 21 determinations~\cite{ExtendedTwistedMass:2021gbo}, obtained from a subset of gauge ensembles. That analysis combined results based on mesonic and baryonic inputs for scale setting and quark-mass tuning, using isoQCD prescriptions whose differences were negligible at the precision of that study. With the smaller uncertainties reached here, even small mistunings in the quark masses can affect these ratios, so precise comparisons require a common isoQCD prescription or prescriptions that are compatible within the quoted uncertainties. %
\section{Conclusions}
\label{sec:conclusions}

We have determined non-perturbatively the RCs of the quark field and non-singlet quark bilinear operators for the Wilson-clover twisted-mass gauge ensembles produced by the ETM Collaboration. The calculation was performed in the mass-independent RI\textquotesingle-MOM scheme using dedicated $N_f=4$ degenerate ensembles at the five bare gauge couplings of the $N_f=2+1+1$ simulations of isoQCD. These simulations have quark masses tuned close to the FLAG/Edinburgh definition~\cite{FlavourLatticeAveragingGroupFLAG:2024oxs} and cover inverse lattice spacings $a^{-1}\simeq 2.2$--$4.0\,\mathrm{GeV}$.

A central outcome of this work is an improved control of hadronic contaminations and cutoff effects, whose treatment is particularly delicate in the exceptional kinematics of RI\textquotesingle-MOM. In addition to continuum hadronic contaminations, we have identified non-perturbative lattice artefacts of the form $(a\Lambda_{\rm QCD})^2\log(a^2p^2)$, which cannot be removed by lattice perturbation theory. Accounting for these contributions in the momentum-fit ansatz for $Z_V$, $Z_P$, $Z_S$ and $Z_T$, we obtain sub-percent precision for $Z_q$, $Z_A$ and $Z_V$ at all lattice spacings. For $Z_P$, $Z_S$ and $Z_T$, the precision ranges from a few percent at the coarsest lattice spacing to about $0.5\%$ at the finest ones.

For the scale- and scheme-independent quantities $Z_V$, $Z_A$ and $Z_S/Z_P$, complementary hadronic WI determinations in a mixed-action setup achieve sub-permille precision at the four finer lattice spacings and permille precision at the coarsest one. These results provide a stringent test of the RI\textquotesingle-MOM analysis: the differences between the two determinations decrease substantially towards the continuum limit and are compatible with zero within roughly one standard deviation. For $Z_S/Z_P$, omitting the logarithmic cutoff term significantly worsens this agreement, supporting its inclusion in the analysis.

Using two determinations of the mass renormalisation constant $Z_\mu$, which are equivalent in the continuum limit, one based on RI\textquotesingle-MOM results and the other combining RI\textquotesingle-MOM and WI results, we have computed the renormalised $ud$, $s$ and $c$ quark masses in the $\overline{\mathrm{MS}}$ scheme with total uncertainties of about $2\%$. The resulting masses agree well with the FLAG 24 averages~\cite{FlavourLatticeAveragingGroupFLAG:2024oxs}. 
From the same tuned bare masses, we also determine the ratios $m_s/m_{ud}$ and $m_c/m_s$, in which the common quark-mass RC cancels, achieving precisions of about $0.1\%$ and $0.5\%$, respectively. Our result for $m_s/m_{ud}$ lies about $0.6\%$ above the FLAG 24 $N_f=2+1+1$ average, while $m_c/m_s$ agrees closely with the corresponding average~\cite{FlavourLatticeAveragingGroupFLAG:2024oxs}.

Compared with our previous ETM 21 determinations~\cite{ExtendedTwistedMass:2021gbo}, all three quark-mass central values shift downwards, with the largest relative shift occurring for $m_{ud}$ and $m_c$, while $m_s$ remains marginally compatible with the earlier results. Both mass ratios are also compatible with the ETM 21 determinations~\cite{ExtendedTwistedMass:2021gbo}, with uncertainties reduced by factors of approximately 17 and 4 for $m_s/m_{ud}$ and $m_c/m_s$, respectively. The improved determinations of both quark masses and mass-ratios benefit from finer lattice spacings and more precise quark-mass tuning. Furthermore, for the renormalised masses, additional improvements come from the use of momentum sources and from the treatment of hadronic contaminations and logarithmically enhanced cutoff effects in the RC analysis.
The present quark-mass results therefore supersede those of Ref.~\cite{ExtendedTwistedMass:2021gbo}.

The RCs obtained here can be used directly in other ETMC $N_f=2+1+1$ calculations involving local quark bilinear operators. Simulations at even finer lattice spacings are in progress or planned, and the methods developed in this work provide a framework for determining the RCs required for those ensembles. Further developments include cross-checks of the scale-dependent RCs using non-exceptional RI-SMOM or gradient-flow-based schemes. These developments offer routes to further constrain systematic effects and reduce the uncertainties in the RCs, particularly $Z_P$ and $Z_S$, and consequently in the renormalised quark masses.

\begin{acknowledgments}
This paper is dedicated to the memory of our colleague, Prof. Giancarlo Rossi, who encouraged and carefully followed this work, gave valuable contributions to several discussions during the data analysis and sadly passed away in February 2025.
We are grateful to Georg Bergner, Martha Constantinou, Enrico Fiorenza and Urs Wenger for their valuable contributions to this work in the initial stages of the project.
We warmly thank Nazario Tantalo for very useful discussions on hadronic contaminations in lattice RC estimators
and we also thank all members of ETMC for the most enjoyable collaboration.

C.A., S.B., A.E. and G.S.  acknowledge partial support from the projects Baryon8 (POSTDOC/0524/0001), MuonHVP (EXCELLENCE/0524/0017),  DeNuTra (EXCELLENCE/0524/0455), IMAGE-N (EXCELLENCE/0524/0459), HyperON (VISION ERC-PATH 2/0524/0001), StrongILA (EXCELLENCE/0524/0001), HiQO (POST-DOC/0925-ROandOther/0148), of Cyprus through the Research and Innovation Foundation within the framework of the Cohesion Policy Programme ``THALIA 2021-2027’'.
C.A. and B.P. are  partly supported by the European Union’s HORIZON MSCA Doctoral Networks programme, under Grant Agreement No. 101072344, project AQTIVATE (Advanced computing, QuanTum algorIthms and data-driVen Approaches for science, Technology and Engineering) and the ENGAGE  project under the Marie Sklodowska-Curie COFUND scheme with Grant Agreement No. 101034267, respectively.
V.L., F.S., G.G., R.F., L.M., C.T. and A.E. have been supported by the Italian Ministry of University and Research (MUR) under the grant PNRR-M4C2-I1.1-PRIN 2022-PE2 Non-perturbative aspects of fundamental interactions, in the Standard Model and beyond F53D23001480006 funded by
E.U.-NextGenerationEU.
This project received funding from the European Research Council (ERC) via the project ``LEEX'' grant agreement 101170304. Funded by the European Union. Views and opinions expressed are, however, those of the author(s) only and do not necessarily reflect those of the European Union or the European Research Council Executive Agency (ERCEA). Neither the European Union nor the ERCEA can be held responsible for them.
%
%
%

%
The authors gratefully acknowledge the Gauss Centre for Supercomputing e.V. (www.gauss-centre.eu) for funding this project by providing computing time through the John von Neumann Institute for Computing (NIC) on the GCS Supercomputers JUWELS~\cite{JUWELS}, JUWELS Booster~\cite{JUWELS-BOOSTER} and JUPITER Booster at J\"ulich Supercomputing Centre (JSC).
We are grateful to CINECA and EuroHPC JU for awarding this project access to Leonardo supercomputing facilities hosted at CINECA. We gratefully acknowledge EuroHPC JU for the computer time on Leonardo-Booster provided to us through the Extreme Scale Access Call grants EHPC-EXT-2023E01-007 and EHPC-EXT-2024E01-027. We gratefully acknowledge CINECA for the provision of GPU time under the specific initiative INFN-LQCD123.
\end{acknowledgments}

\appendix
\section{Projectors and variants of RI\textquotesingle-MOM conditions}
\label{App:Projectors}

The massless amputated vertex functions of the quark bilinear operators entering the RI\textquotesingle-MOM conditions take the following form in the continuum (in Euclidean space)~\cite{Gracey:2003yr}:
\begin{align}
        \Lambda_{S} (p) &= \Sigma_1^S (p^2) \ \openone, \\
        \Lambda_{P} (p) &= \Sigma_1^P (p^2) \ \gamma_5, \\
      \Lambda_{V_{\mu}} (p) &= \Sigma_1^V (p^2) \ \gamma_{\mu} + \Sigma_2^V (p^2) \ \frac{\slashed{p}}{p^2} p_\mu, \\
      \Lambda_{A_{\mu}} (p) &= \Sigma_1^A (p^2) \ \gamma_{\mu}\gamma_5  + \Sigma_2^A (p^2) \  \frac{\slashed{p}}{p^2} p_\mu \gamma_5, \\
      \Lambda_{T_{\mu \nu}} (p) &= \Sigma_1^T (p^2) \ \sigma_{\mu \nu} + \Sigma_2^T (p^2) \ \frac{\slashed{p}}{p^2} (\gamma_\mu p_\nu - \gamma_\nu p_\mu),
\end{align}
where $\Sigma_2^V (p^2) = \Sigma_2^A (p^2) = \mathcal{O} (\alpha_s^2)$ in Landau gauge, and $\Sigma_2^T (p^2) = \mathcal{O} (\alpha_s^5)$. The structures appearing above are allowed by rotational symmetry. On a lattice, where rotational symmetry is reduced to hypercubic, additional structures occur that vanish in the continuum limit. In this appendix, we examine different versions of projectors employed in RI-MOM-like conditions of the operators under study, leading to different definitions of their renormalisation factors, which have the same tree-level values but different higher-order contributions, including different lattice discretisation effects and nonperturbative hadronic contaminations.

The most standard choice of projectors involves the tree-level structures of the vertex functions:
\begin{equation}
P^{[1]}_{O_\Gamma} = \Gamma^\dagger /\mathfrak{L}_\Gamma
\end{equation}
where $\mathfrak{L}_\Gamma = \mathrm{Tr}[\Gamma \Gamma^\dagger]$ is a normalisation factor which ensures that the amputated and projected Green function is~1 at tree level. Applying these projectors in~\cref{eq:RIcondGamm}, the projected vertex functions take the following form (up to discretisation effects):
\begin{align}
\mathcal{V}^{[1]}_S &= \frac{1}{12} {\rm Tr} \left[ \Lambda_{S} (p) \cdot \mathbbm{1} \right] = \Sigma_1^S (p^2), \\
\mathcal{V}_P^{[1]} &= \frac{1}{12} {\rm Tr} \left[ \Lambda_{P} (p) \cdot \gamma_5 \right] = \Sigma_1^P (p^2), \\
\mathcal{V}_V^{[1]} &= \frac{1}{4 \cdot 12} \sum_{\mu} {\rm Tr} \left[ \Lambda_{V_{\mu}} (p) \cdot \gamma_\mu \right] = \Sigma_1^V (p^2) + \frac{1}{4} \Sigma_2^V (p^2), \\
\mathcal{V}_A^{[1]} &= \frac{1}{4 \cdot 12} \sum_{\mu} {\rm Tr} \left[ \Lambda_{A_{\mu}} (p) \cdot \gamma_5 \gamma_\mu \right] = \Sigma_1^A (p^2) + \frac{1}{4} \Sigma_2^A (p^2), \\
\mathcal{V}_T^{[1]} &= \frac{1}{6 \cdot 12} \sum_{\mu < \nu} {\rm Tr} \left[ \Lambda_{T_{\mu \nu}} (p) \cdot \sigma_{\nu\mu} \right] = \Sigma_1^T (p^2) - \frac{1}{2} \Sigma_2^T (p^2),
\end{align}
where summations over Lorentz indices are employed. The resulting vertex functions contain combinations of the form factors $\Sigma_i^\Gamma$, except in the scalar and pseudoscalar cases, where only one form factor is present. A disadvantage of this choice of projectors is that for the vector and axial-vector cases, the WI for the conserved vector and axial non-singlet currents (in the continuum) is violated, resulting in a non-zero anomalous dimension for the corresponding operators. 

\begin{figure}[!htbp]
\centering
\includegraphics[width=0.3\linewidth]{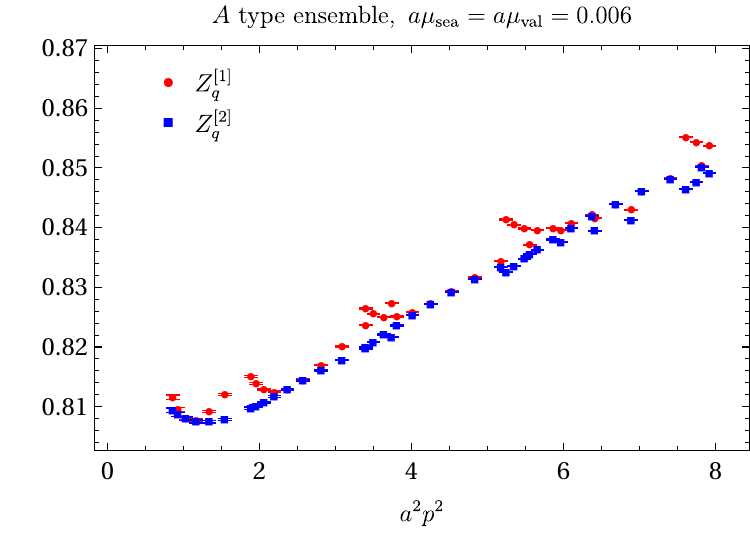} 
\includegraphics[width=0.3\linewidth]{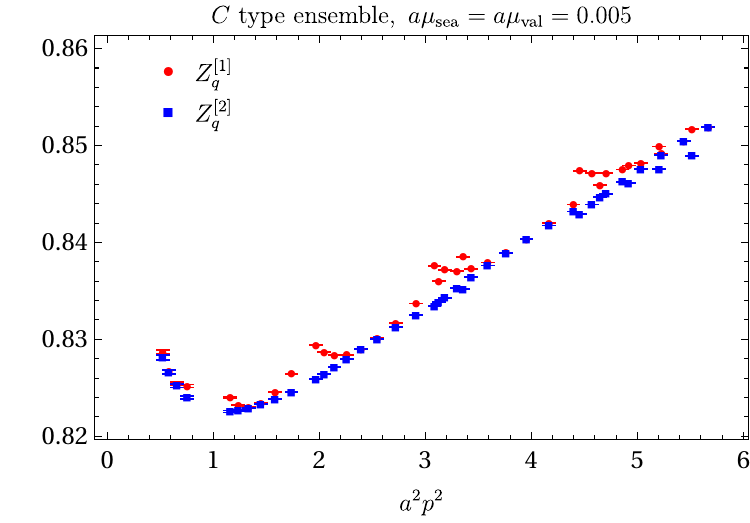} 
\includegraphics[width=0.3\linewidth]{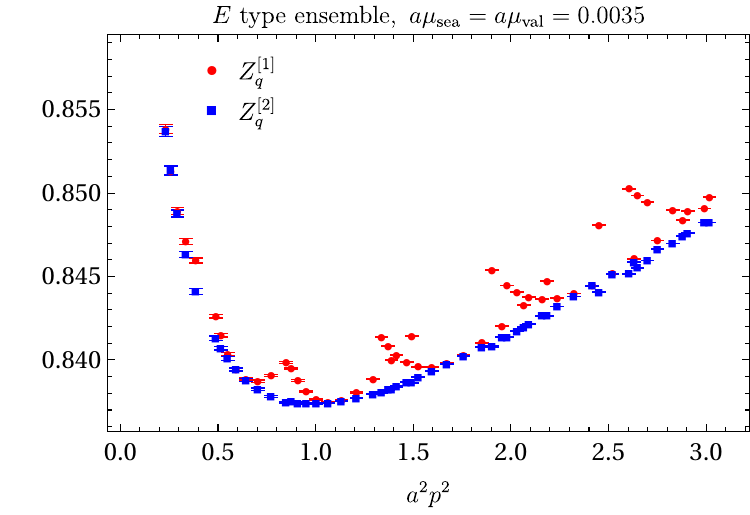} \\
\includegraphics[width=0.3\linewidth]{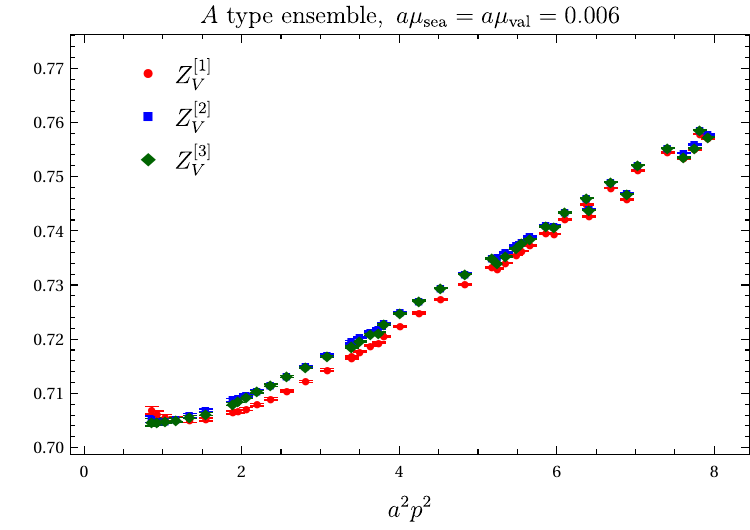} 
\includegraphics[width=0.3\linewidth]{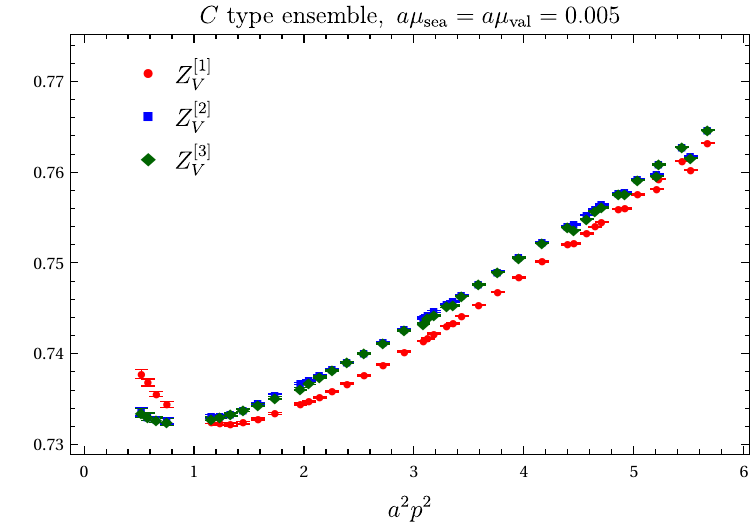} 
\includegraphics[width=0.3\linewidth]{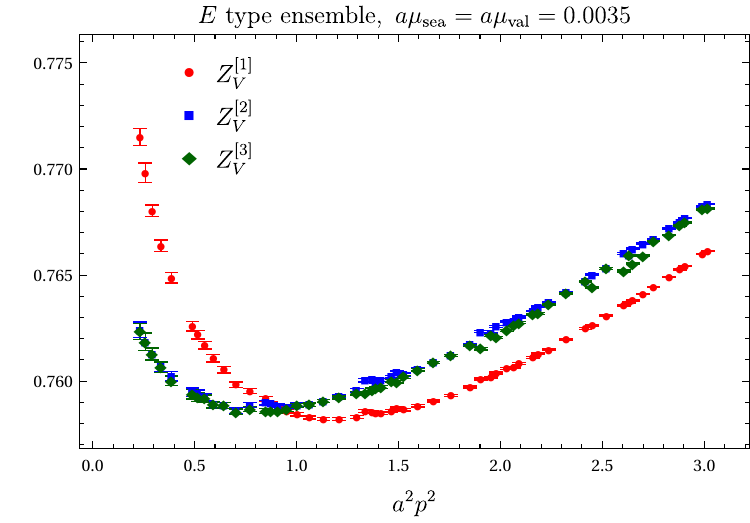} \\
\includegraphics[width=0.3\linewidth]{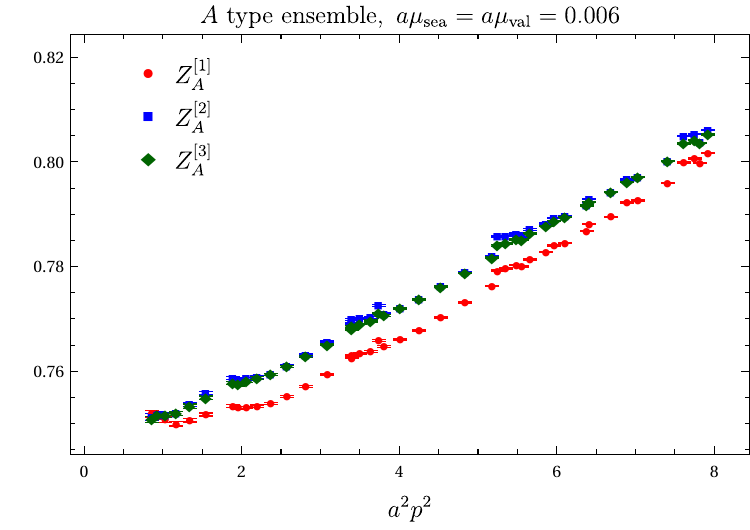} 
\includegraphics[width=0.3\linewidth]{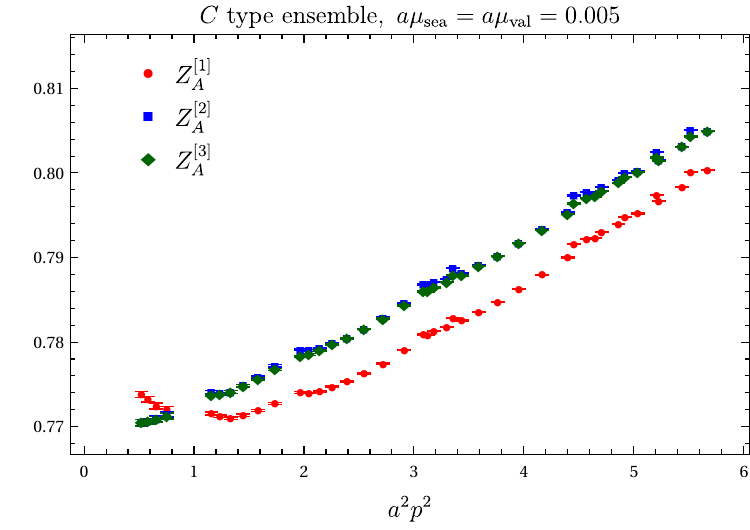} 
\includegraphics[width=0.3\linewidth]{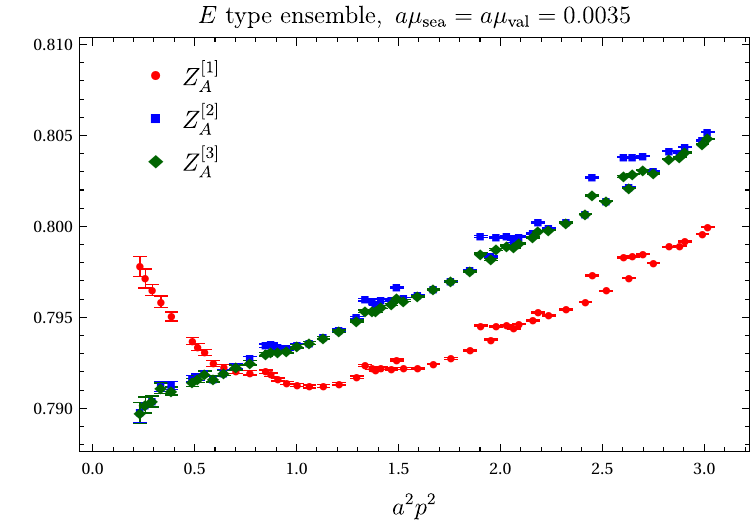} \\
\includegraphics[width=0.3\linewidth]{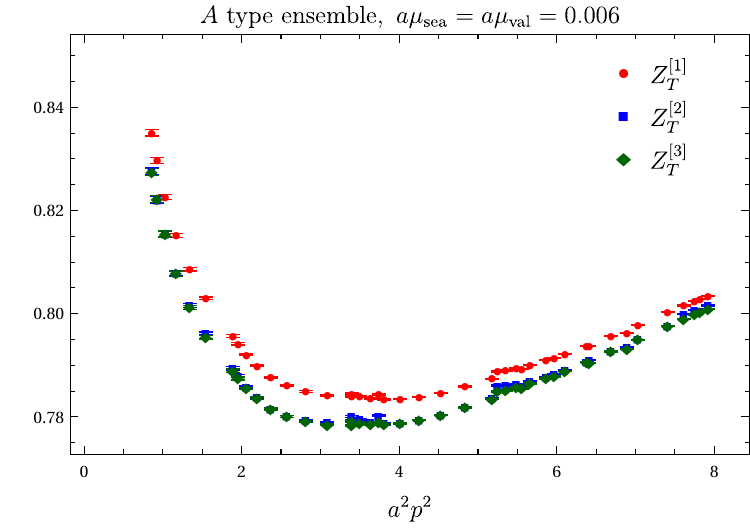} 
\includegraphics[width=0.3\linewidth]{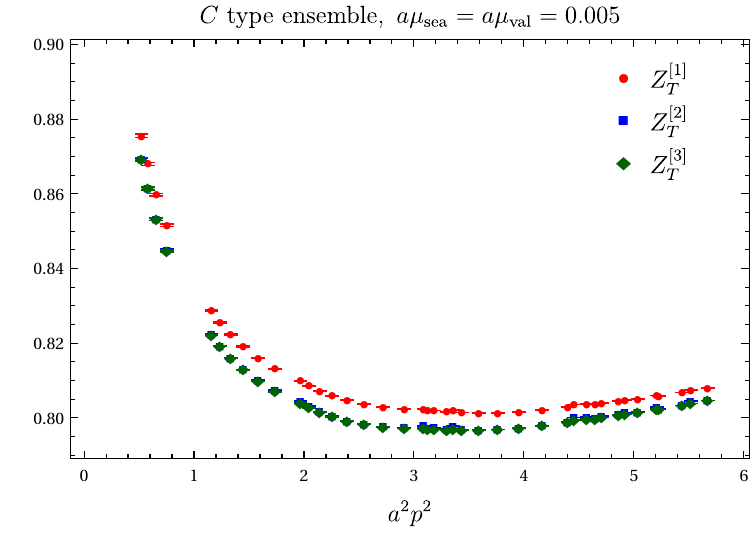} 
\includegraphics[width=0.3\linewidth]{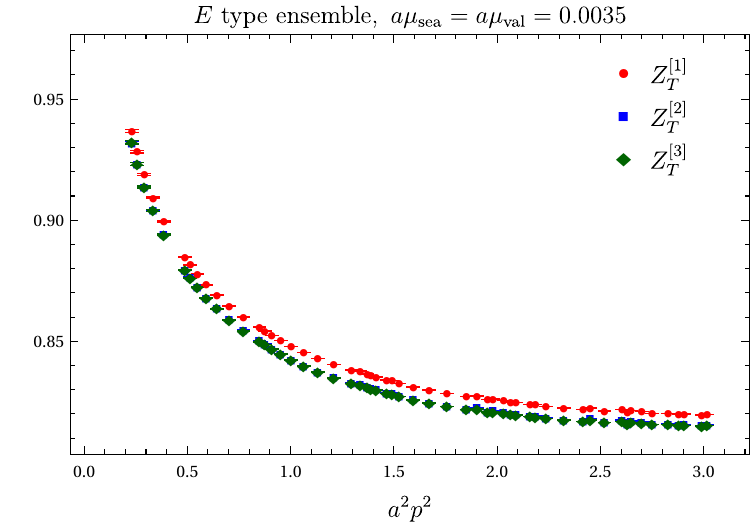}
\caption{ Comparison of the RCs obtained using different projectors in the RI\textquotesingle-MOM renormalisation conditions for the quark field (first row) and for the vector, axial, and tensor bilinears (second to fourth rows, respectively). Results are shown before the subtraction of one-loop lattice artefacts and at the unitary point, $\mu_{\rm val}=\mu_{\rm sea}$, for the lattice spacings corresponding to ensembles A, C and E.}
\label{fig:projectors}
\end{figure}

A second choice of projectors includes the following transverse-like structures for the vector, axial-vector and tensor cases:
\begin{gather}
    P^{[2]}_{V_\mu} = \frac{1}{3 \cdot 12} \sum_\nu \gamma_\nu \left(\delta_{\nu \mu} - \frac{\tilde{p}_\nu \tilde{p}_\mu}{\tilde{p}^2} \right), \qquad
    P^{[2]}_{A_\mu} = \gamma_5 \, P^{[2]}_{V_\mu},
    \\
   P^{[2]}_{T_{\mu\nu}} = \frac{1}{6 \cdot 12} \sum_{\rho, \tau} \sigma_{\rho \tau} \left[ \delta_{\rho \nu} \left(\delta_{\tau \mu} - 2\, \frac{\tilde{p}_\tau \tilde{p}_\mu}{\tilde{p}^2} \right) - \delta_{\rho \mu} \left(\delta_{\tau \nu} - 2 \, \frac{\tilde{p}_\tau \tilde{p}_\nu}{\tilde{p}^2} \right) \right]. 
\end{gather}
The resulting projected vertex functions are: 
\begin{gather}
    \mathcal{V}^{[2]}_V = \sum_{\mu} {\rm Tr} \left[ \Lambda_{V_{\mu}} (p) \cdot P^{[2]}_{V_\mu}\right] = \Sigma_1^V (p^2), \quad
    \mathcal{V}^{[2]}_A = \sum_{\mu} {\rm Tr} \left[ \Lambda_{A_{\mu}} (p) \cdot P^{[2]}_{A_\mu} \right] = \Sigma_1^A (p^2), \\
    \mathcal{V}^{[2]}_T = \sum_{\mu < \nu} {\rm Tr} \left[ \Lambda_{T_{\mu \nu}} (p) \cdot P^{[2]}_{T_{\mu\nu}} \right] = \Sigma_1^T (p^2).
\end{gather}
In contrast to the first choice of projectors, the second projectors isolate only the form factor $\Sigma_1^\Gamma (p^2)$ multiplying the tree-level structure of each vertex function. This choice still yields a leading-order value of 1 for each RC, and although only one of the two form factors is used in the renormalisation condition, the elimination of divergent terms is guaranteed for both. By isolating only $\Sigma_1 (p^2)$, the WI is preserved for the vector and axial-vector non-singlet currents, making this choice of projectors favourable. Also, as illustrated in~\cref{fig:projectors}, the renormalisation functions ($Z_\Gamma = Z_q/\mathcal{V}_\Gamma$) exhibit a smoother dependence on $p^2$ compared to the first projectors, particularly at smaller $p^2$ values. This suggests that hadronic contaminations proportional to $1/p^2$ are effectively mitigated by these projectors. For the scalar and pseudoscalar cases, where only one structure occurs, there is no alternative choice of projectors besides the first option. 
A slightly improved version of the second choice is considered as the third choice of projectors, which reduces rotational-symmetry $O(4)$ breaking effects, allowing for a modest relaxation of the criterion used in~\cref{dem_ratio}. The projectors are:
\begin{gather}
    P^{[3]}_{V_\mu} = \frac{1}{12\,(N_p -1)} \sum_\nu \gamma_\nu \left(\delta_{\nu \mu} - \frac{1}{N_p}\frac{\tilde{p}_\nu}{\tilde{p}_\mu} \right), \quad
    P^{[3]}_{A_\mu} = \gamma_5 \, P^{[3]}_{V_\mu} 
    \qquad
    \ [N_p>1], 
    \\
   P^{[3]}_{T_{\mu\nu}} = \frac{1}{12\,(N_p - 1) (N_p - 2)} \sum_{\rho, \tau} \sigma_{\rho \tau} \left[ \delta_{\rho \nu} \left(\delta_{\tau \mu} - \frac{2}{N_p} \frac{\tilde{p}_\tau}{\tilde{p}_\mu} \right) - \delta_{\rho \mu} \left(\delta_{\tau \nu} - \frac{2}{N_p} \frac{\tilde{p}_\tau}{\tilde{p}_\nu} \right) \right], \ [N_p>2]. 
\end{gather} 
The resulting projected vertex functions differ from those of the second projectors by lattice artefacts:
\begin{gather}
    \mathcal{V}^{[3]}_V = {\sum_{\mu}}^{\,\prime} \,\mathrm{Tr} \left[ \Lambda_{V_{\mu}} (p) \cdot P^{[3]}_{V_\mu}\right] = \Sigma_1^V (p^2), \quad
    \mathcal{V}^{[3]}_A = {\sum_{\mu}}^{\,\prime} \,\mathrm{Tr} \left[ \Lambda_{A_{\mu}} (p) \cdot P^{[3]}_{A_\mu} \right] = \Sigma_1^A (p^2), \\
    \mathcal{V}^{[3]}_T = \frac{1}{2} {\sum_{\mu\neq\nu}}^{\,\prime} \,\mathrm{Tr} \left[ \Lambda_{T_{\mu \nu}} (p) \cdot P^{[3]}_{T_{\mu\nu}} \right] = \Sigma_1^T (p^2).
\end{gather}
The primed sums appearing in the equations above are taken over the $N_p$ non-zero Lorentz components of the external lattice momentum $a \tilde{p}_\mu = \sin(a p_\mu)$. In this work, we employ the third option, which has smaller systematic effects.

Similarly, we explore two versions of renormalisation conditions for the renormalisation factor of quark field $Z_q$ as discussed in the main text:
\begin{align}
    Z_q^{[1]} &= -\frac{i}{12} \, \mathrm{Tr}\left.\left[  \langle S_q(p)\rangle^{-1} \, \frac{  \slashed{\tilde{p}}}{\tilde{p}^2} \right]\right|_{p^2=\mu^2}, 
    \label{eq:Zq_RIprime_lat}
    \qquad 
    Z_q^{[2]} = -\frac{i}{12\, N_p} \, {\sum_\mu}^{\,\prime} \, \mathrm{Tr}\left.\left[ \langle S_q(p)\rangle^{-1} \, \frac{\gamma^\mu}{\tilde{p}^\mu}\right]\right|_{p^2=\mu^2},
\end{align}
where the primed sum is over the $N_p$ non-zero Lorentz components of the lattice momentum $a\tilde{p}_\mu$. The second version has smaller ${O} (4)$ breaking effects (see~\cref{fig:projectors}) and thus, it is adopted in the final analysis.

\section{Ward-Takahashi identities for the vector and axial channels}
\label{app:WTI_protection}

For the vector and axial-vector operators, the OPE analysis is supplemented by the study, up to $\mathcal{O}(a)$ artefacts, of the corresponding Ward-Takahashi identities.
These are most conveniently written in the twisted basis, in which the simulated action and the estimators of \cref{eq:lattice_estimators} are defined.
We therefore first recall how the operators $O_\Gamma$ in~\cref{eq:O_Gamma} relate to their physical-basis counterparts.

Writing the physical fields as $\psi=e^{i\omega\gamma_5\tau_3/2}\chi$, with $\tau_3=\mathrm{diag}(1,-1)$ and $\omega=\pi/2$ at maximal twist, the twist rotation leaves the scalar, pseudoscalar and tensor charged bilinears unchanged and exchanges the vector and axial ones. 
Hence~\cite{Alexandrou:2012mt, Frezzotti:2000nk, Frezzotti:2003ni},
\begin{equation}
    O_S = O_S^{\mathrm{ph}}\,, \qquad O_P = O_P^{\mathrm{ph}}\,, \qquad O_T = O_T^{\mathrm{ph}}\,, \qquad
    O_{V_\mu} = i\,O_{A_\mu}^{\mathrm{ph}}\,, \qquad O_{A_\mu} = i\,O_{V_\mu}^{\mathrm{ph}}\,.
    \label{eq:twist_mapping}
\end{equation}
Accordingly, $Z_V$ renormalises the  axial current and $Z_A$ the  vector current in the physical basis. Consistently, in the twisted basis it is the charged bilinear $O_{A_\mu}$ that is conserved, while the bilinear $O_{V_\mu}$ obeys a partially-conserved (twisted-PCVC, i.e.\ physical PCAC) relation,
\begin{equation}
   Z_A \partial_\mu O_{A_\mu} = 0\,, \qquad
    Z_V \partial_\mu O_{V_\mu} = 2i\mu_q\, O_P \qquad (\omega=\pi/2)\,,
    \label{eq:PCVC}
\end{equation}
with $\mu_q$ the bare twisted quark mass, while the $m_0$ contribution is tuned away at maximal twist.

At maximal twist and neglecting $\mathcal{O}(a)$ artefacts,
we can also write the inverse quark propagator as follows,
\begin{equation}
    \langle S_{u,d}(p)\rangle^{-1} = i\slashed p\,\Sigma_q(p^2) \pm i\gamma_5\,\mathcal{M}(p^2)\,,
    \label{eq:prop_decomposition_tw}
\end{equation}
where the upper (lower) sign refers to $u$\,($d$), in correspondence with $r_u = -r_d = 1$. At maximal twist the quark mass term points entirely along $\gamma_5$, so no structure proportional to the identity appears, and $\mathcal{M}$ is the twisted-basis counterpart of a mass function. 
It contains a contribution due to spontaneous chiral-symmetry breaking, which survives the chiral limit.
The kinetic structure is unaffected by the twist rotation, so that
\cref{eq:Zq_RIprime_variant} gives $Z_q(p) = \Sigma_q(p^2)$.

\paragraph{Axial-vector channel.} Since the axial-vector current is conserved, its WI has no mass term,
\begin{equation}
    Z_A\, q_\mu \Lambda_{A_\mu}(p+q,p) = -i\big[ \langle S_u(p+q)\rangle^{-1}\gamma_5 + \gamma_5 \langle S_d(p)\rangle^{-1} \big]\,.
    \label{eq:axial_WTI}
\end{equation}
At $q=0$, the right-hand side vanishes identically: the $\Sigma_q$ terms cancel because $\{\slashed p,\gamma_5\}=0$, and the $\mathcal{M}$ terms cancel between the two flavours because of their opposite signs in \cref{eq:prop_decomposition_tw}. The forward limit is therefore regular and no massless pole is needed  to saturate the identity, in agreement with the fact that $O_{A_\mu}$ is the  vector current in the physical basis and it does not couple to the pion. Differentiating with respect to $q_\mu$ at $q=0$ then gives
\begin{equation}
    Z_A \Lambda_{A_\mu}(p,p)
    = -i\,\frac{\partial \langle S_u(p)\rangle^{-1}}{\partial p_\mu}\,\gamma_5
    = \gamma_\mu\gamma_5\,\Sigma_q
    + 2 p_\mu \slashed p \gamma_5\,\frac{\dd\Sigma_q}{\dd p^2}
    + 2 p_\mu\,\frac{\dd\mathcal{M}}{\dd p^2}\,.
    \label{eq:axial_WTI_decomposition}
\end{equation}
The projector $P_{A_\mu}=\gamma_5 P_{V_\mu}$ of \cref{eq:ZV_proj}  isolates the first term and annihilates the other two: the second because ${\sum}_{\mu\,}^{\,\prime} p_\mu \sum_\nu p_\nu \big[ \delta_{\nu\mu} - p_\nu / (N_p p_\mu )\big] = 0$, and the third because $\mathrm{Tr}[\gamma_5\gamma_\nu]=0$. Hence $\mathcal{V}_A(p) = Z_A^{-1}\Sigma_q(p^2)$ and, using $Z_q=\Sigma_q$, we obtain the result in~\cref{eq:EA_WTI},
\begin{equation}
    \big[\mathcal E_A(p)\big]_{a^0} = Z_q^{-1}(p)\,\mathcal V_A(p) = Z_A^{-1}\,.
    \label{eq:EA_WTI_app}
\end{equation}
This holds to all orders in perturbation theory and at any quark mass, and requires the pair of definitions adopted here, namely $Z_q$ as in \cref{eq:Zq_RIprime_variant} together with the projector of \cref{eq:ZV_proj}. A practical consequence is $Z_A^{\mathrm{RI}} = Z_A^{\mathrm{WI}} + \mathcal{O}(a^2)$, which we verify in \cref{sec:RIvsWI}.

\paragraph{Vector channel.}
For the twisted-basis charged bilinear $O_{V_\mu}$, the twisted-PCVC WI exhibits an explicit mass term $\propto \mu_q$:
\begin{equation}
    Z_V\,q_\mu\Lambda_{V_\mu}(p+q,p)
    +2\mu_q\,\Lambda_P(p+q,p)
    =
    -i\big[
        \langle S_u(p+q)\rangle^{-1}
        -
        \langle S_d(p)\rangle^{-1}
    \big]\,.
    \label{eq:vector_WTI}
\end{equation}
At $q=0$, on the right-hand side the kinetic terms cancel, whereas the chirality-breaking terms add, giving $2\gamma_5\mathcal{M}(p^2)$. On the left-hand side the first term vanishes in this limit even though $O_{V_\mu}=iO^{\mathrm{ph}}_{A_\mu}$ couples to the pion. Indeed, its pion-pole contribution has the form
\begin{equation}
    \Lambda_{V_\mu}^{\pi}(p+q,p)
    =
    \frac{
        \langle 0|O_{V_\mu}|\pi(q)\rangle
    }{
        q^2+m_\pi^2
    }\,
    \Gamma_\pi(p;q)\,,
    \qquad
    \langle 0|O_{V_\mu}|\pi(q)\rangle
    \propto f_\pi q_\mu\,,
    \label{eq:pion_pole_LambdaV}
\end{equation}
where $\Gamma_\pi(p;q)$ denotes the amputated pion-quark-antiquark Bethe-Salpeter amplitude, evaluated between the off-shell quarks with momenta $p+q$ and $p$.
It follows that $q_\mu\Lambda_{V_\mu}^{\pi}\propto q^2/(q^2+m_\pi^2)\to0$ as $q\to0$ at fixed $m_\pi$,
and \cref{eq:vector_WTI} therefore reduces to
\begin{equation}
    \mu_q\,\Lambda_P(p,p)
    =
    \gamma_5\,\mathcal{M}(p^2)\,,
    \label{eq:GB_pole_from_WTI}
\end{equation}
which implies $\Lambda_P(p,p)\sim\mathcal{M}(p^2)/\mu_q$,
namely the
hadronic contribution to $\Lambda_P(p,p) $ yields the Goldstone pole of the pseudoscalar vertex.
This is the twisted-basis counterpart of the familiar physical-basis result obtained from the axial WI~\cite{Martinelli:1994ty}. 

We thus see that as $q \to 0$ the pion pole contribution to $\Lambda_{V_\mu}(p+q,p)$ does not generate a $1/m_\pi^2$ enhancement in the vector RI-MOM estimator $\mathcal{E}_V(p)$.
However,
unlike the axial case, no WI protects $\mathcal{E}_V$ from a finite hadronic contamination. Differentiating \cref{eq:vector_WTI} with respect to $q_\mu$ and setting $q=0$ gives
\begin{equation}
    Z_V\Lambda_{V_\mu}(p,p)
    =
    -i\,\frac{\partial\langle S_u(p)\rangle^{-1}}{\partial p_\mu}
    -
    2\mu_q
    \left.
    \frac{\partial\Lambda_P(p+q,p)}{\partial q_\mu}
    \right|_{q=0}\,.
    \label{eq:vector_WTI_decomposition}
\end{equation}
The first term projects onto $\Sigma_q(p^2)=Z_q(p)$, exactly as in the axial channel. The second term provides an additional contribution. To examine its chiral behaviour, we write the pion-pole part of the pseudoscalar vertex as
\begin{equation}
    \Lambda_P(p+q,p)
    \sim
    \frac{G_\pi}{q^2+m_\pi^2}\,
    \Gamma_\pi(p;q)\,.
    \label{eq:pion_pole_LambdaP}
\end{equation}
At $q=0$, the derivative of 
the pole factor $G_\pi/(q^2+m_\pi^2)$
vanishes, while the
$q$-dependence of its residue gives
\begin{equation}
    2\mu_q
    \left.
    \frac{\partial\Lambda_P(p+q,p)}{\partial q_\mu}
    \right|_{q=0}
    \sim
    \frac{2\mu_q G_\pi}{m_\pi^2}
    \left.
    \frac{\partial\Gamma_\pi(p;q)}{\partial q_\mu}
    \right|_{q=0}\,.
    \label{eq:vector_WTI_pion_derivative}
\end{equation}

The twisted-PCVC relation then implies $2\mu_qG_\pi/m_\pi^2\propto f_\pi$, so that the prefactor remains finite in the chiral limit.
Moreover, $\partial\Gamma_\pi/\partial q_\mu|_{q=0}$ can in general contain vector-like Dirac structures that are not annihilated by the vector projector $P_{V_\mu}$. 
Thus, the RI-MOM estimator $\mathcal{E}_V(p)$ 
is free of a Goldstone-pole enhancement, but can retain a finite hadronic contribution. Its large-$p$ behaviour is not fixed by the WI itself and follows instead from the OPE analysis of \cref{sec:subleading_had}, which allows for 
$\mathcal{O}(\alpha_s^2(p))$-suppressed $1/p^2$ power corrections of hadronic nature.

The above WI results are consistent with the qualitative
long-distance argument beyond LL of~\cref{sec:subleading_had}. At maximal twist,
$O_{A_\mu}=iO_{V_\mu}^{\mathrm{ph}}$, and the full correlator
obtained from \cref{eq:H_Gamma_def} by replacing
$\Omega_L(\mu_F\xi)$ with 1 satisfies
\begin{equation}
    \int \dd^4\xi\;
    \big\langle
    (O_{V_\mu,\mathrm{R}}^{\mathrm{ph}})^\dagger(\xi)\,
        O_{V_\mu,\mathrm{R}}^{\mathrm{ph}}(0)
    \big\rangle
    =
    \int \dd^4\xi\;
    \big\langle
    (O_{V_4,\mathrm{R}}^{\mathrm{ph}})^\dagger(\xi)\,
    O_{V_4,\mathrm{R}}^{\mathrm{ph}}(0)
    \big\rangle
    =0
    \,.
    \label{eq:vector_vacuum_susceptibility}
\end{equation}
The first equality follows from $H(4)$ invariance,
while the second expresses the vanishing vacuum susceptibility
of the conserved vector flavour charge~\cite{Bernecker:2011gh}.
This suggests suppressed hadronic contamination in the RI-MOM determination of $Z_A$, whose absence, up to cutoff effects, is in fact established by \cref{eq:EA_WTI_app}.
As for the low-energy hadronic contribution to
$\mathcal H_{VV}(0;\mu_F)$, the relation
$O_{V_\mu}=iO_{A_\mu}^{\mathrm{ph}}$ leads to a different expectation.
Since our simulations are performed in a quark-mass and volume
regime where the effects of spontaneous chiral-symmetry breaking
are visible, we expect a nonzero contribution of order $f_\pi^2$.
Within the beyond-LL counting, this suggests a possible small hadronic correction of order $\alpha_s^2(p)f_\pi^2/p^2$ to the RI-MOM determination of $Z_V$.
\section{Momentum fit analysis with \texorpdfstring{$N_\beta=5$}{Nb=5}}
\label{app:five_beta_fits}

\begin{figure}[p]
    \centering
    \includegraphics[width=.9\linewidth]
        {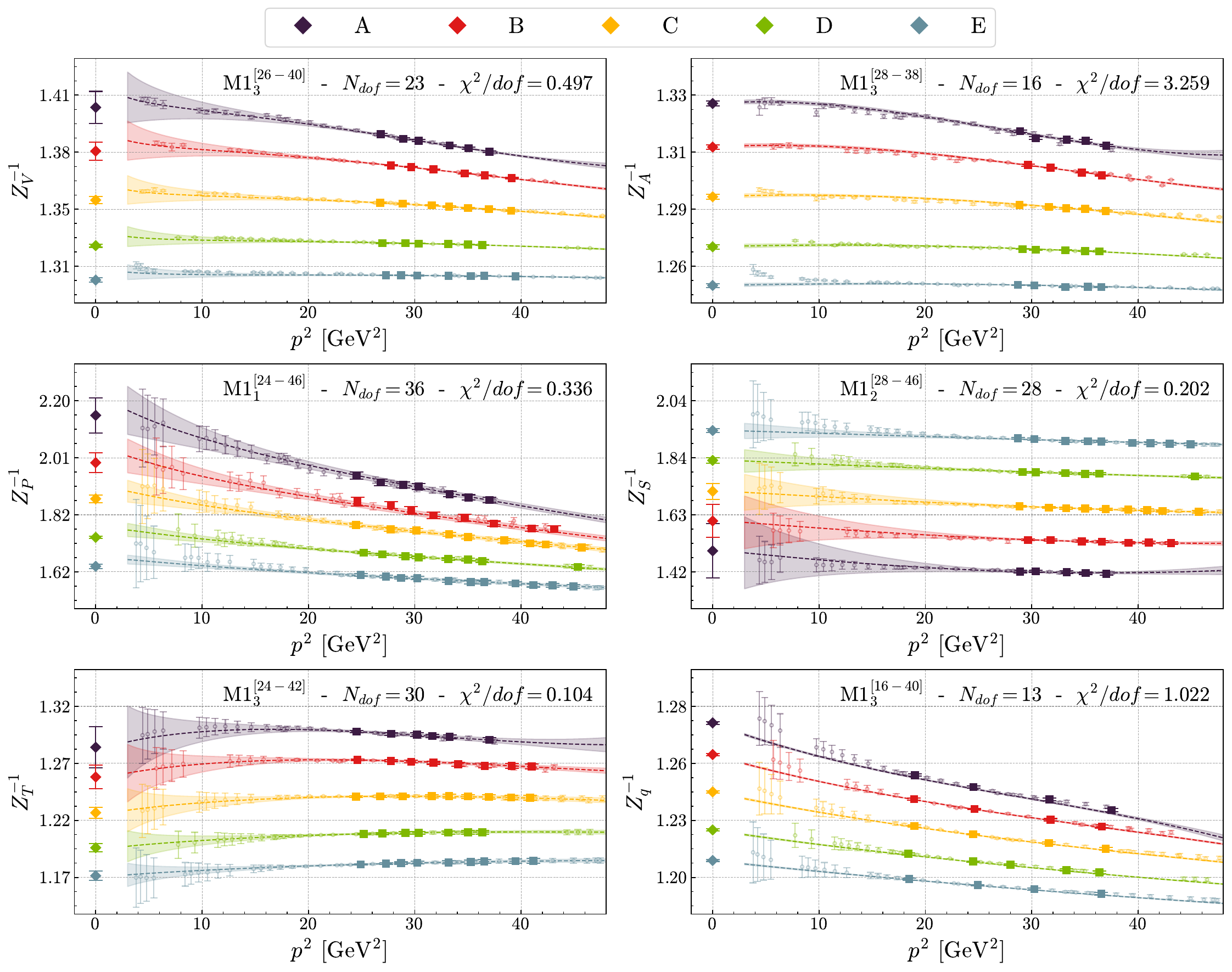}

    \par\smallskip

    \includegraphics[width=.32\linewidth]
        {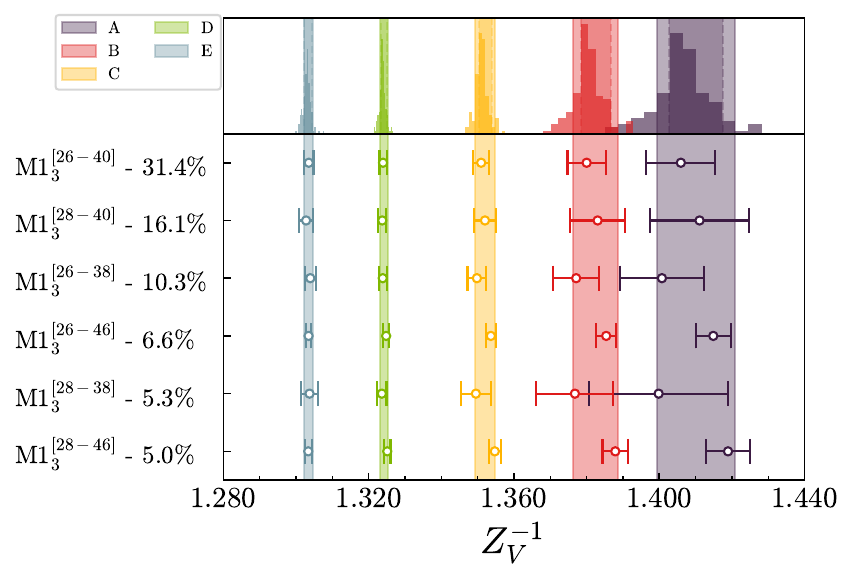}\hfill
    \includegraphics[width=.32\linewidth]
        {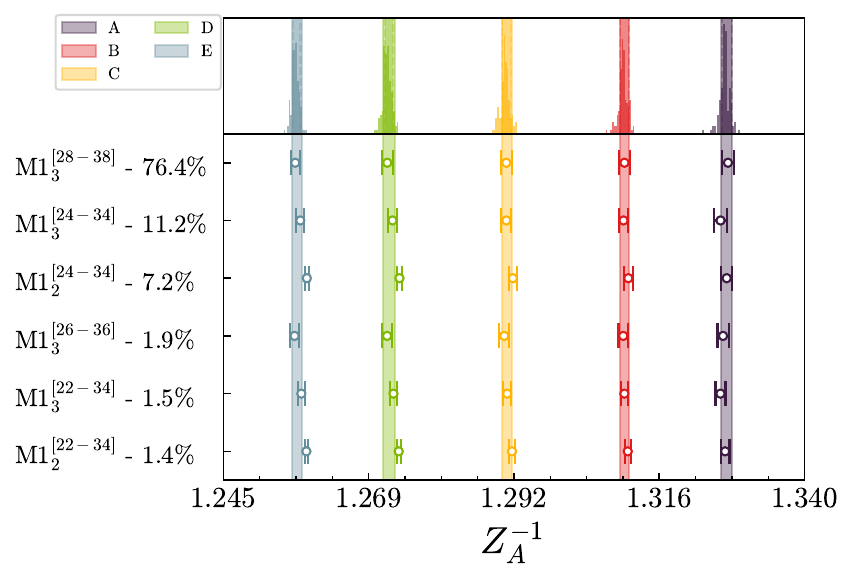}\hfill
    \includegraphics[width=.32\linewidth]
        {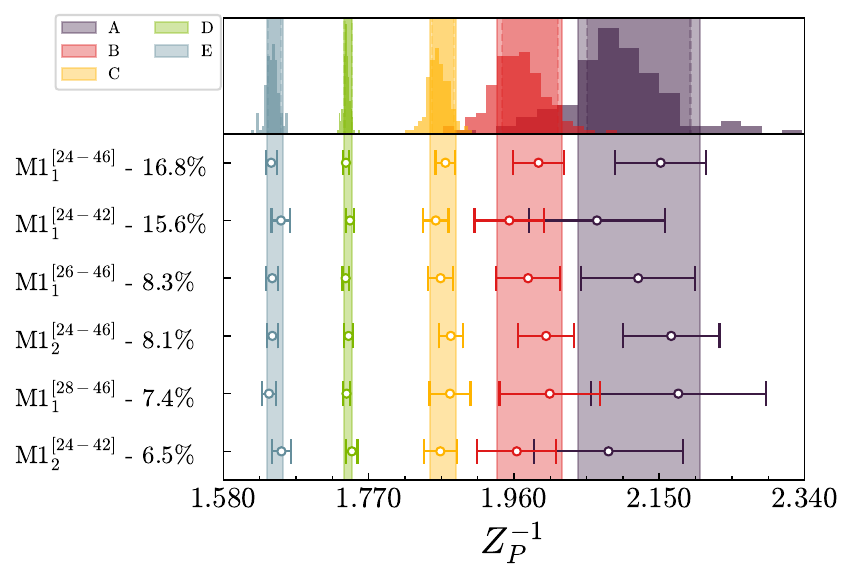}

    \par

    \includegraphics[width=.32\linewidth]
        {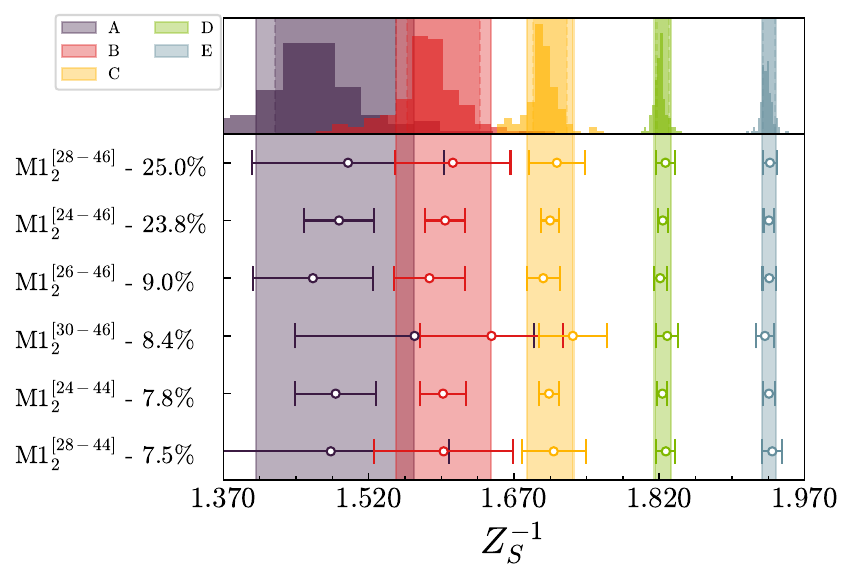}\hfill
    \includegraphics[width=.32\linewidth]
        {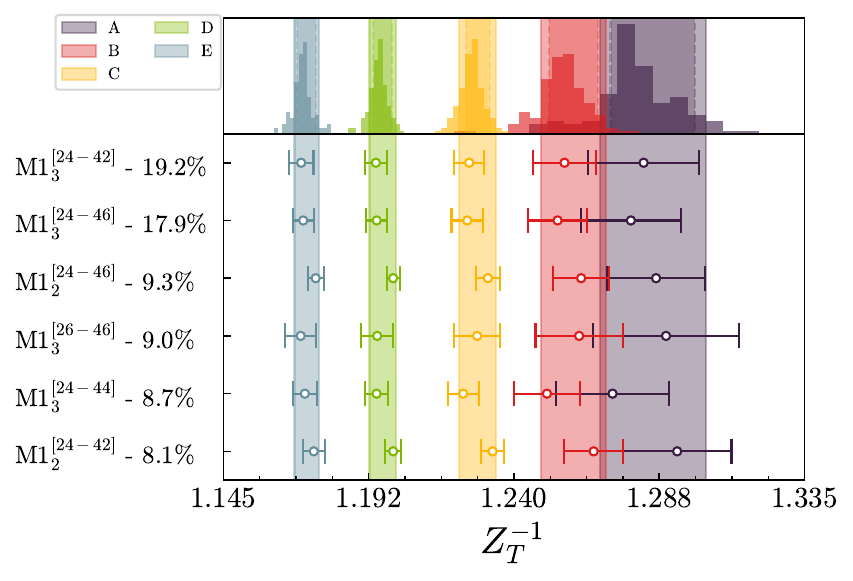}\hfill
    \includegraphics[width=.32\linewidth]
        {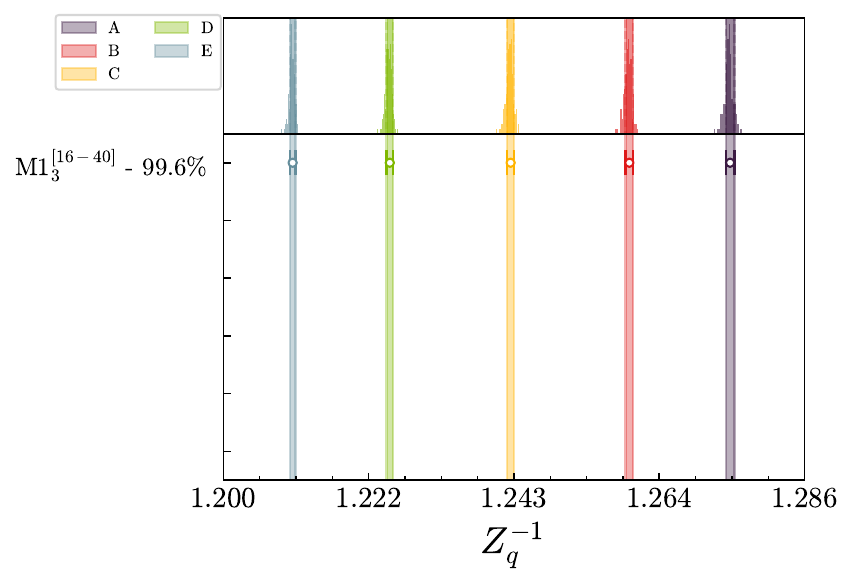}

    \caption{Momentum-fit analysis of the inverse RCs using all five
    lattice spacings. Upper panels: highest-weight fit for each RC,
    with data evolved to $\mu_{\mathrm{ref}}^2=21~\gev^2$ and fitted
    points shown as bold, filled markers. Lower panels: highest-weight
    fits with BAIC weights above $0.5\%$, with the corresponding
    BAIC-weighted distributions at the top. For clarity, successive
    ensembles A--E are offset by $-0.08$ for the pseudoscalar estimator
    and $+0.08$ for the scalar estimator, vertically in the upper
    panels and horizontally in the lower panels.}
    \label{fig:AIC_5b}
\end{figure}

We collect here representative momentum fits and BAIC distributions obtained using all five lattice spacings. The fit functions, selection criteria and BAIC procedure follow~\cref{sec:momentum_fits}. The upper panels of~\cref{fig:AIC_5b} show the highest-weight fits for each RC, while the bottom panels display the six highest-weight determinations with BAIC weights above $0.5\%$. These results provide the comparison used to assign the additional systematic uncertainty in~\cref{eq:mome_ave_syst}.
\section{Correlation matrices}
\label{app:correlation}

The combined momentum fits correlate the RC determinations at different lattice spacings. The matrices below correspond to the final estimates in~\cref{tab:ZqAV_RI}, with ensemble A taken from the $N_\beta=5$ analysis and B--E from the $N_\beta=4$ analysis. Rows and columns are ordered A, B, C, D and E.
\vspace{.5em}
{\small
\begin{align*}
& Z_{V}: \;
\begin{pmatrix}
~~1.0000 & ~~0.7112 & ~~0.7058 & ~~0.2134 & -0.3746 ~\\
~~0.7112 & ~~1.0000 & ~~0.9614 & ~~0.2731 & -0.5436 ~\\
~~0.7058 & ~~0.9614 & ~~1.0000 & ~~0.4916 & -0.3257 ~\\
~~0.2134 & ~~0.2731 & ~~0.4916 & ~~1.0000 & ~~0.6415 ~\\
-0.3746 & -0.5436 & -0.3257 & ~~0.6415 & ~~1.0000 ~\\
\end{pmatrix}
&
\
& Z_{A}: \;
\begin{pmatrix}
~~1.0000 & ~~0.5625 & ~~0.5176 & ~~0.4287 & ~~0.3411 ~\\
~~0.5625 & ~~1.0000 & ~~0.9356 & ~~0.9096 & ~~0.8776 ~\\
~~0.5176 & ~~0.9356 & ~~1.0000 & ~~0.9607 & ~~0.9366 ~\\
~~0.4287 & ~~0.9096 & ~~0.9607 & ~~1.0000 & ~~0.9869 ~\\
~~0.3411 & ~~0.8776 & ~~0.9366 & ~~0.9869 & ~~1.0000 ~\\
\end{pmatrix}
& \\
& Z_{P}: \;
\begin{pmatrix}
~~1.0000 & ~~0.7066 & ~~0.6568 & -0.2764 & -0.6530 ~\\
~~0.7066 & ~~1.0000 & ~~0.9320 & -0.0375 & -0.8002 ~\\
~~0.6568 & ~~0.9320 & ~~1.0000 & ~~0.1107 & -0.7001 ~\\
-0.2764 & -0.0375 & ~~0.1107 & ~~1.0000 & ~~0.4047 ~\\
-0.6530 & -0.8002 & -0.7001 & ~~0.4047 & ~~1.0000 ~\\
\end{pmatrix}
&
\
& Z_{S}: \;
\begin{pmatrix}
~~1.0000 & ~~0.8273 & ~~0.8626 & ~~0.5153 & -0.2495 ~\\
~~0.8273 & ~~1.0000 & ~~0.9639 & ~~0.3825 & -0.4930 ~\\
~~0.8626 & ~~0.9639 & ~~1.0000 & ~~0.5937 & -0.2617 ~\\
~~0.5153 & ~~0.3825 & ~~0.5937 & ~~1.0000 & ~~0.5781 ~\\
-0.2495 & -0.4930 & -0.2617 & ~~0.5781 & ~~1.0000 ~\\
\end{pmatrix}
& \\
& Z_{T}: \;
\begin{pmatrix}
~~1.0000 & ~~0.6543 & ~~0.5860 & ~~0.0279 & -0.3318 ~\\
~~0.6543 & ~~1.0000 & ~~0.8937 & ~~0.0028 & -0.5081 ~\\
~~0.5860 & ~~0.8937 & ~~1.0000 & ~~0.4217 & -0.0968 ~\\
~~0.0279 & ~~0.0028 & ~~0.4217 & ~~1.0000 & ~~0.8309 ~\\
-0.3318 & -0.5081 & -0.0968 & ~~0.8309 & ~~1.0000 ~\\
\end{pmatrix}
&
\
& Z_{q}: \;
\begin{pmatrix}
~~1.0000 & ~~0.5215 & ~~0.5791 & ~~0.5750 & ~~0.6267 ~\\
~~0.5215 & ~~1.0000 & ~~0.9518 & ~~0.9344 & ~~0.9126 ~\\
~~0.5791 & ~~0.9518 & ~~1.0000 & ~~0.9460 & ~~0.9191 ~\\
~~0.5750 & ~~0.9344 & ~~0.9460 & ~~1.0000 & ~~0.9266 ~\\
~~0.6267 & ~~0.9126 & ~~0.9191 & ~~0.9266 & ~~1.0000 ~\\
\end{pmatrix}
&
\end{align*}
}
\clearpage

\vfill
\bibliographystyle{JHEP}
\bibliography{refs}


\end{document}